\documentclass{article} 
\usepackage[table]{xcolor}
\usepackage{iclr2027_conference,times}

\usepackage{amsmath,amsfonts,bm}

\def\eqref#1{equation~\ref{#1}}

\def\1{\bm{1}}

\DeclareMathAlphabet{\mathsfit}{\encodingdefault}{\sfdefault}{m}{sl}
\SetMathAlphabet{\mathsfit}{bold}{\encodingdefault}{\sfdefault}{bx}{n}

\usepackage{hyperref}
\usepackage{url}
\usepackage{graphicx}
\usepackage{wrapfig}

\usepackage{booktabs}
\usepackage{multirow}
\usepackage{mathtools}
\usepackage{adjustbox}
\usepackage{enumitem}

\colorlet{blue}{black}

\definecolor{degetmain}{RGB}{232,230,255}
\definecolor{degetvariant}{RGB}{246,245,255}
\definecolor{longsidrow}{RGB}{242,242,242}
\definecolor{longsidours}{RGB}{232,232,232}

\definecolor{degetARlight}{RGB}{246,240,252}
\definecolor{degetARmain}{RGB}{232,219,246}

\definecolor{degetLongLight}{RGB}{239,247,252}
\definecolor{degetLongMain}{RGB}{218,237,248}

\title{Internalizing Dense Recommendation Knowledge for Generative Recommendation via Progressive Transfer}

\author{%
  Yuxi Huang\quad Silin Zhou\quad Chenhao Wang\quad Rui Zhang\quad
  Shen Gao\quad Shuo Shang\\
  University of Electronic Science and Technology of China, Chengdu, China\\
  {\footnotesize\ttfamily yuxi.h.cs@gmail.com\quad zhousilinxy@gmail.com\quad chenhao.wang@std.uestc.edu.cn}\\
  {\footnotesize\ttfamily rui.zhang@std.uestc.edu.cn\quad shengao@uestc.edu.cn\quad jedi.shang@gmail.com}%
}

\iclrfinalcopy
\begin{document}

\maketitle
\lhead{Preprint}

\begin{abstract}
Generative recommendation (GR) has emerged as a promising paradigm for end-to-end item retrieval, directly generating semantic identifiers (SIDs) of target items from user interaction histories. 
Recent studies have highlighted the value of dense recommendation (DR) knowledge for improving performance in GR. 
However, existing approaches primarily exploit DR knowledge for SID learning or auxiliary dense retrieval, leaving its potential for training the generative model itself underexplored. 
We propose \textbf{DEGET}, a progressive
\textbf{De}nse-to-\textbf{Ge}nerative \textbf{T}ransfer framework
that integrates DR knowledge of dense matching into GR's native encoder-decoder architecture.
DEGET first jointly optimizes the semantic projector and encoder through full-catalog dense matching, enabling them to capture user preference knowledge from DR. The learned projector is then used to quantize items into SIDs.
With the entire encoder and dense item representations frozen, which preserve user preference knowledge learned from the full catalog, DEGET trains the decoder to express this dense knowledge through SID generation, thereby grounding the shared SID embeddings in DR knowledge.
These SID embeddings are subsequently combined with the frozen item representations for SID-based history encoding, and joint encoder-decoder adaptation internalizes the
transferred knowledge within GR.
Extensive experiments on real-world datasets demonstrate substantial improvements over strong recommendation baselines.
By preserving baseline SID tokenizers and applying DEGET's progressive transfer strategy, existing GR methods also achieve consistent performance gains. Our code is available at {https://github.com/yxhuang-Jade/DEGET}.
\end{abstract}

\section{introduction}
Sequential Dense Recommendation (DR) has long relied on dense retrieval~\citep{zhao2024dense_survey}, where an encoder learns dense representations from interaction histories to capture user preferences and match against candidate items~\citep{kang2018SASRec,qiu2022DuoRec}.
Recently, generative recommendation (GR) has emerged as a promising alternative that reformulates recommendation as generative retrieval~\citep{rajput2023TIGER,li2025generative_survey}, autoregressively generating the next item's semantic identifier (SID) tokens from a compact vocabulary that does not grow with the catalog size. 
While promising, existing GR methods often remain less accurate than strong DR methods~\citep{yang2026COBRA}, even when the two use the same encoder architecture~\citep{yang2024LIGER}.
However, recent analyses further reveal a connection between the two paradigms: GR can be interpreted as a form of multi-vector DR~\citep{wu2024generative}, while exhibiting complementary strengths to DR in memorization and generalization~\citep{ding2026MemGen-GR}.
Taken together, these findings suggest that the performance gap may be related to how recommendation capability is learned within GR, raising a natural question: \textbf{can DR knowledge be effectively transferred to GR?}

Since DR essentially encodes recommendation knowledge in both the item representations fed into the encoder and the user preference representations it produces, we first identify three types of representations involved in GR's encoding and generation:
semantic item representations 
\begin{wrapfigure}{r}{0.40\linewidth}
    \centering
    \includegraphics[width=\linewidth]{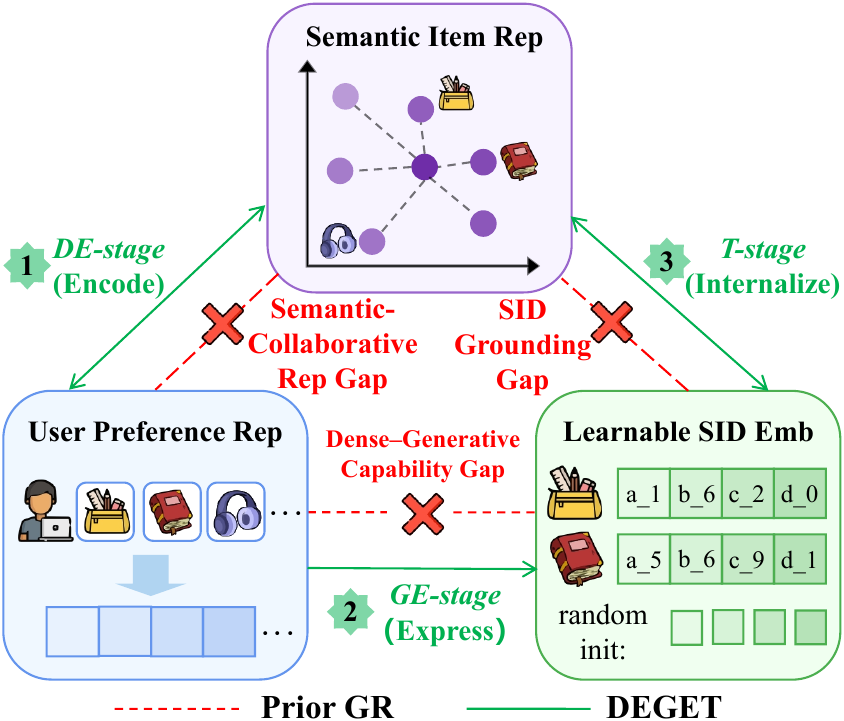}
    \caption{DEGET progressively bridges three representation gaps in prior GR.}
    \label{fig:intro}
\end{wrapfigure}
quantized into SIDs, user preference representations encoded from interaction histories, and learnable SID embeddings used for
history encoding and SID generation.
However, some existing methods 
primarily focus on incorporating collaborative information into item
representations and SIDs~\citep{liang2026ReSID}, while others preserve dense semantic representations or parallel dense retrieval pathways alongside generation~\citep{yang2026COBRA,ding2026MemGen-GR}.
Despite these advances, how to transfer DR knowledge across these representations, accounting for their distinct roles in SID construction, history encoding, and generation,
remains underexplored.
To investigate this question, we identify three interrelated representation gaps to address in dense-to-generative transfer, as illustrated in Figure~\ref{fig:intro}.
(1) \textbf{Semantic-Collaborative Representation Gap.} 
Adapting semantic item representations to collaborative preferences for SID construction does not by itself establish their alignment with user preference representations
within the generative model itself.
(2) \textbf{Dense-Generative Capability Gap.} 
The recommendation capability learned through dense matching is not explicitly transferred from user preference representations to the SID token space used for autoregressive generation. 
(3) \textbf{SID Grounding Gap.} 
The learnable SID token embeddings are initialized from scratch and are not explicitly grounded in the semantic item representations from which their corresponding SIDs are quantized.

Building on these observations, we move beyond improving isolated GR components or preserving dense signals through auxiliary pathways, and instead seek to unlock the intrinsic potential of GR by progressively transferring the recommendation knowledge learned through dense matching into its native encoder--decoder architecture.
To bridge the optimization gap between dense matching and GR, 
we propose a progressive \textbf{De}nse-to-\textbf{Ge}nerative \textbf{T}ransfer framework for GR, dubbed \textbf{DEGET}.
DEGET establishes the three missing representation-level connections through a progressive
\textbf{Encode--Express--Internalize} process:
(1) the \textbf{De}nse recommendation stage (\textbf{DE-stage}) connects semantic item representations with user preference representations, \textbf{encoding} DR knowledge into the representations underlying GR;
(2) the \textbf{Ge}nerative recommendation stage (\textbf{GE-stage}) connects user preference representations with learnable SID embeddings, allowing the acquired
DR knowledge to be \textbf{expressed} through autoregressive SID generation; and
(3) the \textbf{T}ransfer stage (\textbf{T-stage}) further connects learnable SID embeddings with semantic-collaborative item representations, \textbf{internalizing} the transferred knowledge within the native encoder-decoder GR model.

Specifically, in the \emph{DE-stage}, we jointly adapt semantic item embeddings and the GR encoder through full-catalog dense matching. A trainable semantic projector is optimized together with the bidirectional encoder, yielding a semantic-collaborative dense item space. We then freeze the projector to obtain dense item representations directly shaped by DR supervision, which serve as both the basis for subsequent quantization and item-level semantic anchors for SID grounding.
In the \emph{GE}-stage, we transfer the DR capability learned in the \emph{DE}-stage to SID generation by freezing the encoder while retaining its dense item inputs, and optimizing only the decoder to express this knowledge through autoregressive SID prediction.
Finally, in the \emph{T}-stage, each historical item is expanded into its SID tokens, whose embeddings are combined with the corresponding frozen semantic--collaborative item representation to form SID-based encoder inputs. Joint encoder--decoder optimization then completes the transfer of DR knowledge into GR, thereby internalizing DR knowledge within a purely generative recommender.
Our main contributions are as follows:

\noindent\textbullet\
We identify a representation-level disconnect between DR and GR:
the recommendation knowledge learned through dense matching is not systematically
transferred across three key representations involved in GR.
We characterize this disconnect as three interrelated gaps, providing a unified view of dense-to-generative transfer in GR. 

\noindent\textbullet\
We propose \textbf{DEGET}, a progressive dense-to-generative transfer
framework that encodes, expresses, and internalizes DR
knowledge within a purely generative recommender, without introducing an
additional DR model.

\noindent\textbullet\
Extensive experiments on real-world datasets demonstrate consistent gains from transferring DR knowledge to GR.
Further results show that DEGET complements existing SID tokenizers
and transfers capability from matching
to generation, rather than merely changing the prediction paradigm.

\section{Related Work}
\paragraph{Generative Recommendation.}
GR formulates sequential recommendation as autoregressive generation over discrete item identifiers using custom-designed models trained from scratch, typically encoder-decoder architectures, as pioneered by TIGER~\citep{rajput2023TIGER}. Subsequent work increasingly leverages DR knowledge for item tokenization by incorporating collaborative information into quantization~\citep{wang2024LETTER,liang2026ReSID}, introducing contextualized or personalized tokenization~\citep{Hou2025Actionpiece,zhong2025Pctx}, and more tightly coupling tokenization with recommendation optimization~\citep{liu2025ETEGRec,fu2026DIGER}. Recent studies further extend beyond tokenization to improve the generative process~\citep{hou2026Latte}. Despite these advances, 
DR knowledge
is still mainly conveyed to the downstream encoder-decoder through SID construction, while the generative model learns recommendation behavior over SID token embeddings initialized from scratch. Accordingly, DEGET explores how dense recommendation knowledge can be carried beyond SID construction and utilized by the generative model itself.



\paragraph{Combining GR with DR.}
Recent studies combine GR with dense retrieval to exploit continuous representations alongside generation.
LIGER~\citep{yang2024LIGER} complements GR with semantic dense retrieval over item-content representations, while COBRA~\citep{yang2026COBRA} cascades SIDs with semantic item representations for coarse-to-fine retrieval.
More recently, OMEGA~\citep{liu2026OMEGA} introduces lightweight dense retrieval over collaborative memories to augment existing GR backbones, while MemGen-GR~\citep{ding2026MemGen-GR} adaptively combines GR with a dense recommender based on their complementary memorization and generalization behaviors.
These approaches retain a dense retrieval or scoring pathway alongside generation.
DEGET takes a different route: rather than introducing a separate DR component at inference, it internalizes knowledge acquired through DR into the native GR encoder-decoder while preserving end-to-end inference.

\section{Methodology: progressive dense-to-generative transfer}
\subsection{Preliminaries}
\label{sec:preliminaries}

\paragraph{Dense Recommendation.}
Let $\mathcal{I}$ denote the item catalog,
$\mathcal{H}=(i_1,i_2,\ldots,i_T)$ an interaction history, and
$y=i_{T+1}$ the next-item target.
DR represents each item $i\in\mathcal{I}$ by a dense representation
$\mathbf{v}_i$ and 
employs an encoder to obtain a contextualized history representation
$\mathbf{h}_{DR}=\mathrm{Encoder}(\mathbf{v}_{1},\mathbf{v}_{2}\ldots,\mathbf{v}_{T})$. To optimize the model,  each candidate item $j\in\mathcal{I}$ is first scored by
$s(\mathbf{h}_{DR},\mathbf{v}_j)$, where
$s(\mathbf{a},\mathbf{b})=\mathbf{a}^{\top}\mathbf{b}$
denotes the dot-product similarity.
The model is then optimized using the InfoNCE loss:
\begin{equation}
    \mathcal{L}_{\mathrm{DR}}
    =
    -\log
    \frac{
        \exp\left( s(\mathbf{h}_{DR},\mathbf{v}_{+}) / \tau \right)
    }{
        \sum_{j\in\mathcal{I}}
        \exp\left( s(\mathbf{h}_{DR}, \mathbf{v}_{j}) / \tau \right)
    }.
    \label{eq:dense_objective}
\end{equation}
Here, $\mathbf{v}_{+}=\mathbf{v}_y$ denotes the dense representation
of the target item, while items in
$\mathcal{I}\setminus\{y\}$ are treated as negative samples.
The temperature $\tau>0$ controls the sharpness of the score distribution.

\paragraph{Generative Recommendation.}
GR instead associates each item $i\in\mathcal{I}$ with a semantic identifier
(SID) $C_i=(c_{i,1},\ldots,c_{i,L})$, typically constructed by quantizing a
semantic item representation with RQ-VAE~\citep{lee2022RQVAE}. In this paper, we mainly focus on the encoder-decoder architecture for our design. Following TIGER~\citep{rajput2023TIGER}, a bidirectional encoder maps the flattened SID tokens of historical items into contextualized hidden states 
$\mathbf{H}$.
Conditioned on $\mathbf{H}$, a decoder autoregressively generates the target
SID $C_y$ by minimizing the negative log-likelihood:
\begin{equation}
    \mathcal{L}_{\mathrm{GR}}
    =
    -\sum_{\ell=1}^{L}
    \log
    p
    \left(
        c_{y,\ell}
        \mid
        c_{y,<\ell},
        \mathbf{H}
    \right).
    \label{eq:gen_objective}
\end{equation}
In GR, these SID token embeddings are initialized
independently of the semantic item representations used for SID construction
and learned through $ \mathcal{L}_{\mathrm{GR}}$. 

\paragraph{Connection between DR and GR.}
DR and encoder-decoder GR are connected through their
prediction targets and history representations.

First, an item and its complete SID represent the same
recommendation target.
Assume a deterministic one-to-one mapping $f$ from catalog
items to complete SIDs of length $L$, with
$C_y=f(y)$~\citep{rajput2023TIGER}.
Under this mapping, the event that the target item is $y$
is identical to the event that its SID is $C_y$.
Thus, given the same interaction history $\mathcal{H}$,
their true conditional probabilities are equal.
Let $p_{\mathcal{I}}^{*}$ denote the conditional target-item
distribution and $p_C^{*}$ its induced distribution over SIDs.
The target correspondence and the probability chain rule give:
\begin{equation}
p_{\mathcal{I}}^{*}(y\mid\mathcal{H})
=
p_C^{*}(C_y\mid\mathcal{H})
=
\prod_{\ell=1}^{L}
p_C^{*}\!\left(
c_{y,\ell}\mid c_{y,<\ell},\mathcal{H}
\right).
\label{eq:dense_gen_connection}
\end{equation}
DR estimates the target probability through dense item
matching, whereas GR factorizes it into conditional SID
token probabilities.
This correspondence concerns the prediction target;
it does not imply identical probabilities or rankings
from separately trained DR and GR models.

Second, the same history encoder architecture can support
both DR and GR~\citep{yang2024LIGER}.
Given a common history input representation, the encoder
produces contextualized hidden states $\mathbf{H}$.
A history vector $\mathbf{h}_{\mathrm{DR}}$ obtained from
$\mathbf{H}$ supports dense item matching, while the full
sequence of hidden states can condition SID generation:
\begin{equation}
\mathrm{DR}
\underset{\text{Dense matching}}
{\xleftarrow{\mathbf{h}_{\mathrm{DR}}}}
\mathrm{Encoder}(\mathcal{H})
\underset{\text{SID generation}}
{\xrightarrow{\mathbf{H}}}
\mathrm{GR}.
\label{eq:dr_gr_encoder_connection}
\end{equation}

These connections suggest that history representations learned
through DR can also support SID generation through
cross-attention.
At each decoding step, queries derived from decoder states
conditioned on preceding SID tokens attend to keys and values
projected from $\mathbf{H}$.
Retaining the dense history inputs and pretrained encoder
therefore allows the decoder to learn SID prediction from
DR representations, motivating progressive transfer of
recommendation knowledge learned through dense matching
into the native encoder-decoder architecture of
GR. 

\begin{figure*}[t]
    \centering
    \includegraphics[width=\textwidth]{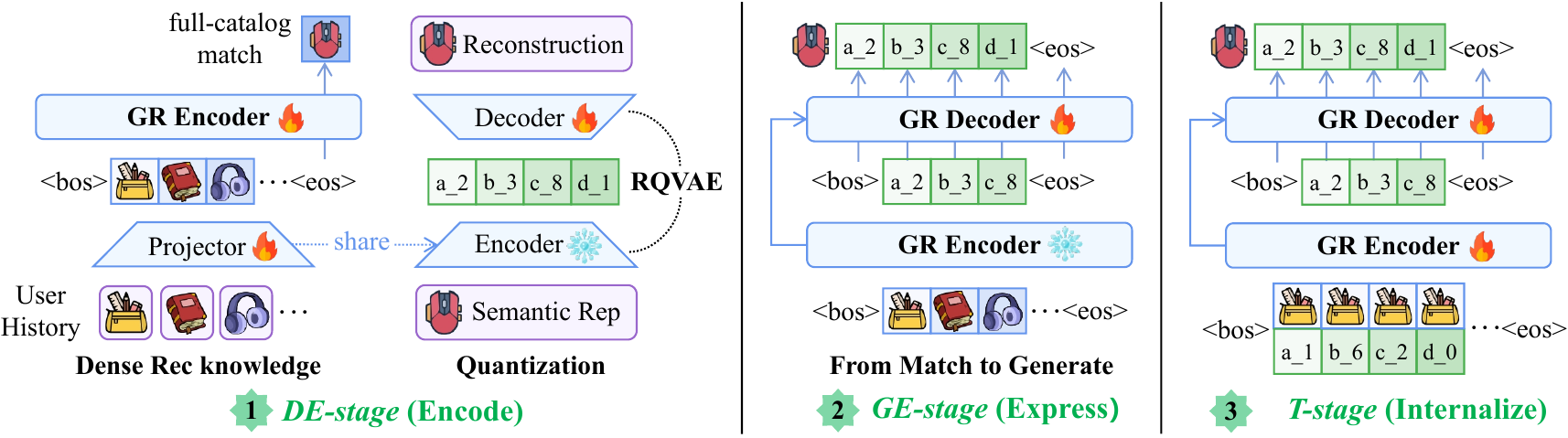}
    \caption{
     The overall framework of DEGET.
    }
    \label{fig:deget_overview}
\end{figure*}

\subsection{Our Proposed Methods: DEGET}
\label{sec:deget}

In this section, we present \textbf{DEGET}, which transfers DR knowledge into GR through a progressive \emph{Encode-Express-Internalize} process.
As illustrated in Figure~\ref{fig:deget_overview}, we first introduce the
\emph{DE-stage}, where the encoder learns user preference representations from
dense item representations through full-catalog matching, jointly shaping the
item representations with semantic and collaborative information before
quantizing them into SIDs using an RQ-VAE~\citep{lee2022RQVAE}
(Section~\ref{sec:de_stage}). 
We then describe the \emph{GE-stage}, which trains the decoder for
autoregressive SID generation with the entire encoder frozen to ground SID
embeddings in the semantic information captured through dense history modeling
(Section~\ref{sec:ge_stage}).
Finally, the \emph{T-stage} combines SID token embeddings with the
corresponding semantic--collaborative item representations for history
encoding and jointly fine-tunes the encoder-decoder to internalize DR
knowledge in GR (Section~\ref{sec:t_stage}).

\paragraph{DE-stage (Encode).}
\label{sec:de_stage}

The \emph{DE-stage} first \emph{encodes} DR knowledge into
semantic item representations and user preference
representations, and then \emph{encodes} the learned item
representations into discrete semantic-collaborative SIDs through
quantization.
To this end, DEGET uses a semantic projector to map pretrained
semantic item representations into recommendation-oriented
item representations with a dual role: first providing item
semantics for user history modeling, and subsequently serving
as continuous inputs for SID quantization.
Let $\mathbf{s}_i$ denote the pretrained semantic representation of item $i$, obtained by encoding its textual attributes with a pretrained
Sentence-T5 model, followed by principal component analysis
(PCA)~\citep{zheng2025MTGRec}.
A trainable semantic projector maps it into a dense item
representation $\mathbf{v}_i=\mathrm{Proj}(\mathbf{s}_i)$.
Therefore, given the interaction history $\mathcal{H}=(i_1,i_2,\ldots,i_T)$, the
bidirectional encoder $\mathrm{Encoder}$ produces contextualized
hidden states
$\mathbf{H}=\mathrm{Encoder}
(\mathbf{v}_{1},\mathbf{v}_{2}\ldots,\mathbf{v}_{T})$.
We use the hidden state at the final history position,
$\mathbf{h}_{\mathrm{DR}}=\mathbf{H}[T]$,
as the user preference representation for dense item matching.

Token-level likelihood training does not explicitly compare
the target item against all competing items in the catalog.
Related studies on LLM-based GR identify limitations in
negative modeling~\citep{tan2025ReRe} and in aligning token-level
optimization with item-level collaborative
preferences~\citep{lin2026TCA4Rec}.
We therefore use full-catalog dense matching before decoder
training to adapt semantic item representations to collaborative
interaction patterns and train the encoder to discriminate
user preferences among items.
Specifically, we jointly optimize the $\mathrm{Proj}$ and $\mathrm{Encoder}$
using InfoNCE like Eq.\ref{eq:dense_objective} as follows:
\begin{equation}
    \mathcal{L}_{\mathrm{DE}}
    =
    -\log
    \frac{
        \exp\left(
            s(\mathbf{h}_{DR},\mathbf{v}_{+})/\tau+b_y
        \right)
    }{
        \sum_{j\in\mathcal{I}}
        \exp\left(
            s(\mathbf{h}_{DR},\mathbf{v}_{j})/\tau+b_j
        \right)
    }.
    \label{eq:de_dense}
\end{equation}
Here, $\tau$ is the temperature, and $b_j$ is a learnable
item-specific bias that accounts for item-dependent preference
priors~\citep{tang2018Caser,sun2019Bert4rec,ma2023MrTransformer}.
Through this objective, the encoder captures user preferences from full-catalog information enriched with collaborative item signals, while the projector also learns collaborative representations through backpropagated DR supervision. After training, we freeze the learned projector and history encoder, and use them for SID construction and the subsequent GE stage.

We next exploit the projector's second role for SID construction.
Prior methods incorporate collaborative representations or
supervision from auxiliary recommenders into
tokenization~\citep{Wei2025CoFiRec,li2026UniGRec}.
DEGET instead reuses the learned projector $\mathrm{Proj}$
as the frozen RQ-VAE encoder, so the residual codebooks
directly quantize the semantic--collaborative item space
learned through DR.
During tokenizer training, the codebooks are updated while
the RQ-VAE decoder reconstructs the input semantic
representations $\mathbf{s}_i$.
Residual quantization with $K$ codebooks produces a code
sequence, which is augmented through collision resolution
to obtain the final SID $C_i=(c_{i,1},\ldots,c_{i,L})$.
Details of SID construction are provided in Appendix~\ref{app:sid_tokenization}.

\paragraph{GE-stage (Express).}
\label{sec:ge_stage}
Prior studies on LLM-based GR show that randomly initialized
SID embeddings lack a semantic connection to the pretrained
language space~\citep{feng2026TS-Rec}.
A generative backbone trained from scratch does not initially
provide such a pretrained space for SID alignment.
For recommendation, the one-to-one correspondence in
Eq.\ref{eq:dense_gen_connection} allows the same target item
to be represented by either its item identity or its complete SID.
This motivates grounding SID embeddings in recommendation
knowledge learned through DR, using the pretrained preference
representations as conditioning.
The \emph{GE-stage} therefore trains the decoder and shared
SID embeddings to \emph{express} the knowledge acquired in
the \emph{DE-stage} through autoregressive SID generation.

Specifically, we freeze the projector and encoder to preserve the semantic--collaborative knowledge learned from DR in the \emph{DE-stage}. Given the item representations $\mathbf{v}_i$ produced by the frozen projector, the frozen encoder generates contextualized history representations $\mathbf{H}=\mathrm{Encoder}(\mathbf{v}_{1},\mathbf{v}_{2},\ldots,\mathbf{v}_{T})$, which capture user preferences and condition SID generation token by token through cross-attention in the decoder. Therefore, given the target SID $C_y=(c_{y,1},\ldots,c_{y,L})$, we keep the dense item representations and history encoder frozen and optimize only the decoder via teacher forcing under the generative objective as follows:
\begin{equation}
    \mathcal{L}_{\mathrm{GE}}
    =
    -\sum_{\ell=1}^{L}
    \log p
    \left(
        c_{y,\ell}
        \mid c_{y,<\ell},\mathbf{H}
    \right).
    \label{eq:ge_loss}
\end{equation}
With the projector and encoder frozen, the decoder can learn to express user preferences captured
through information from dense matching as conditional probabilities over SID tokens. 



DEGET employs a single learnable embedding table for SID tokens, shared between the encoder and decoder and tied to the output prediction head. Although the encoder does not consume SID tokens at this stage, the SID embeddings are still optimized through decoder-side token prediction, enabling the decoder to learn to generate target SIDs conditioned on dense representations. The learned decoder and shared SID embeddings will be further used to initialize their counterparts in the \emph{T-stage}.
We further show that the one-to-one SID mapping preserves the target information encoded in these representations and that the GE objective is equivalent to learning the corresponding conditional distribution over SIDs, which are detailed in Appendix~\ref{app:dense_expression}.

\paragraph{T-stage (Internalize).}
\label{sec:t_stage}
The \emph{T-stage} completes dense-to-generative transfer by incorporating
the grounded SID embeddings into history encoding.
The key challenge is the change in encoder input granularity.
In the \emph{GE-stage}, each historical item is represented by a single
semantic-collaborative item representation $\mathbf{v}_i$,
whereas SID-based history encoding expands each item into $L$ SID tokens,
turning a history of $T$ items into $TL$
token positions~\citep{rajput2023TIGER}.
Recent studies identify SID input construction and preservation of
item structure as important challenges in GR~\citep{liu2026comeir,
wang2026Understanding,zheng2026TopoGR}.
Directly replacing $\mathbf{v}_i$ with SID token embeddings may
therefore disrupt the history modeling learned by the encoder
in the \emph{DE-stage}.

To facilitate this transition, DEGET combines each SID token embedding
with the corresponding frozen semantic--collaborative item representation.
For a historical item $i$ with SID $C_i=(c_{i,1},\ldots,c_{i,L})$,
the encoder input at each SID position is constructed as
$\mathbf{x}_{i,\ell}
=\operatorname{LayerNorm}\!\left(\mathbf{e}_{c_{i,\ell}}+\mathbf{v}_i\right)$
for $\ell=1,\ldots,L$.
The SID token embedding $\mathbf{e}_{c_{i,\ell}}$ is carried over
from the \emph{GE-stage} and further adapted during joint optimization,
while $\mathbf{v}_i$ remains frozen.
The SID embeddings encode token-level distinctions, while
$\mathbf{v}_i$ provides all SID positions of the same item with
a common item-level anchor.
When a SID token is shared by multiple items, the added
dense representation provides item-specific semantic-collaborative
context beyond the shared token embedding.
We further analyze the structure and item-specific information
preserved by the additive composition before layer normalization
in Appendix~\ref{app:dense_internalization}.

The \emph{T-stage} retains the history encoder trained in the
\emph{DE-stage} and preserved throughout the \emph{GE-stage},
together with the decoder trained in the \emph{GE-stage}.
We unfreeze the history encoder and jointly fine-tune
the encoder and decoder with a reduced learning rate
to adapt the pretrained encoder to SID-based history modeling.
The expanded history is encoded as
$\mathbf{H}
=\mathrm{Encoder}
(\mathbf{x}_{i_1,1},\ldots,\mathbf{x}_{i_1,L},
\ldots,\mathbf{x}_{i_T,1},\ldots,\mathbf{x}_{i_T,L})$.
We use the same autoregressive objective as in the
\emph{GE-stage} (Eq.\ref{eq:ge_loss}).
Since SID embeddings are shared across the encoder, decoder,
and output head, those learned in the \emph{GE-stage} now
receive supervision through both history encoding and SID generation.
Together with the frozen item representations, joint optimization
further grounds these shared embeddings in semantic--collaborative
item information and adapts the encoder's acquired recommendation
capability to SID-based histories, thereby \emph{internalizing}
DR knowledge within the generative encoder-decoder architecture.

\section{Experiment}
\label{app:exp}

\subsection{Experiment Setup}
\label{app:exp_setup}

\paragraph{Datasets \& Evaluation.}
We evaluate DEGET on Beauty, Sports, and Toys from Amazon Reviews 2014~\citep{he2016Amazon2014}, and further validate it on three Amazon Reviews 2023 benchmarks~\citep{hou2026Amazon2023} in Appendix~\ref{app:amazon2023_results}.
Following standard GR protocols~\citep{rajput2023TIGER,zhong2025Pctx}, we use chronological leave-last-out evaluation with a maximum history length of 20 and report Recall@$K$ (R@$K$) and NDCG@$K$ (N@$K$) for $K\in\{5,10\}$.
Dataset statistics and full evaluation details are provided in Appendix~\ref{app:datasets_evaluation}.

\paragraph{Baselines.}
For the Amazon Reviews 2014 benchmarks, we compare DEGET against three groups of recommendation methods: (1) \textbf{Dense Recommendation}: SASRec~\citep{kang2018SASRec}, FDSA~\citep{zhang2019FDSA}, BERT4Rec~\citep{sun2019Bert4rec}, and S3-Rec~\citep{zhou2020S3Rec}; (2) \textbf{Generative Recommendation}: TIGER~\citep{rajput2023TIGER}, LETTER~\citep{wang2024LETTER}, EAGER~\citep{wang2024EAGER}, UNGER~\citep{xiao2025UNGER}, ReSID~\citep{liang2026ReSID}, ETEGRec~\citep{liu2025ETEGRec}, DIGER~\citep{fu2026DIGER}, \textcolor{blue}{UniGRec~\citep{li2026UniGRec}}, and ActionPiece~\citep{Hou2025Actionpiece}; (3) \textbf{Hybrid Recommendation}: LIGER~\citep{yang2024LIGER} and MemGen-GR ~\citep{ding2026MemGen-GR}.
Detailed descriptions and implementation details of these baselines, together with additional comparisons including LLM-based GR approaches, are provided in Appendix~\ref{app:baselines}.


\paragraph{Implementation Details.}
We run each method on the Amazon Reviews 2014 benchmarks with three random
seeds, i.e., $\{2024,2025,2026\}$.
Method-specific configurations and further implementation details are provided
in Appendix~\ref{app:implementation_details}.

\subsection{Main Results}
\label{app:main_results}

\begin{table}[t]
\centering
\caption{
Performance comparison on the Amazon Reviews 2014 benchmarks,
averaged over three random seeds.
Percentage rows report relative improvements over the corresponding baseline. ``Baseline + DEGET'' applies DEGET's progressive transfer stages while
retaining the original SID tokenizer of the baseline methods, such as ``TIGER + DEGET''.
Standard deviations and results at $K=20$ are provided in
Appendix~\ref{app:full_results}.
}
\label{tab:main_results}
\resizebox{\linewidth}{!}{%
\begin{tabular}{l*{12}{c}}
\toprule
\multicolumn{1}{c}{\multirow{2}{*}{\textbf{Methods}}}
& \multicolumn{4}{c}{\textbf{Beauty}}
& \multicolumn{4}{c}{\textbf{Sports}}
& \multicolumn{4}{c}{\textbf{Toys}} \\
\cmidrule(lr){2-5}
\cmidrule(lr){6-9}
\cmidrule(lr){10-13}
&
\textbf{R@5} & \textbf{R@10} & \textbf{N@5} & \textbf{N@10}
& \textbf{R@5} & \textbf{R@10} & \textbf{N@5} & \textbf{N@10}
& \textbf{R@5} & \textbf{R@10} & \textbf{N@5} & \textbf{N@10} \\
\midrule
\multicolumn{13}{c}{\textbf{\textit{Dense Recommendation}}} \\

SASRec
& 0.0411 & 0.0641 & 0.0260 & 0.0333
& 0.0224 & 0.0354 & 0.0146 & 0.0188
& 0.0497 & 0.0727 & 0.0333 & 0.0408 \\

FDSA
& 0.0240 & 0.0397 & 0.0152 & 0.0202
& 0.0153 & 0.0255 & 0.0101 & 0.0133
& 0.0321 & 0.0479 & 0.0217 & 0.0268 \\

BERT4Rec
& 0.0272 & 0.0429 & 0.0176 & 0.0226
& 0.0118 & 0.0202 & 0.0073 & 0.0101
& 0.0224 & 0.0360 & 0.0147 & 0.0191 \\

S$^3$-Rec
& 0.0378 & 0.0634 & 0.0236 & 0.0319
& 0.0235 & 0.0379 & 0.0155 & 0.0201
& 0.0362 & 0.0584 & 0.0229 & 0.0300 \\

LIGER (Dense)
& \underline{0.0546} & \underline{0.0861} & \underline{0.0354} & \underline{0.0455}
& 0.0303 & \underline{0.0485} & 0.0196 & \underline{0.0254}
& 0.0526 & \underline{0.0876} & 0.0322 & 0.0434 \\

\midrule
\multicolumn{13}{c}{\textbf{\textit{Generative Recommendation}}} \\

TIGER
& 0.0435 & 0.0673 & 0.0291 & 0.0367
& 0.0283 & 0.0432 & 0.0183 & 0.0231
& 0.0422 & 0.0659 & 0.0279 & 0.0355 \\

LETTER
& 0.0476 & 0.0723 & 0.0329 & 0.0409
& 0.0264 & 0.0409 & 0.0170 & 0.0216
& 0.0424 & 0.0641 & 0.0279 & 0.0348 \\

EAGER
& 0.0448 & 0.0665 & 0.0304 & 0.0373
& 0.0240 & 0.0377 & 0.0154 & 0.0198
& 0.0462 & 0.0656 & 0.0323 & 0.0385 \\

UNGER
& 0.0433 & 0.0677 & 0.0283 & 0.0362
& 0.0259 & 0.0408 & 0.0166 & 0.0214
& 0.0416 & 0.0665 & 0.0268 & 0.0348 \\

ReSID
& 0.0475 & 0.0739 & 0.0321 & 0.0405
& 0.0273 & 0.0432 & 0.0178 & 0.0229
& 0.0407 & 0.0635 & 0.0267 & 0.0341 \\

ETEGRec
& 0.0497 & 0.0759 & 0.0334 & 0.0419
& 0.0287 & 0.0455 & 0.0183 & 0.0237
& 0.0438 & 0.0682 & 0.0283 & 0.0362 \\

DIGER
& 0.0460 & 0.0694 & 0.0302 & 0.0377
& 0.0263 & 0.0409 & 0.0169 & 0.0216
& 0.0418 & 0.0660 & 0.0271 & 0.0349 \\

LIGER (GR)
& 0.0499 & 0.0775 & 0.0324 & 0.0413
& 0.0290 & 0.0457 & 0.0184 & 0.0238
& 0.0464 & 0.0751 & 0.0295 & 0.0387 \\

\textcolor{blue}{UniGRec}
& \textcolor{blue}{0.0493} & \textcolor{blue}{0.0738} & \textcolor{blue}{0.0333} & \textcolor{blue}{0.0412}
& \textcolor{blue}{0.0302} & \textcolor{blue}{0.0454} & \textcolor{blue}{0.0199} & \textcolor{blue}{0.0247}
& \textcolor{blue}{0.0450} & \textcolor{blue}{0.0696} & \textcolor{blue}{0.0300} & \textcolor{blue}{0.0379} \\

ActionPiece
& 0.0507 & 0.0772 & 0.0339 & 0.0424
& \underline{0.0304} & 0.0473 & 0.0200 & \underline{0.0254}
& 0.0462 & 0.0729 & 0.0303 & 0.0389 \\

\midrule
\multicolumn{13}{c}{\textbf{\textit{Hybrid Recommendation}}} \\

LIGER
& 0.0532 & 0.0830 & 0.0348 & 0.0444
& \underline{0.0304} & 0.0480 & 0.0197 & 0.0253
& 0.0510 & 0.0838 & 0.0314 & 0.0420 \\

MemGen-GR
& 0.0502 & 0.0748 & 0.0342 & 0.0421
& 0.0300 & 0.0462 & \underline{0.0201} & 0.0253
& \underline{0.0546} & 0.0796 & \textbf{0.0383} & \underline{0.0464} \\

\midrule
\multicolumn{13}{c}{\textbf{\textit{Ours (GR)}}} \\

\rowcolor{degetARmain}
\textbf{DEGET}
& \textbf{0.0577} & \textbf{0.0907} & \textbf{0.0377} & \textbf{0.0483}
& \textbf{0.0344} & \textbf{0.0528} & \textbf{0.0222} & \textbf{0.0281}
& \textbf{0.0601} & \textbf{0.0937} & \underline{0.0378} & \textbf{0.0486} \\

\textit{vs.} LIGER
& $\uparrow$ 8.46\% & $\uparrow$ 9.28\% & $\uparrow$ 8.33\% & $\uparrow$ 8.78\%
& $\uparrow$ 13.16\% & $\uparrow$ 10.00\% & $\uparrow$ 12.69\% & $\uparrow$ 11.07\%
& $\uparrow$ 17.84\% & $\uparrow$ 11.81\% & $\uparrow$ 20.38\% & $\uparrow$ 15.71\% \\

\rowcolor{degetARlight}
TIGER + \textbf{DEGET}
& 0.0524 & 0.0824 & 0.0340 & 0.0436
& 0.0323 & 0.0506 & 0.0206 & 0.0265
& 0.0545 & 0.0869 & 0.0355 & 0.0460 \\

\textit{vs.} TIGER
& $\uparrow$ 20.46\% & $\uparrow$ 22.44\% & $\uparrow$ 16.84\% & $\uparrow$ 18.80\%
& $\uparrow$ 14.13\% & $\uparrow$ 17.13\% & $\uparrow$ 12.57\% & $\uparrow$ 14.72\%
& $\uparrow$ 29.15\% & $\uparrow$ 31.87\% & $\uparrow$ 27.24\% & $\uparrow$ 29.58\% \\

\rowcolor{degetARlight}
ActionPiece + \textbf{DEGET}
& 0.0549 & 0.0874 & 0.0363 & 0.0468
& 0.0345 & 0.0532 & 0.0227 & 0.0287
& 0.0556 & 0.0867 & 0.0351 & 0.0451 \\

\textit{vs.} ActionPiece
& $\uparrow$ 8.28\% & $\uparrow$ 13.21\% & $\uparrow$ 7.08\% & $\uparrow$ 10.38\%
& $\uparrow$ 13.49\% & $\uparrow$ 12.47\% & $\uparrow$ 13.50\% & $\uparrow$ 12.99\%
& $\uparrow$ 20.35\% & $\uparrow$ 18.93\% & $\uparrow$ 15.84\% & $\uparrow$ 15.94\% \\
\bottomrule
\end{tabular}%
}
\end{table}

As shown in Table~\ref{tab:main_results}, DEGET achieves better overall performance than dense, hybrid, and generative recommendation baselines across the three datasets.
Notably, LIGER (Dense) generally outperforms existing GR
baselines, whereas DEGET consistently surpasses this dense
baseline, highlighting the value of DR pretraining for
improving generative recommendation.
DEGET also outperforms LIGER and MemGen-GR overall, with
an average relative NDCG@10 improvement of 11.86\% over LIGER.
These results show that progressive transfer enables GR to exploit DR knowledge internally, outperforming hybrid methods that use semantic item representations with dense reranking or directly ensemble DR and GR predictions.
Its gains over GR methods that incorporate collaborative
signals into SID learning further highlight the benefit
of extending DR knowledge beyond tokenization to user
preference modeling and SID generation.
Moreover, applying DEGET to TIGER and ActionPiece consistently
improves both methods while retaining their original
tokenizers, with average relative NDCG@10 gains of 21.03\%
and 13.10\%, respectively.
These improvements demonstrate that progressive transfer
complements different tokenization strategies.

\subsection{Ablation Study}
\label{ablation}
\paragraph{Effectiveness of Progressive Transfer.}
We assess the contribution of each transfer stage in
Table~\ref{tab:stage_ablation}.
Full DEGET outperforms all generative ablations and achieves
performance comparable to DE.
Without T, \emph{DE}+\emph{GE} remains substantially below DE,
while skipping GE (\emph{DE}+\emph{T}) consistently reduces
performance relative to full DEGET, highlighting the
complementary roles of GE and T in progressively connecting
semantic--collaborative item representations, user preference
representations, and SID token embeddings.
Notably, \emph{DE}+\emph{T} consistently outperforms \emph{T},
which adds projected semantic representations to SID inputs
without dense pretraining, showing that learning DR knowledge
provides benefits beyond incorporating item semantics
into history encoding.

\begin{table}[!t]
\begingroup
\centering
\caption{
Ablation study of progressive dense-to-generative transfer
on the Amazon Reviews 2014 benchmarks, averaged over three
random seeds.
DE provides the pretrained DR foundation.
}
\label{tab:stage_ablation}

\resizebox{\linewidth}{!}{%
\begin{tabular}{l*{12}{c}}
\toprule

\multicolumn{1}{c}{\multirow{2}{*}{\textbf{Variants}}}
& \multicolumn{4}{c}{\textbf{Beauty}}
& \multicolumn{4}{c}{\textbf{Sports}}
& \multicolumn{4}{c}{\textbf{Toys}} \\

\cmidrule(lr){2-5}
\cmidrule(lr){6-9}
\cmidrule(lr){10-13}

&
\textbf{N@5} & \textbf{N@10} & \textbf{R@5} & \textbf{R@10}
& \textbf{N@5} & \textbf{N@10} & \textbf{R@5} & \textbf{R@10}
& \textbf{N@5} & \textbf{N@10} & \textbf{R@5} & \textbf{R@10} \\

\midrule

\emph{DE} 
& 0.0359 & \underline{0.0469} & \underline{0.0561} & \underline{0.0905}
& \textbf{0.0224} & \textbf{0.0286} & \underline{0.0342} & \textbf{0.0537}
& \underline{0.0374} & \textbf{0.0486} & \textbf{0.0602} & \textbf{0.0950} \\

\emph{DE} + \emph{GE}
& 0.0283 & 0.0374 & 0.0445 & 0.0728
& 0.0161 & 0.0209 & 0.0253 & 0.0404
& 0.0278 & 0.0363 & 0.0455 & 0.0720 \\

\emph{DE} + \emph{T}
& \underline{0.0363} & 0.0462 & 0.0557 & 0.0865
& 0.0214 & 0.0274 & 0.0326 & 0.0512
& 0.0345 & \underline{0.0442} & 0.0543 & 0.0846 \\

\emph{T}
& 0.0312 & 0.0387 & 0.0459 & 0.0693
& 0.0187 & 0.0237 & 0.0280 & 0.0437
& 0.0301 & 0.0376 & 0.0451 & 0.0684 \\

\rowcolor{degetARmain}
\textbf{\emph{DE} + \emph{GE} + \emph{T}}
& \textbf{0.0377} & \textbf{0.0483}
& \textbf{0.0577} & \textbf{0.0907}
& \underline{0.0222} & \underline{0.0281}
& \textbf{0.0344} & \underline{0.0528}
& \textbf{0.0378} & \textbf{0.0486}
& \underline{0.0601} & \underline{0.0937} \\

\bottomrule
\end{tabular}%
}
\par
\endgroup
\medskip

\begingroup
\centering
\caption{
Effects of SID construction and item representations in DEGET on the 2014 benchmarks, averaged over three random seeds. We compare the SID construction between TIGER and our proposed DE-stage. \textit{Item Rep.} denotes the item representations added to the SID embeddings for prediction, including the original semantic representations (\textit{Semantic}), our proposed semantic--collaborative representations (\textit{DEGET-Rep}), or no additional representations (``--'').
}
\label{tab:sid_rep_ablation}

\scriptsize
\begin{adjustbox}{max width=\linewidth}
\begin{tabular}{ll*{12}{c}}
\toprule

\multicolumn{2}{c}{\textbf{Input}}
& \multicolumn{4}{c}{\textbf{Beauty}}
& \multicolumn{4}{c}{\textbf{Sports}}
& \multicolumn{4}{c}{\textbf{Toys}} \\

\cmidrule(lr){1-2}
\cmidrule(lr){3-6}
\cmidrule(lr){7-10}
\cmidrule(lr){11-14}

\textbf{SID} & \textbf{Item Rep.}
& \textbf{N@5} & \textbf{N@10} & \textbf{R@5} & \textbf{R@10}
& \textbf{N@5} & \textbf{N@10} & \textbf{R@5} & \textbf{R@10}
& \textbf{N@5} & \textbf{N@10} & \textbf{R@5} & \textbf{R@10} \\

\midrule

TIGER-SID & --
& 0.0282 & 0.0360 & 0.0427 & 0.0667
& 0.0161 & 0.0212 & 0.0255 & 0.0415
& 0.0272 & 0.0351 & 0.0422 & 0.0669 \\

TIGER-SID & Semantic
& 0.0314 & 0.0405 & 0.0483 & 0.0768
& 0.0187 & 0.0243 & 0.0290 & 0.0463
& 0.0306 & 0.0397 & 0.0477 & 0.0759 \\

TIGER-SID & DEGET-Rep
& 0.0340 & 0.0436 & 0.0524 & 0.0824
& 0.0206 & 0.0266 & 0.0319 & \underline{0.0507}
& \underline{0.0355} & \underline{0.0460} & \underline{0.0545} & \underline{0.0869} \\

\midrule

DEGET-SID & --
& \underline{0.0343} & \underline{0.0442} & \underline{0.0528} & \underline{0.0839}
& \underline{0.0210} & \underline{0.0269} & \underline{0.0325} & \underline{0.0507}
& 0.0334 & 0.0431 & 0.0537 & 0.0837 \\

DEGET-SID & Semantic
& 0.0323 & 0.0416 & 0.0494 & 0.0786
& 0.0202 & 0.0259 & 0.0307 & 0.0487
& 0.0323 & 0.0415 & 0.0512 & 0.0798 \\

\rowcolor{degetARmain}
\textbf{DEGET-SID} & \textbf{DEGET-Rep}
& \textbf{0.0377} & \textbf{0.0483}
& \textbf{0.0577} & \textbf{0.0907}
& \textbf{0.0222} & \textbf{0.0281}
& \textbf{0.0344} & \textbf{0.0528}
& \textbf{0.0378} & \textbf{0.0486}
& \textbf{0.0601} & \textbf{0.0937} \\

\bottomrule
\end{tabular}
\end{adjustbox}
\par
\endgroup
\medskip

\begingroup
\centering
\caption{\textcolor{blue}{
Ablation of input expansion in T-stage history encoding on Amazon
Reviews 2014, averaged over three random seeds.
\textit{Item Position} denotes the number of input positions per item,
where $L$ is the SID length.
\textit{Item Rep} uses the same frozen dense representation at each
position, and \textit{Item Rep + SID} adds the corresponding SID token
embedding.
}}
\label{tab:t_history_ablation}
\resizebox{\linewidth}{!}{%
\begin{tabular}{lc*{12}{c}}
\toprule
\multirow{2}{*}{\textbf{Input}}
& \multirow{2}{*}{\textbf{Item Position}}
& \multicolumn{4}{c}{\textbf{Beauty}}
& \multicolumn{4}{c}{\textbf{Sports}}
& \multicolumn{4}{c}{\textbf{Toys}} \\
\cmidrule(lr){3-6}
\cmidrule(lr){7-10}
\cmidrule(lr){11-14}
& &
\textbf{N@5} & \textbf{N@10} & \textbf{R@5} & \textbf{R@10}
& \textbf{N@5} & \textbf{N@10} & \textbf{R@5} & \textbf{R@10}
& \textbf{N@5} & \textbf{N@10} & \textbf{R@5} & \textbf{R@10} \\
\midrule
Item Rep & $1$
& \underline{0.0349} & \underline{0.0454} & \underline{0.0541} & \underline{0.0869}
& \underline{0.0218} & \textbf{0.0281} & \underline{0.0336} & \underline{0.0526}
& \underline{0.0346} & \underline{0.0450} & \underline{0.0551} & \underline{0.0873} \\

Item Rep & $L$
& 0.0335 & 0.0433 & 0.0525 & 0.0828
& 0.0209 & \underline{0.0270} & 0.0322 & 0.0512
& 0.0337 & 0.0440 & 0.0540 & 0.0859 \\

\rowcolor{degetARmain}
\textbf{Item Rep + SID} & $L$
& \textbf{0.0377} & \textbf{0.0483} & \textbf{0.0577} & \textbf{0.0907}
& \textbf{0.0222} & \textbf{0.0281} & \textbf{0.0344} & \textbf{0.0528}
& \textbf{0.0378} & \textbf{0.0486} & \textbf{0.0601} & \textbf{0.0937} \\
\bottomrule
\end{tabular}%
}
\par
\endgroup
\end{table}

\paragraph{DR Knowledge in SID Construction and History Encoding.}
Table~\ref{tab:sid_rep_ablation} evaluates the contributions of DR knowledge to SID construction and history encoding. Combining DEGET-SID with DEGET-Rep achieves the best performance across all datasets and metrics, demonstrating the complementary
benefits of transferring DR knowledge through SIDs and dense item anchors.
DEGET-SID consistently outperforms TIGER-SID for each choice of item representations, 
while adding DEGET-Rep improves performance with SIDs held fixed.
These results show that DR knowledge benefits both SID construction and history encoding.
In contrast, adding the original semantic representations reduces performance with DEGET-SID, highlighting the importance of adapting semantic item representations through DR supervision before using them as item-level anchors in history encoding.

\begingroup
\color{blue}
\paragraph{Role of Input Expansion in History Encoding.}
To separate the effect of input expansion from that of SID embeddings,
we vary the GE-stage history inputs in the T-stage.
The variant that retains the dense history inputs outperforms the
generative baselines and generally surpasses the hybrid baselines in
Table~\ref{tab:main_results}, suggesting that transferred DR knowledge
benefits SID generation even without input expansion.
In Table~\ref{tab:t_history_ablation}, repeating each item representation
across $L$ positions yields the weakest results, as the additional
positions carry the same item features.
Adding SID embeddings at the same input length yields the best results
across all datasets and metrics. This highlights how SID tokens complement dense item representations:
they represent historical items with shared hierarchical codes drawn
from the decoder's output vocabulary, giving the encoder a basis for
modeling fine-grained patterns across items. For further comparisons of the DE-stage, please see Appendix~\ref{app:de_vs_deget}.
\par
\endgroup

\subsection{Understanding Progressive Dense-to-Generative Transfer}
\label{sec:understanding_transfer}
\label{app:understanding_transfer}

\begin{figure}[htbp]
    \centering
    \includegraphics[width=\linewidth]{
        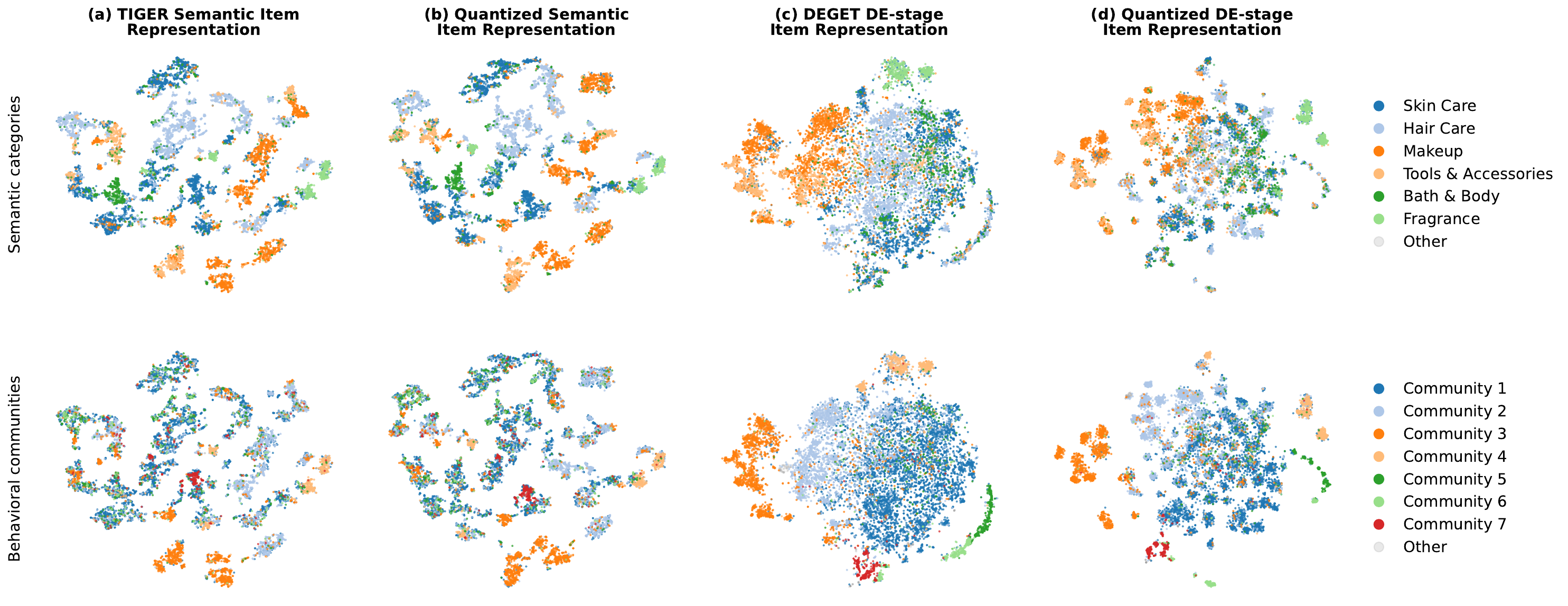
    }
    \caption{
    t-SNE visualization of item representations before and
    after residual quantization on Beauty.
    (a)--(b) TIGER's RQ-VAE encoder outputs and their quantized
    counterparts; (c)--(d) DEGET's DE-stage item representations
    and their quantized counterparts.
    The same items are colored by metadata categories
    (top) and behavioral communities (bottom).
    }
    \label{fig:tokenizer_geometry}
\end{figure}

\paragraph{Semantic and Collaborative Structure in SID Construction.}
To examine whether DR knowledge is transferred into SIDs,
we visualize item representations before and after
residual quantization.
Figure~\ref{fig:tokenizer_geometry} suggests that DEGET's
SIDs capture collaborative item relationships alongside
item semantics.
Both methods use the same RQ-VAE architecture and semantic
reconstruction target, while DEGET quantizes item
representations previously optimized through DR supervision.
Specifically, the bottom row colors items by behavioral
communities identified through Louvain community detection
on a weighted item co-occurrence graph constructed from
training histories.
Compared with TIGER, DEGET exhibits more coherent grouping
under both behavioral and semantic coloring before and
after quantization, with clearer behavioral communities
and recognizable category structure.
These observations suggest that collaborative signals
and item semantics coexist in the learned item representations.
Since each quantized representation is the sum of the
RQ codewords selected by an item's SID before decoding,
these results provide qualitative evidence that
collaborative relationships learned through dense matching
are incorporated into SID construction.

\begin{wrapfigure}{r}{0.5\linewidth}
    \centering
    \includegraphics[width=\linewidth]{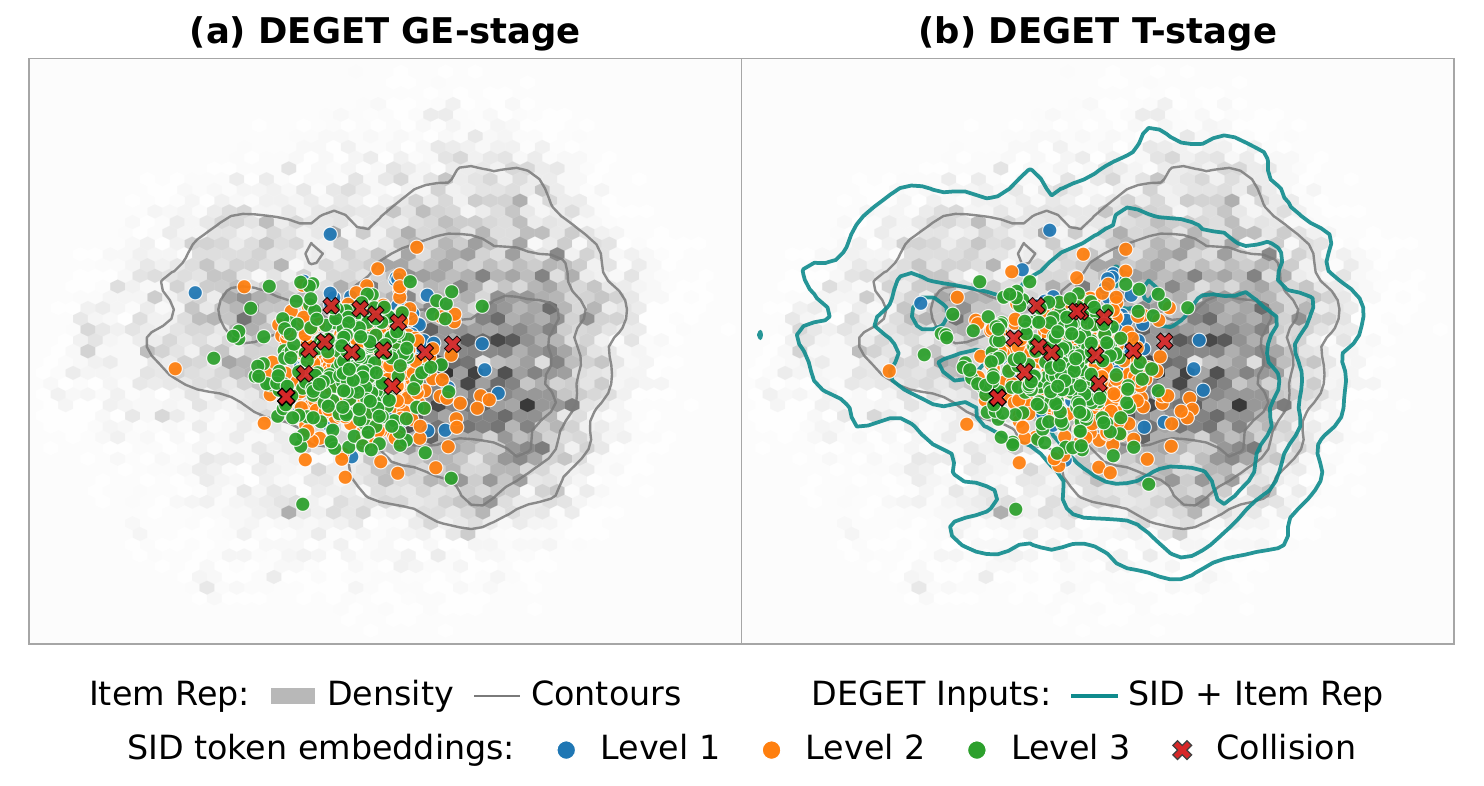}
    \caption{
    PCA of SID embeddings and history inputs across the GE and T stages on Beauty.
    All vectors are L2-normalized and projected using the same PCA fitted to DE-stage item representations.
    }
    \label{fig:sid_grounding}
\end{wrapfigure}

\paragraph{SID Grounding across Transfer Stages.}
To examine SID grounding through DR knowledge, we visualize
shared SID embeddings and history inputs alongside DE-stage
item representations in Figure~\ref{fig:sid_grounding}.
In GE, SID embeddings learned through generation conditioned
on history representations from the frozen DE-stage encoder
are concentrated within the projected item distribution.
Individual tokens are shared across items, so the vocabulary
need not reproduce the full distribution of item representations.
From GE to T, the projected vocabulary distribution remains
broadly similar, while SID + Item Rep inputs extend across
a broader region overlapping the item distribution.
For items sharing a token, its embedding is combined with
their respective $\mathbf{v}_i$, introducing item-specific
semantic--collaborative context into history encoding.
This explains the broader input distribution despite the
continued concentration of the shared vocabulary.
These patterns suggest that the SID embeddings learned in GE
provide a consistent representational basis for T, while
DR item representations contribute complementary
item-level distinctions.

\begin{figure}[t]
    \centering
    \begin{tabular*}{\linewidth}{@{}c@{\extracolsep{\fill}}c@{}}
        \raisebox{\dimexpr\ht\strutbox-\height\relax}{%
            \includegraphics[width=0.48\linewidth]
            {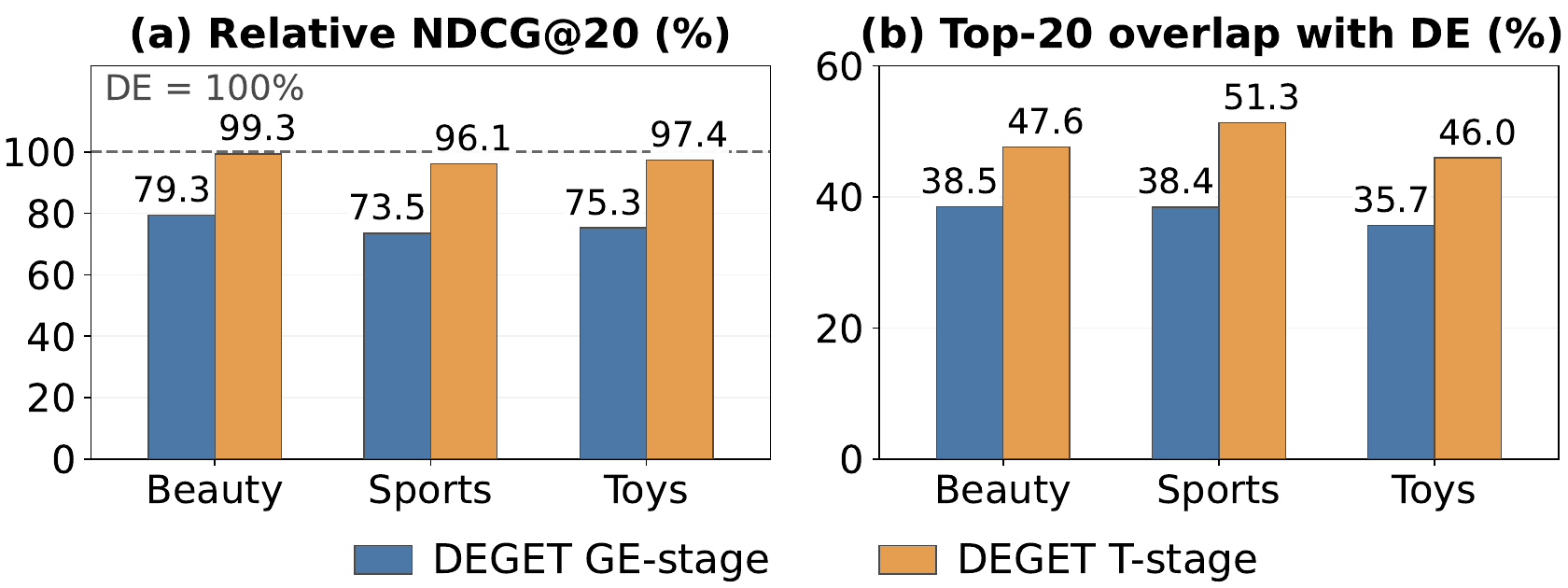}%
        }
        &
        \raisebox{\dimexpr\ht\strutbox-\height\relax}{%
            \includegraphics[width=0.48\linewidth]
            {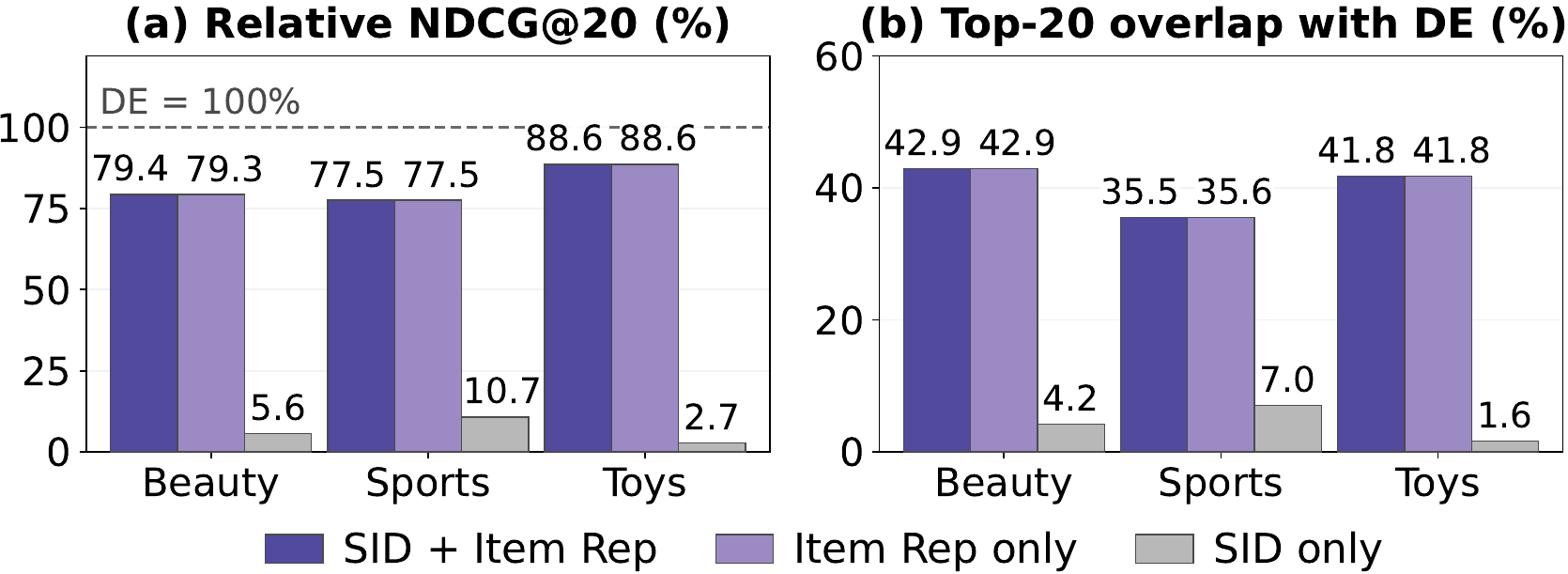}%
        }
        \\
        \begin{minipage}[t]{0.48\linewidth}
            \caption{
            Ranking and retrieval: DR vs. GR.
            (a) Relative NDCG@20: NDCG@20 of GE and T stages divided by that of DE.
            (b) Top-20 overlap with DE: rate of retrieved items shared.
            }
            \label{fig:cross_dataset_prefix_survival}
        \end{minipage}
        &
        \begin{minipage}[t]{0.48\linewidth}
            \caption{
            DR capability retained by the T-stage encoder.
            (a) Relative NDCG@20: NDCG@20 of T divided by that of DE.
            (b) Top-20 Overlap with DE: rate of top-20 retrieved items shared.
            }
            \label{fig:encoder_dense_capability}
        \end{minipage}
    \end{tabular*}
\end{figure}

\paragraph{Transfer of DR Capability to GR.}
To assess how effectively DR capability transfers to GR,
we compare GE and T with DE in ranking and retrieval,
using beam size 20 for SID generation.
Figure~\ref{fig:cross_dataset_prefix_survival}(a) shows that,
averaged across the three datasets, T achieves a relative
NDCG@20 of approximately 97.6\%, compared with 76.0\% for GE.
Figure~\ref{fig:cross_dataset_prefix_survival}(b) shows that
top-20 overlap with DE increases from 37.5\% in GE to
48.3\% in T.
These results demonstrate that GE expresses the DR knowledge
learned in DE and highlight the role of the T-stage in
narrowing the performance gap between dense matching and
SID generation, suggesting that DR knowledge is progressively internalized during transfer.
Notably, T achieves ranking performance close to DE
while sharing only about half of its top-20 items.
These results further indicate that DEGET internalizes
the full-catalog discriminative capability of DR within
autoregressive generation, enabling a substantive transition
from dense matching to generation. 

\paragraph{Retention of DR Capability in the Encoder.}
To assess how much DR capability the encoder retains after transfer,
we evaluate the T-stage encoder with the original DE-stage prediction
head without retraining.
Across the three datasets, SID + Item Rep retains approximately
81.8\% of DE's NDCG@20 and shares 40.1\% of its top-20 items
(Figure~\ref{fig:encoder_dense_capability}).
\emph{Item Rep only} closely matches SID + Item Rep on both metrics,
indicating that adding hierarchical SID information does not impair
the encoder's ability to model individual user preferences for recommendation.
Both metrics drop sharply when histories are encoded using SIDs alone,
indicating that SIDs alone have difficulty modeling the personalized
preferences captured by dense matching.
This contrast highlights the value of frozen semantic--collaborative
item representations as item-level anchors: by grounding history
inputs in the item space learned during DR pretraining, they help
the encoder retain its ability to model personalized preferences
after transfer to GR.
\par

\begin{wrapfigure}{r}{0.4\linewidth}
    \centering
    \includegraphics[width=\linewidth]
    {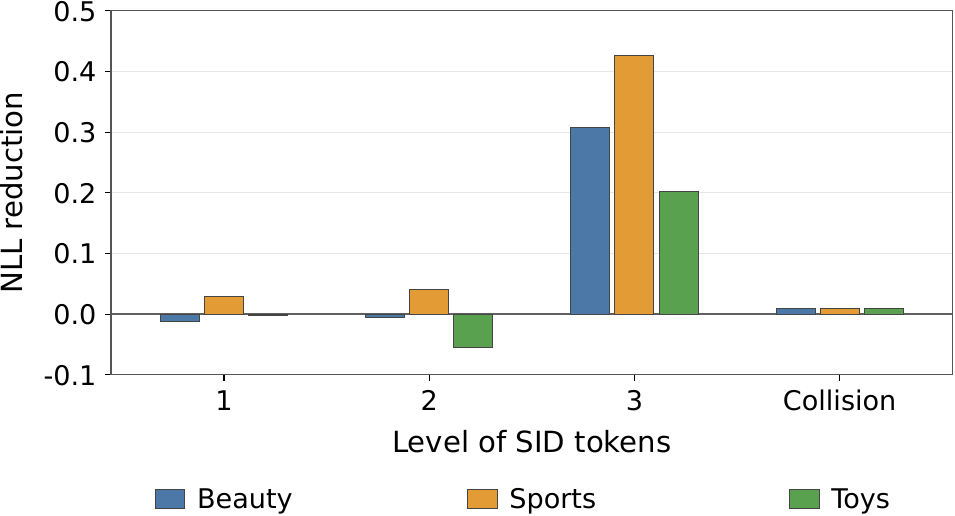}
    \caption{
    NLL reduction from the GE-stage
    to the T-stage at each SID level.
    Values denote $\mathrm{NLL}_{\mathrm{GE}}-
    \mathrm{NLL}_{\mathrm{T}}$. Positive values indicate improvement.
    }
    \label{fig:cross_dataset_shared_vocabulary_specialization}
    \par
\end{wrapfigure}

\paragraph{SID Prediction across Transfer Stages.}
\label{app:sid_token_prediction}
To identify which parts of SID generation improve from GE to T,
we compare the two stages using target-token negative log-likelihood
(NLL) under teacher forcing.
Figure~\ref{fig:cross_dataset_shared_vocabulary_specialization}
shows that, across all three datasets, the NLL reduction from GE to T
is largest for the third residual code, indicating better prediction
of this code given the same first two ground-truth tokens.
NLL changes are much smaller at the first two levels, which encode
coarser item information~\citep{rajput2023TIGER}, and the collision
token exhibits only a small reduction.
Moreover, the log-likelihood of a complete SID is the sum of its
conditional token log-likelihoods, so the third-level reduction
accounts for most of the improvement in target-SID log-likelihood.
The gains from GE to T thus lie primarily in predicting the SID token
at the finest residual quantization level, which helps distinguish
items sharing the same prefix.
\par
\section{Conclusion}


We proposed \textbf{DEGET}, a progressive dense-to-generative
transfer framework for GR.
Through an Encode-Express-Internalize process, DEGET transfers DR knowledge into
GR's native encoder-decoder architecture while preserving purely generative inference.
Experiments on real-world datasets demonstrate its
effectiveness.
Our analyses further show that DR knowledge remains usable within the adapted encoder and is expressed in generative predictions, supporting DR as a foundation for learning stronger generative recommenders.

\subsection*{AI use statement}


In this work, we used generative AI tools solely to assist with writing and polishing the manuscript. 
Although ChatGPT assisted with proofreading and language refinement, the authors independently developed the research ideas and conceptual design, conducted all data analyses, and made all final decisions.
We have reviewed all AI-assisted content and take responsibility for the final content of this work.

\subsection*{Ethics statement}
This work adheres to the ICLR Code of Ethics. Our research does not involve human subjects or
sensitive personal data. Although we use some user interaction data, it is anonymized and publicly available and does not contain any personally identifiable information. Moreover, we strictly follow
the usage guidelines set by the dataset providers.


\bibliography{DEGET_red}

@article{zhao2024dense_survey,
  author       = {Wayne Xin Zhao and
                  Jing Liu and
                  Ruiyang Ren and
                  Ji{-}Rong Wen},
  title        = {Dense Text Retrieval Based on Pretrained Language Models: {A} Survey},
  journal      = {{ACM} Trans. Inf. Syst.},
  volume       = {42},
  number       = {4},
  pages        = {89:1--89:60},
  year         = {2024},
  url          = {https://doi.org/10.1145/3637870},
  doi          = {10.1145/3637870},
  bibsource    = {dblp computer science bibliography, https://dblp.org}
}

@inproceedings{qiu2022DuoRec,
  author       = {Ruihong Qiu and
                  Zi Huang and
                  Hongzhi Yin and
                  Zijian Wang},
  editor       = {K. Selcuk Candan and
                  Huan Liu and
                  Leman Akoglu and
                  Xin Luna Dong and
                  Jiliang Tang},
  title        = {Contrastive Learning for Representation Degeneration Problem in Sequential
                  Recommendation},
  booktitle    = {{WSDM} '22: The Fifteenth {ACM} International Conference on Web Search
                  and Data Mining, Virtual Event / Tempe, AZ, USA, February 21 - 25,
                  2022},
  pages        = {813--823},
  publisher    = {{ACM}},
  year         = {2022},
  url          = {https://doi.org/10.1145/3488560.3498433},
  doi          = {10.1145/3488560.3498433},
  bibsource    = {dblp computer science bibliography, https://dblp.org}
}

@article{li2025generative_survey,
  author       = {Xiaoxi Li and
                  Jiajie Jin and
                  Yujia Zhou and
                  Yuyao Zhang and
                  Peitian Zhang and
                  Yutao Zhu and
                  Zhicheng Dou},
  title        = {From Matching to Generation: {A} Survey on Generative Information
                  Retrieval},
  journal      = {{ACM} Trans. Inf. Syst.},
  volume       = {43},
  number       = {3},
  pages        = {83:1--83:62},
  year         = {2025},
  url          = {https://doi.org/10.1145/3722552},
  doi          = {10.1145/3722552},
  bibsource    = {dblp computer science bibliography, https://dblp.org}
}

@inproceedings{rajput2023TIGER,
  author       = {Shashank Rajput and
                  Nikhil Mehta and
                  Anima Singh and
                  Raghunandan Hulikal Keshavan and
                  Trung Vu and
                  Lukasz Heldt and
                  Lichan Hong and
                  Yi Tay and
                  Vinh Q. Tran and
                  Jonah Samost and
                  Maciej Kula and
                  Ed H. Chi and
                  Mahesh Sathiamoorthy},
  editor       = {Alice Oh and
                  Tristan Naumann and
                  Amir Globerson and
                  Kate Saenko and
                  Moritz Hardt and
                  Sergey Levine},
  title        = {Recommender Systems with Generative Retrieval},
  booktitle    = {Advances in Neural Information Processing Systems 36: Annual Conference
                  on Neural Information Processing Systems 2023, NeurIPS 2023, New Orleans,
                  LA, USA, December 10 - 16, 2023},
  year         = {2023},
  url          = {http://papers.nips.cc/paper\_files/paper/2023/hash/20dcab0f14046a5c6b02b61da9f13229-Abstract-Conference.html},
  bibsource    = {dblp computer science bibliography, https://dblp.org}
}

@article{xiao2025UNGER,
author = {Xiao, Longtao and Wang, Haozhao and Wang, Cheng and Ji, Linfei and Wang, Yifan and Zhu, Jieming and Dong, Zhenhua and Zhang, Rui and Li, Ruixuan},
title = {UNGER: Generative Recommendation with A Unified Code via Semantic and Collaborative Integration},
year = {2025},
issue_date = {February 2026},
publisher = {Association for Computing Machinery},
address = {New York, NY, USA},
volume = {44},
number = {2},
issn = {1046-8188},
url = {https://doi.org/10.1145/3773771},
doi = {10.1145/3773771},
journal = {ACM Trans. Inf. Syst.},
month = dec,
articleno = {31},
numpages = {31}
}

@inproceedings{lee2022RQVAE,
  author       = {Doyup Lee and
                  Chiheon Kim and
                  Saehoon Kim and
                  Minsu Cho and
                  Wook{-}Shin Han},
  title        = {Autoregressive Image Generation using Residual Quantization},
  booktitle    = {{IEEE/CVF} Conference on Computer Vision and Pattern Recognition,
                  {CVPR} 2022, New Orleans, LA, USA, June 18-24, 2022},
  pages        = {11513--11522},
  publisher    = {{IEEE}},
  year         = {2022},
  url          = {https://doi.org/10.1109/CVPR52688.2022.01123},
  doi          = {10.1109/CVPR52688.2022.01123},
  bibsource    = {dblp computer science bibliography, https://dblp.org}
}

@article{yang2024LIGER,
  author       = {Liu Yang and
                  Fabian Paischer and
                  Kaveh Hassani and
                  Jiacheng Li and
                  Shuai Shao and
                  Zhang Gabriel Li and
                  Yun He and
                  Xue Feng and
                  Nima Noorshams and
                  Sem Park and
                  Bo Long and
                  Robert D. Nowak and
                  Xiaoli Gao and
                  Hamid Eghbalzadeh},
  title        = {Unifying Generative and Dense Retrieval for Sequential Recommendation},
  journal      = {Trans. Mach. Learn. Res.},
  volume       = {2025},
  year         = {2025},
  url          = {https://openreview.net/forum?id=jxdnFIsjCb},
  bibsource    = {dblp computer science bibliography, https://dblp.org}
}

@inproceedings{wu2024generative,
  author       = {Shiguang Wu and
                  Wenda Wei and
                  Mengqi Zhang and
                  Zhumin Chen and
                  Jun Ma and
                  Zhaochun Ren and
                  Maarten de Rijke and
                  Pengjie Ren},
  editor       = {Grace Hui Yang and
                  Hongning Wang and
                  Sam Han and
                  Claudia Hauff and
                  Guido Zuccon and
                  Yi Zhang},
  title        = {Generative Retrieval as Multi-Vector Dense Retrieval},
  booktitle    = {Proceedings of the 47th International {ACM} {SIGIR} Conference on
                  Research and Development in Information Retrieval, {SIGIR} 2024, Washington
                  DC, USA, July 14-18, 2024},
  pages        = {1828--1838},
  publisher    = {{ACM}},
  year         = {2024},
  url          = {https://doi.org/10.1145/3626772.3657697},
  doi          = {10.1145/3626772.3657697},
  bibsource    = {dblp computer science bibliography, https://dblp.org}
}

@inproceedings{fu2026DIGER,
author = {Fu, Junchen and Ge, Xuri and Karatzoglou, Alexandros and Arapakis, Ioannis and Verberne, Suzan and Jose, Joemon M. and Ren, Zhaochun},
title = {Differentiable Semantic ID for Generative Recommendation},
year = {2026},
isbn = {9798400725999},
publisher = {Association for Computing Machinery},
address = {New York, NY, USA},
url = {https://doi.org/10.1145/3805712.3809641},
doi = {10.1145/3805712.3809641},
booktitle = {Proceedings of the 49th International ACM SIGIR Conference on Research and Development in Information Retrieval},
pages = {369–379},
numpages = {11},
location = {Australia},
series = {SIGIR '26}
}

@article{liang2026ReSID,
  author       = {Yu Liang and
                  Zhongjin Zhang and
                  Yuxuan Zhu and
                  Kerui Zhang and
                  Zhiluohan Guo and
                  Wenhang Zhou and
                  Zonqi Yang and
                  Kangle Wu and
                  Yabo Ni and
                  Anxiang Zeng and
                  Cong Fu and
                  Jianxin Wang and
                  Jiazhi Xia},
  title        = {Rethinking Generative Recommender Tokenizer: Recsys-Native Encoding
                  and Semantic Quantization Beyond LLMs},
  journal      = {CoRR},
  volume       = {abs/2602.02338},
  year         = {2026},
  url          = {https://doi.org/10.48550/arXiv.2602.02338},
  doi          = {10.48550/ARXIV.2602.02338},
  eprinttype   = {arXiv},
  eprint       = {2602.02338},
  bibsource    = {dblp computer science bibliography, https://dblp.org}
}

@inproceedings{ding2026MemGen-GR,
author = {Ding, Yijie and Guo, Zitian and Li, Jiacheng and Peng, Letian and Shao, Shuai and Shao, Wei and Luo, Xiaoqiang and Simon, Luke and Shang, Jingbo and McAuley, Julian and Hou, Yupeng},
title = {On the Memorization and Generalization of Generative Recommendation},
year = {2026},
isbn = {9798400722592},
publisher = {Association for Computing Machinery},
address = {New York, NY, USA},
url = {https://doi.org/10.1145/3770855.3818148},
doi = {10.1145/3770855.3818148},
booktitle = {Proceedings of the 32nd ACM SIGKDD Conference on Knowledge Discovery and Data Mining V.2},
pages = {921–932},
numpages = {12},
location = {Republic of Korea},
series = {KDD '26}
}

@article{feng2026TS-Rec,
  author       = {Jiawei Feng and
                  Xiaoyu Kong and
                  Leheng Sheng and
                  Bin Wu and
                  Chao Yi and
                  Feifang Yang and
                  Xiang{-}Rong Sheng and
                  Han Zhu and
                  Xiang Wang and
                  Jiancan Wu and
                  Xiangnan He},
  title        = {Fine-grained Semantics Integration for Large Language Model-based
                  Recommendation},
  journal      = {CoRR},
  volume       = {abs/2602.22632},
  year         = {2026},
  url          = {https://doi.org/10.48550/arXiv.2602.22632},
  doi          = {10.48550/ARXIV.2602.22632},
  eprinttype   = {arXiv},
  eprint       = {2602.22632},
  bibsource    = {dblp computer science bibliography, https://dblp.org}
}

@article{kim2026IIRG,
  author       = {Sunwoo Kim and
                  Sunkyung Lee and
                  Clark Mingxuan Ju and
                  Donald Loveland and
                  Bhuvesh Kumar and
                  Kijung Shin and
                  Neil Shah and
                  Liam Collins},
  title        = {On the Memorization Behavior of LLMs in Generative Recommendation:
                  Observations, Implications, and Training Strategies},
  journal      = {CoRR},
  volume       = {abs/2606.17276},
  year         = {2026},
  url          = {https://doi.org/10.48550/arXiv.2606.17276},
  doi          = {10.48550/ARXIV.2606.17276},
  eprinttype   = {arXiv},
  eprint       = {2606.17276},
  bibsource    = {dblp computer science bibliography, https://dblp.org}
}

@article{he2026PAUSEREC,
  author       = {Yinhan He and
                  Liam Collins and
                  Bhuvesh Kumar and
                  Jundong Li and
                  Neil Shah and
                  Donald Loveland},
  title        = {Implicit Reasoning for Large Language Model-based Generative Recommendation},
  journal      = {CoRR},
  volume       = {abs/2606.14142},
  year         = {2026},
  url          = {https://doi.org/10.48550/arXiv.2606.14142},
  doi          = {10.48550/ARXIV.2606.14142},
  eprinttype   = {arXiv},
  eprint       = {2606.14142},
  bibsource    = {dblp computer science bibliography, https://dblp.org}
}

@inproceedings{wang2024LETTER,
author = {Wang, Wenjie and Bao, Honghui and Lin, Xinyu and Zhang, Jizhi and Li, Yongqi and Feng, Fuli and Ng, See-Kiong and Chua, Tat-Seng},
title = {Learnable Item Tokenization for Generative Recommendation},
year = {2024},
isbn = {9798400704369},
publisher = {Association for Computing Machinery},
address = {New York, NY, USA},
url = {https://doi.org/10.1145/3627673.3679569},
doi = {10.1145/3627673.3679569},
booktitle = {Proceedings of the 33rd ACM International Conference on Information and Knowledge Management},
pages = {2400–2409},
numpages = {10},
location = {Boise, ID, USA},
series = {CIKM '24}
}

@inproceedings{Hou2025Actionpiece,
author = {Hou, Yupeng and Ni, Jianmo and He, Zhankui and Sachdeva, Noveen and Kang, Wang-Cheng and Chi, Ed H. and McAuley, Julian and Cheng, Derek Zhiyuan},
title = {ActionPiece: contextually tokenizing action sequences for generative recommendation},
year = {2025},
publisher = {JMLR.org},
booktitle = {Proceedings of the 42nd International Conference on Machine Learning},
articleno = {941},
numpages = {21},
location = {Vancouver, Canada},
series = {ICML'25}
}

@article{zhong2025Pctx,
  author       = {Qiyong Zhong and
                  Jiajie Su and
                  Yunshan Ma and
                  Julian J. McAuley and
                  Yupeng Hou},
  title        = {Pctx: Tokenizing Personalized Context for Generative Recommendation},
  journal      = {CoRR},
  volume       = {abs/2510.21276},
  year         = {2025},
  url          = {https://doi.org/10.48550/arXiv.2510.21276},
  doi          = {10.48550/ARXIV.2510.21276},
  eprinttype   = {arXiv},
  eprint       = {2510.21276},
  bibsource    = {dblp computer science bibliography, https://dblp.org}
}

@inproceedings{liu2025ETEGRec,
  author       = {Enze Liu and
                  Bowen Zheng and
                  Cheng Ling and
                  Lantao Hu and
                  Han Li and
                  Wayne Xin Zhao},
  editor       = {Nicola Ferro and
                  Maria Maistro and
                  Gabriella Pasi and
                  Omar Alonso and
                  Andrew Trotman and
                  Suzan Verberne},
  title        = {Generative Recommender with End-to-End Learnable Item Tokenization},
  booktitle    = {Proceedings of the 48th International {ACM} {SIGIR} Conference on
                  Research and Development in Information Retrieval, {SIGIR} 2025, Padua,
                  Italy, July 13-18, 2025},
  pages        = {729--739},
  publisher    = {{ACM}},
  year         = {2025},
  url          = {https://doi.org/10.1145/3726302.3729989},
  doi          = {10.1145/3726302.3729989},
  bibsource    = {dblp computer science bibliography, https://dblp.org}
}

@article{hou2026Latte,
  author       = {Yupeng Hou and
                  Haven Kim and
                  Clark Mingxuan Ju and
                  Eduardo Escoto and
                  Neil Shah and
                  Julian J. McAuley},
  title        = {Expressiveness Limits of Autoregressive Semantic {ID} Generation in
                  Generative Recommendation},
  journal      = {CoRR},
  volume       = {abs/2605.06331},
  year         = {2026},
  url          = {https://doi.org/10.48550/arXiv.2605.06331},
  doi          = {10.48550/ARXIV.2605.06331},
  eprinttype   = {arXiv},
  eprint       = {2605.06331},
  bibsource    = {dblp computer science bibliography, https://dblp.org}
}

@inproceedings{zheng2024LCRec,
  author       = {Bowen Zheng and
                  Yupeng Hou and
                  Hongyu Lu and
                  Yu Chen and
                  Wayne Xin Zhao and
                  Ming Chen and
                  Ji{-}Rong Wen},
  title        = {Adapting Large Language Models by Integrating Collaborative Semantics
                  for Recommendation},
  booktitle    = {40th {IEEE} International Conference on Data Engineering, {ICDE} 2024,
                  Utrecht, The Netherlands, May 13-16, 2024},
  pages        = {1435--1448},
  publisher    = {{IEEE}},
  year         = {2024},
  url          = {https://doi.org/10.1109/ICDE60146.2024.00118},
  doi          = {10.1109/ICDE60146.2024.00118},
  bibsource    = {dblp computer science bibliography, https://dblp.org}
}

@article{kong2025MiniOneRec,
  author       = {Xiaoyu Kong and
                  Leheng Sheng and
                  Junfei Tan and
                  Yuxin Chen and
                  Jiancan Wu and
                  An Zhang and
                  Xiang Wang and
                  Xiangnan He},
  title        = {MiniOneRec: An Open-Source Framework for Scaling Generative Recommendation},
  journal      = {CoRR},
  volume       = {abs/2510.24431},
  year         = {2025},
  url          = {https://doi.org/10.48550/arXiv.2510.24431},
  doi          = {10.48550/ARXIV.2510.24431},
  eprinttype   = {arXiv},
  eprint       = {2510.24431},
  bibsource    = {dblp computer science bibliography, https://dblp.org}
}

@inproceedings{liu2025OneRec-Think,
  author       = {Zhanyu Liu and
                  Shiyao Wang and
                  Xingmei Wang and
                  Rongzhou Zhang and
                  Jiaxin Deng and
                  Honghui Bao and
                  Jinghao Zhang and
                  Wuchao Li and
                  Penggei Zheng and
                  Xiangyu Wu and
                  Yifei Hu and
                  Qigen Hu and
                  Xinchen Luo and
                  Lejian Ren and
                  Zixing Zhang and
                  Qianqian Wang and
                  Kuo Cai and
                  Yunfan Wu and
                  Hongtao Cheng and
                  Zexuan Cheng and
                  Lu Ren and
                  Huanjie Wang and
                  Yi Su and
                  Ruiming Tang and
                  Kun Gai and
                  Guorui Zhou},
  editor       = {Maria Liakata and
                  Viviane P. Moreira and
                  Jiajun Zhang and
                  David Jurgens},
  title        = {OneRec-Think: In-Text Reasoning for Generative Recommendation},
  booktitle    = {Proceedings of the 64th Annual Meeting of the Association for Computational
                  Linguistics (Volume 1: Long Papers), {ACL} 2026, San Diego, California,
                  United States, July 2-7, 2026},
  pages        = {2664--2681},
  publisher    = {Association for Computational Linguistics},
  year         = {2026},
  url          = {https://doi.org/10.18653/v1/2026.acl-long.123},
  doi          = {10.18653/V1/2026.ACL-LONG.123},
  bibsource    = {dblp computer science bibliography, https://dblp.org}
}

@inproceedings{yang2026COBRA,
  author       = {Yuhao Yang and
                  Zhi Ji and
                  Zhaopeng Li and
                  Yi Li and
                  Zhonglin Mo and
                  Yue Ding and
                  Kai Chen and
                  Zijian Zhang and
                  Jie Li and
                  Shuanglong Li and
                  Liu Lin},
  editor       = {Danielle Belgrave and
                  Cheng Zhang and
                  Laura N. Montoya and
                  Hsuan{-}Tien Lin and
                  Razvan Pascanu and
                  Piotr Koniusz and
                  Marzyeh Ghassemi and
                  Nancy Chen and
                  Iv{\'{a}}n Vladimir Meza Ru{\'{\i}}z and
                  Arturo Loaiza{-}Bonilla},
  title        = {Sparse Meets Dense: Unified Generative Recommendations with Cascaded
                  Sparse-Dense Representations},
  booktitle    = {Advances in Neural Information Processing Systems 38: Annual Conference
                  on Neural Information Processing Systems 2025, NeurIPS 2025, San Diego,
                  CA, USA, December 2-7, 2025 / Mexico City, Mexico, November 30 - December
                  5, 2025},
  year         = {2025},
  url          = {http://papers.nips.cc/paper\_files/paper/2025/hash/86ba836d4c5dd859d795a172911745e2-Abstract-Conference.html},
  bibsource    = {dblp computer science bibliography, https://dblp.org}
}

@inproceedings{liu2026OMEGA,
  author       = {Enze Liu and
                  Zhen Tian and
                  Wayne Xin Zhao},
  editor       = {Won Kim and
                  Jae{-}Gil Lee and
                  Kyuseok Shim and
                  James Caverlee and
                  David F. Gleich and
                  Xiangliang Zhang and
                  Qi He and
                  Faisal Farooq and
                  R{\'{o}}mer Rosales and
                  Sayan Ranu and
                  Haixun Wang and
                  Yan Liu and
                  Carl Yang and
                  Leman Akoglu and
                  Nitesh V. Chawla and
                  Vagelis Papalexakis},
  title        = {Collaborative Memory Augmentation for Generative Recommendation},
  booktitle    = {Proceedings of the 32nd {ACM} {SIGKDD} Conference on Knowledge Discovery
                  and Data Mining V.2, {KDD} 2026, Jeju Island, Korea, August 9-13,
                  2026},
  pages        = {3164--3175},
  publisher    = {{ACM}},
  year         = {2026},
  url          = {https://doi.org/10.1145/3770855.3818179},
  doi          = {10.1145/3770855.3818179},
  bibsource    = {dblp computer science bibliography, https://dblp.org}
}

@article{liu2026ComeIR,
  author       = {Ziwei Liu and
                  Yejing Wang and
                  Shengyu Zhou and
                  Xinhang Li and
                  Xiangyu Zhao},
  title        = {Conditional Memory Enhanced Item Representation for Generative Recommendation},
  journal      = {CoRR},
  volume       = {abs/2605.11447},
  year         = {2026},
  url          = {https://doi.org/10.48550/arXiv.2605.11447},
  doi          = {10.48550/ARXIV.2605.11447},
  eprinttype   = {arXiv},
  eprint       = {2605.11447},
  bibsource    = {dblp computer science bibliography, https://dblp.org}
}

@article{wang2026Understanding,
  author       = {Junting Wang and
                  Xinrui He and
                  Yunzhe Li and
                  Hari Sundaram},
  title        = {Understanding Semantic IDs: From Item Representation to Item Selection
                  in Generative Recommendation},
  journal      = {CoRR},
  volume       = {abs/2607.24995},
  year         = {2026},
  url          = {https://doi.org/10.48550/arXiv.2607.24995},
  doi          = {10.48550/ARXIV.2607.24995},
  eprinttype   = {arXiv},
  eprint       = {2607.24995},
  bibsource    = {dblp computer science bibliography, https://dblp.org}
}

@inproceedings{he2016Amazon2014,
  author       = {Ruining He and
                  Julian J. McAuley},
  editor       = {Jacqueline Bourdeau and
                  Jim Hendler and
                  Roger Nkambou and
                  Ian Horrocks and
                  Ben Y. Zhao},
  title        = {Ups and Downs: Modeling the Visual Evolution of Fashion Trends with
                  One-Class Collaborative Filtering},
  booktitle    = {Proceedings of the 25th International Conference on World Wide Web,
                  {WWW} 2016, Montreal, Canada, April 11 - 15, 2016},
  pages        = {507--517},
  publisher    = {{ACM}},
  year         = {2016},
  url          = {https://doi.org/10.1145/2872427.2883037},
  doi          = {10.1145/2872427.2883037},
  bibsource    = {dblp computer science bibliography, https://dblp.org}
}

@inproceedings{hou2026Amazon2023,
  author       = {Yupeng Hou and
                  Jiacheng Li and
                  Xiangjun Fu and
                  Zhankui He and
                  An Yan and
                  Xiusi Chen and
                  Julian J. McAuley},
  editor       = {Maria Liakata and
                  Viviane P. Moreira and
                  Jiajun Zhang and
                  David Jurgens},
  title        = {Bridging Language and Items for Retrieval and Recommendation: Benchmarking
                  LLMs as Semantic Encoders},
  booktitle    = {Proceedings of the 64th Annual Meeting of the Association for Computational
                  Linguistics (Volume 1: Long Papers), {ACL} 2026, San Diego, California,
                  United States, July 2-7, 2026},
  pages        = {3251--3265},
  publisher    = {Association for Computational Linguistics},
  year         = {2026},
  url          = {https://doi.org/10.18653/v1/2026.acl-long.147},
  doi          = {10.18653/V1/2026.ACL-LONG.147},
  bibsource    = {dblp computer science bibliography, https://dblp.org}
}

@inproceedings{kang2018SASRec,
  author       = {Wang{-}Cheng Kang and
                  Julian J. McAuley},
  title        = {Self-Attentive Sequential Recommendation},
  booktitle    = {{IEEE} International Conference on Data Mining, {ICDM} 2018, Singapore,
                  November 17-20, 2018},
  pages        = {197--206},
  publisher    = {{IEEE} Computer Society},
  year         = {2018},
  url          = {https://doi.org/10.1109/ICDM.2018.00035},
  doi          = {10.1109/ICDM.2018.00035},
  bibsource    = {dblp computer science bibliography, https://dblp.org}
}

@inproceedings{zhang2019FDSA,
  author       = {Tingting Zhang and
                  Pengpeng Zhao and
                  Yanchi Liu and
                  Victor S. Sheng and
                  Jiajie Xu and
                  Deqing Wang and
                  Guanfeng Liu and
                  Xiaofang Zhou},
  editor       = {Sarit Kraus},
  title        = {Feature-level Deeper Self-Attention Network for Sequential Recommendation},
  booktitle    = {Proceedings of the Twenty-Eighth International Joint Conference on
                  Artificial Intelligence, {IJCAI} 2019, Macao, China, August 10-16,
                  2019},
  pages        = {4320--4326},
  publisher    = {ijcai.org},
  year         = {2019},
  url          = {https://doi.org/10.24963/ijcai.2019/600},
  doi          = {10.24963/IJCAI.2019/600},
  bibsource    = {dblp computer science bibliography, https://dblp.org}
}

@inproceedings{sun2019Bert4rec,
  author       = {Fei Sun and
                  Jun Liu and
                  Jian Wu and
                  Changhua Pei and
                  Xiao Lin and
                  Wenwu Ou and
                  Peng Jiang},
  editor       = {Wenwu Zhu and
                  Dacheng Tao and
                  Xueqi Cheng and
                  Peng Cui and
                  Elke A. Rundensteiner and
                  David Carmel and
                  Qi He and
                  Jeffrey Xu Yu},
  title        = {BERT4Rec: Sequential Recommendation with Bidirectional Encoder Representations
                  from Transformer},
  booktitle    = {Proceedings of the 28th {ACM} International Conference on Information
                  and Knowledge Management, {CIKM} 2019, Beijing, China, November 3-7,
                  2019},
  pages        = {1441--1450},
  publisher    = {{ACM}},
  year         = {2019},
  url          = {https://doi.org/10.1145/3357384.3357895},
  doi          = {10.1145/3357384.3357895},
  bibsource    = {dblp computer science bibliography, https://dblp.org}
}

@inproceedings{zhou2020S3Rec,
  author       = {Kun Zhou and
                  Hui Wang and
                  Wayne Xin Zhao and
                  Yutao Zhu and
                  Sirui Wang and
                  Fuzheng Zhang and
                  Zhongyuan Wang and
                  Ji{-}Rong Wen},
  editor       = {Mathieu d'Aquin and
                  Stefan Dietze and
                  Claudia Hauff and
                  Edward Curry and
                  Philippe Cudr{\'{e}}{-}Mauroux},
  title        = {S3-Rec: Self-Supervised Learning for Sequential Recommendation with
                  Mutual Information Maximization},
  booktitle    = {{CIKM} '20: The 29th {ACM} International Conference on Information
                  and Knowledge Management, Virtual Event, Ireland, October 19-23, 2020},
  pages        = {1893--1902},
  publisher    = {{ACM}},
  year         = {2020},
  url          = {https://doi.org/10.1145/3340531.3411954},
  doi          = {10.1145/3340531.3411954},
  bibsource    = {dblp computer science bibliography, https://dblp.org}
}

@inproceedings{wang2024EAGER,
  author       = {Ye Wang and
                  Jiahao Xun and
                  Minjie Hong and
                  Jieming Zhu and
                  Tao Jin and
                  Wang Lin and
                  Haoyuan Li and
                  Linjun Li and
                  Yan Xia and
                  Zhou Zhao and
                  Zhenhua Dong},
  editor       = {Ricardo Baeza{-}Yates and
                  Francesco Bonchi},
  title        = {{EAGER:} Two-Stream Generative Recommender with Behavior-Semantic
                  Collaboration},
  booktitle    = {Proceedings of the 30th {ACM} {SIGKDD} Conference on Knowledge Discovery
                  and Data Mining, {KDD} 2024, Barcelona, Spain, August 25-29, 2024},
  pages        = {3245--3254},
  publisher    = {{ACM}},
  year         = {2024},
  url          = {https://doi.org/10.1145/3637528.3671775},
  doi          = {10.1145/3637528.3671775},
  bibsource    = {dblp computer science bibliography, https://dblp.org}
}

@inproceedings{hou2025RPG,
  author       = {Yupeng Hou and
                  Jiacheng Li and
                  Ashley Shin and
                  Jinsung Jeon and
                  Abhishek Santhanam and
                  Wei Shao and
                  Kaveh Hassani and
                  Ning Yao and
                  Julian J. McAuley},
  editor       = {Luiza Antonie and
                  Jian Pei and
                  Xiaohui Yu and
                  Flavio Chierichetti and
                  Hady W. Lauw and
                  Yizhou Sun and
                  Srinivasan Parthasarathy},
  title        = {Generating Long Semantic IDs in Parallel for Recommendation},
  booktitle    = {Proceedings of the 31st {ACM} {SIGKDD} Conference on Knowledge Discovery
                  and Data Mining, V.2, {KDD} 2025, Toronto ON, Canada, August 3-7,
                  2025},
  pages        = {956--966},
  publisher    = {{ACM}},
  year         = {2025},
  url          = {https://doi.org/10.1145/3711896.3736979},
  doi          = {10.1145/3711896.3736979},
  bibsource    = {dblp computer science bibliography, https://dblp.org}
}

@inproceedings{wei2026MHL,
  author       = {Kaiwen Wei and
                  Kejun He and
                  Xiaomian Kang and
                  Jie Zhang and
                  Ymyang and
                  Li Jin and
                  Zhenyang Li and
                  Jiang Zhong and
                  Richard He Bai and
                  Junnan Zhu},
  editor       = {Maria Liakata and
                  Viviane P. Moreira and
                  Jiajun Zhang and
                  David Jurgens},
  title        = {From Past To Path: Masked History Learning for Next-Item Prediction
                  in Generative Recommendation},
  booktitle    = {Proceedings of the 64th Annual Meeting of the Association for Computational
                  Linguistics (Volume 1: Long Papers), {ACL} 2026, San Diego, California,
                  United States, July 2-7, 2026},
  pages        = {10421--10441},
  publisher    = {Association for Computational Linguistics},
  year         = {2026},
  url          = {https://doi.org/10.18653/v1/2026.acl-long.475},
  doi          = {10.18653/V1/2026.ACL-LONG.475},
  bibsource    = {dblp computer science bibliography, https://dblp.org}
}

@inproceedings{wang2025GNPR-SID,
  author       = {Dongsheng Wang and
                  Yuxi Huang and
                  Shen Gao and
                  Yifan Wang and
                  Chengrui Huang and
                  Shuo Shang},
  editor       = {Luiza Antonie and
                  Jian Pei and
                  Xiaohui Yu and
                  Flavio Chierichetti and
                  Hady W. Lauw and
                  Yizhou Sun and
                  Srinivasan Parthasarathy},
  title        = {Generative Next {POI} Recommendation with Semantic {ID}},
  booktitle    = {Proceedings of the 31st {ACM} {SIGKDD} Conference on Knowledge Discovery
                  and Data Mining, V.2, {KDD} 2025, Toronto ON, Canada, August 3-7,
                  2025},
  pages        = {2904--2914},
  publisher    = {{ACM}},
  year         = {2025},
  url          = {https://doi.org/10.1145/3711896.3736981},
  doi          = {10.1145/3711896.3736981},
  bibsource    = {dblp computer science bibliography, https://dblp.org}
}

@article{zheng2025MTGRec,
  author       = {Bowen Zheng and
                  Enze Liu and
                  Zhongfu Chen and
                  Zhongrui Ma and
                  Yue Wang and
                  Wayne Xin Zhao and
                  Ji{-}Rong Wen},
  title        = {Pre-training Generative Recommender with Multi-Identifier Item Tokenization},
  journal      = {CoRR},
  volume       = {abs/2504.04400},
  year         = {2025},
  url          = {https://doi.org/10.48550/arXiv.2504.04400},
  doi          = {10.48550/ARXIV.2504.04400},
  eprinttype   = {arXiv},
  eprint       = {2504.04400},
  bibsource    = {dblp computer science bibliography, https://dblp.org}
}

@inproceedings{ni2022Sentence-T5,
  author       = {Jianmo Ni and
                  Gustavo Hern{\'{a}}ndez {\'{A}}brego and
                  Noah Constant and
                  Ji Ma and
                  Keith B. Hall and
                  Daniel Cer and
                  Yinfei Yang},
  editor       = {Smaranda Muresan and
                  Preslav Nakov and
                  Aline Villavicencio},
  title        = {Sentence-T5: Scalable Sentence Encoders from Pre-trained Text-to-Text
                  Models},
  booktitle    = {Findings of the Association for Computational Linguistics: {ACL} 2022,
                  Dublin, Ireland, May 22-27, 2022},
  series       = {Findings of {ACL}},
  volume       = {{ACL} 2022},
  pages        = {1864--1874},
  publisher    = {Association for Computational Linguistics},
  year         = {2022},
  url          = {https://doi.org/10.18653/v1/2022.findings-acl.146},
  doi          = {10.18653/V1/2022.FINDINGS-ACL.146},
  bibsource    = {dblp computer science bibliography, https://dblp.org}
}

@inproceedings{zhao2021Recbole,
  author       = {Wayne Xin Zhao and
                  Shanlei Mu and
                  Yupeng Hou and
                  Zihan Lin and
                  Yushuo Chen and
                  Xingyu Pan and
                  Kaiyuan Li and
                  Yujie Lu and
                  Hui Wang and
                  Changxin Tian and
                  Yingqian Min and
                  Zhichao Feng and
                  Xinyan Fan and
                  Xu Chen and
                  Pengfei Wang and
                  Wendi Ji and
                  Yaliang Li and
                  Xiaoling Wang and
                  Ji{-}Rong Wen},
  editor       = {Gianluca Demartini and
                  Guido Zuccon and
                  J. Shane Culpepper and
                  Zi Huang and
                  Hanghang Tong},
  title        = {RecBole: Towards a Unified, Comprehensive and Efficient Framework
                  for Recommendation Algorithms},
  booktitle    = {{CIKM} '21: The 30th {ACM} International Conference on Information
                  and Knowledge Management, Virtual Event, Queensland, Australia, November
                  1 - 5, 2021},
  pages        = {4653--4664},
  publisher    = {{ACM}},
  year         = {2021},
  url          = {https://doi.org/10.1145/3459637.3482016},
  doi          = {10.1145/3459637.3482016},
  bibsource    = {dblp computer science bibliography, https://dblp.org}
}

@inproceedings{hong2025EAGER-LLM,
  author       = {Minjie Hong and
                  Yan Xia and
                  Zehan Wang and
                  Jieming Zhu and
                  Ye Wang and
                  Sihang Cai and
                  Xiaoda Yang and
                  Quanyu Dai and
                  Zhenhua Dong and
                  Zhimeng Zhang and
                  Zhou Zhao},
  editor       = {Guodong Long and
                  Michale Blumestein and
                  Yi Chang and
                  Liane Lewin{-}Eytan and
                  Zi Helen Huang and
                  Elad Yom{-}Tov},
  title        = {{EAGER-LLM:} Enhancing Large Language Models as Recommenders through
                  Exogenous Behavior-Semantic Integration},
  booktitle    = {Proceedings of the {ACM} on Web Conference 2025, {WWW} 2025, Sydney,
                  NSW, Australia, 28 April 2025- 2 May 2025},
  pages        = {2754--2762},
  publisher    = {{ACM}},
  year         = {2025},
  url          = {https://doi.org/10.1145/3696410.3714933},
  doi          = {10.1145/3696410.3714933},
  bibsource    = {dblp computer science bibliography, https://dblp.org}
}

@inproceedings{he2026PLUM,
  author       = {Ruining He and
                  Lukasz Heldt and
                  Lichan Hong and
                  Raghunandan H. Keshavan and
                  Shifan Mao and
                  Nikhil Mehta and
                  Zhengyang Su and
                  Alicia Tsai and
                  Yueqi Wang and
                  Shao{-}Chuan Wang and
                  Xinyang Yi and
                  Lexi Baugher and
                  Baykal Cakici and
                  Ed H. Chi and
                  Cristos Goodrow and
                  Ningren Han and
                  He Ma and
                  R{\'{o}}mer Rosales and
                  Abby Van Soest and
                  Devansh Tandon and
                  Su{-}Lin Wu and
                  Weilong Yang and
                  Yilin Zheng},
  editor       = {Hakim Hacid and
                  Yoelle Maarek and
                  Francesco Bonchi and
                  Ido Guy and
                  Emine Yilmaz},
  title        = {{PLUM:} Adapting Pre-trained Language Models for Industrial-scale
                  Generative Recommendations},
  booktitle    = {Proceedings of the {ACM} Web Conference 2026, {WWW} 2026, Dubai, United
                  Arab Emirates, originally scheduled for April 13-17, 2026, rescheduled
                  for June 29 - July 3, 2026},
  pages        = {8093--8104},
  publisher    = {{ACM}},
  year         = {2026},
  url          = {https://doi.org/10.1145/3774904.3792802},
  doi          = {10.1145/3774904.3792802},
  bibsource    = {dblp computer science bibliography, https://dblp.org}
}

@article{tan2025ReRe,
  author       = {Junfei Tan and
                  Yuxin Chen and
                  An Zhang and
                  Junguang Jiang and
                  Bin Liu and
                  Ziru Xu and
                  Zhu Han and
                  Jian Xu and
                  Bo Zheng and
                  Xiang Wang},
  title        = {Reinforced Preference Optimization for Recommendation},
  journal      = {CoRR},
  volume       = {abs/2510.12211},
  year         = {2025},
  url          = {https://doi.org/10.48550/arXiv.2510.12211},
  doi          = {10.48550/ARXIV.2510.12211},
  eprinttype   = {arXiv},
  eprint       = {2510.12211},
  bibsource    = {dblp computer science bibliography, https://dblp.org}
}

@inproceedings{lin2026TCA4Rec,
  author       = {Fake Lin and
                  Binbin Hu and
                  Zhi Zheng and
                  Xi Zhu and
                  Ziqi Liu and
                  Zhiqiang Zhang and
                  Jun Zhou and
                  Tong Xu},
  editor       = {Hakim Hacid and
                  Yoelle Maarek and
                  Francesco Bonchi and
                  Ido Guy and
                  Emine Yilmaz},
  title        = {Token-level Collaborative Alignment for LLM-based Generative Recommendation},
  booktitle    = {Proceedings of the {ACM} Web Conference 2026, {WWW} 2026, Dubai, United
                  Arab Emirates, originally scheduled for April 13-17, 2026, rescheduled
                  for June 29 - July 3, 2026},
  pages        = {6909--6919},
  publisher    = {{ACM}},
  year         = {2026},
  url          = {https://doi.org/10.1145/3774904.3792727},
  doi          = {10.1145/3774904.3792727},
  bibsource    = {dblp computer science bibliography, https://dblp.org}
}

@article{Wei2025CoFiRec,
  author       = {Tianxin Wei and
                  Xuying Ning and
                  Xuxing Chen and
                  Ruizhong Qiu and
                  Yupeng Hou and
                  Yan Xie and
                  Shuang Yang and
                  Zhigang Hua and
                  Jingrui He},
  title        = {CoFiRec: Coarse-to-Fine Tokenization for Generative Recommendation},
  journal      = {CoRR},
  volume       = {abs/2511.22707},
  year         = {2025},
  url          = {https://doi.org/10.48550/arXiv.2511.22707},
  doi          = {10.48550/ARXIV.2511.22707},
  eprinttype   = {arXiv},
  eprint       = {2511.22707},
  bibsource    = {dblp computer science bibliography, https://dblp.org}
}

@article{li2026UniGRec,
  author       = {Jialei Li and
                  Yang Zhang and
                  Yimeng Bai and
                  Shuai Zhu and
                  Ziqi Xue and
                  Xiaoyan Zhao and
                  Dingxian Wang and
                  Frank Yang and
                  Andrew Rabinovich and
                  Xiangnan He},
  title        = {UniGRec: Unified Generative Recommendation with Soft Identifiers for
                  End-to-End Optimization},
  journal      = {CoRR},
  volume       = {abs/2601.17438},
  year         = {2026},
  url          = {https://doi.org/10.48550/arXiv.2601.17438},
  doi          = {10.48550/ARXIV.2601.17438},
  eprinttype   = {arXiv},
  eprint       = {2601.17438},
  bibsource    = {dblp computer science bibliography, https://dblp.org}
}

@article{team2026OneReason,
  title={OneReason Technical Report},
  author={Team, OneRec and Yang, Biao and Ding, Boyang and Chu, Chenglong and Zang, Dunju and Pan, Fei and Li, Han and Jiang, Hao and Bao, Honghui and Wang, Huanjie and others},
  journal={arXiv preprint arXiv:2606.06260},
  year={2026}
}

@inproceedings{tang2018Caser,
  author       = {Jiaxi Tang and
                  Ke Wang},
  editor       = {Yi Chang and
                  Chengxiang Zhai and
                  Yan Liu and
                  Yoelle Maarek},
  title        = {Personalized Top-N Sequential Recommendation via Convolutional Sequence
                  Embedding},
  booktitle    = {Proceedings of the Eleventh {ACM} International Conference on Web
                  Search and Data Mining, {WSDM} 2018, Marina Del Rey, CA, USA, February
                  5-9, 2018},
  pages        = {565--573},
  publisher    = {{ACM}},
  year         = {2018},
  url          = {https://doi.org/10.1145/3159652.3159656},
  doi          = {10.1145/3159652.3159656},
  bibsource    = {dblp computer science bibliography, https://dblp.org}
}

@article{ma2023MrTransformer,
author = {Ma, Muyang and Ren, Pengjie and Chen, Zhumin and Ren, Zhaochun and Liang, Huasheng and Ma, Jun and De Rijke, Maarten},
title = {Improving Transformer-based Sequential Recommenders through Preference Editing},
year = {2023},
issue_date = {July 2023},
publisher = {Association for Computing Machinery},
address = {New York, NY, USA},
volume = {41},
number = {3},
issn = {1046-8188},
url = {https://doi.org/10.1145/3564282},
doi = {10.1145/3564282},
journal = {ACM Trans. Inf. Syst.},
month = apr,
articleno = {71},
numpages = {24}
}

@article{deng2025OneRec,
  author       = {Jiaxin Deng and
                  Shiyao Wang and
                  Kuo Cai and
                  Lejian Ren and
                  Qigen Hu and
                  Weifeng Ding and
                  Qiang Luo and
                  Guorui Zhou},
  title        = {OneRec: Unifying Retrieve and Rank with Generative Recommender and
                  Iterative Preference Alignment},
  journal      = {CoRR},
  volume       = {abs/2502.18965},
  year         = {2025},
  url          = {https://doi.org/10.48550/arXiv.2502.18965},
  doi          = {10.48550/ARXIV.2502.18965},
  eprinttype   = {arXiv},
  eprint       = {2502.18965},
  bibsource    = {dblp computer science bibliography, https://dblp.org}
}

@article{zheng2026TopoGR,
  author       = {Ziyu Zheng and
                  Zhengshun Du and
                  Yaming Yang and
                  Bin Tong and
                  Guan Wang and
                  Meng Yan and
                  Ziyu Guan and
                  Wei Zhao},
  title        = {TopoGR: Revealing and Preserving Latent Structure of Semantic {ID}
                  in Generative Recommendation},
  journal      = {CoRR},
  volume       = {abs/2607.25216},
  year         = {2026},
  url          = {https://doi.org/10.48550/arXiv.2607.25216},
  doi          = {10.48550/ARXIV.2607.25216},
  eprinttype   = {arXiv},
  eprint       = {2607.25216},
  bibsource    = {dblp computer science bibliography, https://dblp.org}
}

@inproceedings{liu2026DECOR,
  author       = {Yifan Liu and
                  Yaokun Liu and
                  Zelin Li and
                  Zhenrui Yue and
                  Ruichen Yao and
                  Yang Zhang and
                  Dong Wang},
  editor       = {Alistair Moffat and
                  Falk Scholer and
                  Hannah Bast and
                  Marc Najork and
                  Min Zhang},
  title        = {Learning Decomposed Contextual Token Representations from Pretrained
                  and Collaborative Signals for Generative Recommendation},
  booktitle    = {Proceedings of the 49th International {ACM} {SIGIR} Conference on
                  Research and Development in Information Retrieval, {SIGIR} 2026, MelbourneVICAustralia,
                  July 20-24, 2026},
  pages        = {1175--1185},
  publisher    = {{ACM}},
  year         = {2026},
  url          = {https://doi.org/10.1145/3805712.3809578},
  doi          = {10.1145/3805712.3809578},
  bibsource    = {dblp computer science bibliography, https://dblp.org}
}

@inproceedings{Guo2026SGR,
  author       = {Zihao Guo and
                  Jian Wang and
                  Ruxin Zhou and
                  Youhua Liu and
                  Jiawei Guo and
                  Jun Zhao and
                  Xiaoxiao Xu and
                  Yongqi Liu and
                  Kaiqiao Zhan},
  editor       = {Won Kim and
                  Jae{-}Gil Lee and
                  Kyuseok Shim and
                  James Caverlee and
                  David F. Gleich and
                  Xiangliang Zhang and
                  Qi He and
                  Faisal Farooq and
                  R{\'{o}}mer Rosales and
                  Sayan Ranu and
                  Haixun Wang and
                  Yan Liu and
                  Carl Yang and
                  Leman Akoglu and
                  Nitesh V. Chawla and
                  Vagelis Papalexakis},
  title        = {S\({}^{\mbox{2}}\)GR: Stepwise Semantic-Guided Reasoning in Latent
                  Space for Generative Recommendation},
  booktitle    = {Proceedings of the 32nd {ACM} {SIGKDD} Conference on Knowledge Discovery
                  and Data Mining V.2, {KDD} 2026, Jeju Island, Korea, August 9-13,
                  2026},
  pages        = {1498--1507},
  publisher    = {{ACM}},
  year         = {2026},
  url          = {https://doi.org/10.1145/3770855.3817720},
  doi          = {10.1145/3770855.3817720},
  bibsource    = {dblp computer science bibliography, https://dblp.org}
}

@inproceedings{Lin2026TCA,
  author       = {Fake Lin and
                  Binbin Hu and
                  Zhi Zheng and
                  Xi Zhu and
                  Ziqi Liu and
                  Zhiqiang Zhang and
                  Jun Zhou and
                  Tong Xu},
  editor       = {Hakim Hacid and
                  Yoelle Maarek and
                  Francesco Bonchi and
                  Ido Guy and
                  Emine Yilmaz},
  title        = {Token-level Collaborative Alignment for LLM-based Generative Recommendation},
  booktitle    = {Proceedings of the {ACM} Web Conference 2026, {WWW} 2026, Dubai, United
                  Arab Emirates, originally scheduled for April 13-17, 2026, rescheduled
                  for June 29 - July 3, 2026},
  pages        = {6909--6919},
  publisher    = {{ACM}},
  year         = {2026},
  url          = {https://doi.org/10.1145/3774904.3792727},
  doi          = {10.1145/3774904.3792727},
  bibsource    = {dblp computer science bibliography, https://dblp.org}
}

@article{huang2026REGER,
  author       = {Yuxi Huang and
                  Silin Zhou and
                  Chenhao Wang and
                  Zihan Li and
                  Gangming Guo and
                  Pei Ke and
                  Shen Gao and
                  Shuo Shang},
  title        = {{REGER}: Modeling inter-item Relations with Semantic {IDs}
                  for Generative Recommendation},
  journal      = {CoRR},
  volume       = {abs/2610.37584},
  year         = {2026},
  url          = {https://doi.org/10.48550/arXiv.2610.37584},
  doi          = {10.48550/arXiv.2610.37584},
  eprinttype   = {arXiv},
  eprint       = {2610.37584}
}

@inproceedings{Wang2026GFlowGR,
  author       = {Yejing Wang and
                  Shengyu Zhou and
                  Jinyu Lu and
                  Qidong Liu and
                  Xinhang Li and
                  Wenlin Zhang and
                  Feng Li and
                  Pengjie Wang and
                  Chuan Yu and
                  Jian Xu and
                  Bo Zheng and
                  Xiangyu Zhao},
  editor       = {Alistair Moffat and
                  Falk Scholer and
                  Hannah Bast and
                  Marc Najork and
                  Min Zhang},
  title        = {GFlowGR: Fine-tuning Generative Recommendation Frameworks with Generative
                  Flow Networks},
  booktitle    = {Proceedings of the 49th International {ACM} {SIGIR} Conference on
                  Research and Development in Information Retrieval, {SIGIR} 2026, MelbourneVICAustralia,
                  July 20-24, 2026},
  pages        = {1925--1936},
  publisher    = {{ACM}},
  year         = {2026},
  url          = {https://doi.org/10.1145/3805712.3809663},
  doi          = {10.1145/3805712.3809663},
  bibsource    = {dblp computer science bibliography, https://dblp.org}
}
\bibliographystyle{iclr2027_conference}

\appendix
\section{Additional Related Work}
\paragraph{LLM-based GR.}
A parallel line of work builds GR upon pretrained language models and aligns newly introduced item identifiers with the pretrained representation space.
Existing methods associate item identifiers with item semantics, collaborative relations, and user contexts, and jointly optimize such alignment objectives with recommendation~\citep{zheng2024LCRec,liu2025OneRec-Think,kong2025MiniOneRec}.
More recent studies further recognize the representation gap between randomly initialized identifier embeddings and pretrained language representations, motivating finer-grained grounding and richer semantic or collaborative alignment~\citep{feng2026TS-Rec,kim2026IIRG,he2026PAUSEREC}.
These studies highlight a general grounding principle: discrete recommendation tokens can better exploit previously acquired knowledge when they are explicitly connected to the representation space in which that knowledge is encoded.
Whereas LLM-based GR aligns SID embeddings with pretrained language representations to access textual knowledge,
the encoder-decoder GR models considered here are trained from scratch and lack such a pretrained representation space.
DEGET instead grounds SID embeddings by learning to express DR knowledge acquired through dense pretraining, with SID generation conditioned on the learned user preference representations.


\section{SID Tokenization}
\label{app:sid_tokenization}

Following the standard item-tokenization paradigm adopted in
GR~\citep{rajput2023TIGER,wang2025GNPR-SID}, we construct each
item's SID through residual quantization within an RQ-VAE.
DEGET retains residual quantization and subsequent collision
handling, while the item space used for quantization is learned
in the \emph{DE-stage} and remains frozen during tokenizer training.

\subsection{RQ-VAE Details}
\label{app:rqvae}

As described in Section~\ref{sec:de_stage}, the learned semantic
projector $\mathrm{Proj}$ serves as the frozen RQ-VAE encoder,
producing the semantic--collaborative item representation
$\mathbf{v}_i=\mathrm{Proj}(\mathbf{s}_i)$.
Starting from $\mathbf{r}^{(0)}_i=\mathbf{v}_i$,
residual quantization assigns a code and updates the residual
at each level $\ell=1,\ldots,K$:
\begin{equation}
    c_{i,\ell}
    =
    \arg\min_k
    \left\|
        \mathbf{r}^{(\ell-1)}_i-\mathbf{q}^{(\ell)}_k
    \right\|_2^2,
    \qquad
    \mathbf{r}^{(\ell)}_i
    =
    \mathbf{r}^{(\ell-1)}_i
    -
    \mathbf{q}^{(\ell)}_{c_{i,\ell}}.
    \label{eq:de_rq}
\end{equation}
Here, $\mathbf{q}^{(\ell)}_k$ denotes the $k$-th codeword
in the $\ell$-th residual codebook, and $K$ is the number
of codebooks.
This yields the RQ code sequence
$C_i^{\mathrm{RQ}}=(c_{i,1},\ldots,c_{i,K})$.
The quantized item representation is the sum of the selected
codewords,
$\widetilde{\mathbf{v}}_i
=\sum_{\ell=1}^{K}\mathbf{q}^{(\ell)}_{c_{i,\ell}}$.

We use the standard straight-through estimator
$\widetilde{\mathbf{v}}^{\mathrm{st}}_i
=\mathbf{v}_i+\operatorname{sg}
[\widetilde{\mathbf{v}}_i-\mathbf{v}_i]$
and reconstruct the input semantic representation as
$\widehat{\mathbf{s}}_i
=D(\widetilde{\mathbf{v}}^{\mathrm{st}}_i)$.
Here, $D$ denotes the RQ-VAE decoder, and
$\operatorname{sg}[\cdot]$ denotes the stop-gradient operator.
The residual codebooks are updated using exponential moving
averages (EMA), without a separate gradient-based codebook loss.
The RQ-VAE objective consists of the reconstruction loss
and a residual commitment term:
\begin{equation}
    \mathcal{L}_{\mathrm{RQ\text{-}VAE}}
    =
    \operatorname{MSE}(\mathbf{s}_i,\widehat{\mathbf{s}}_i)
    +
    \beta\sum_{\ell=1}^{K}
    \operatorname{MSE}
    \left(
        \mathbf{r}^{(\ell-1)}_i,
        \operatorname{sg}
        [\mathbf{q}^{(\ell)}_{c_{i,\ell}}]
    \right).
    \label{eq:app_rqvae_loss}
\end{equation}
Here, $\operatorname{MSE}$ denotes the mean squared error
over vector dimensions, and $\beta$ weights the residual
commitment term.
The loss is averaged over items in each mini-batch.
Because the projector is frozen and the codebooks are updated
through EMA, the commitment term contributes no parameter
gradients in this setting.
Gradient-based optimization therefore updates only the RQ-VAE
decoder through the reconstruction loss, while EMA updates
the codebooks using their assigned residual vectors.
The quantization input space remains unchanged throughout training.

\subsection{Collision Handling}
\label{app:collision}

Residual quantization may assign the same RQ code sequence $C_i$ to multiple items.
To ensure that each item has a unique SID, we append a
collision token $c_{i,K+1}$ to distinguish items sharing
the same RQ codes~\citep{rajput2023TIGER}.
The final SID is
$C_i=(c_{i,1},\ldots,c_{i,K},c_{i,K+1})$,
with length $L=K+1$.
Items sharing the same RQ code sequence receive distinct
collision tokens.
The appended token is used only to distinguish items
and does not constitute an additional residual quantization level.
In our implementation, $K=3$ and $L=4$, yielding three
RQ tokens followed by one collision token.

\section{Formal Analysis of Progressive Transfer}
\label{app:formal_analysis}

We analyze how DEGET transfers DR knowledge through
autoregressive SID generation in the \emph{GE-stage}
and SID-based history encoding in the \emph{T-stage}.
The first analysis connects the pretrained history
representations to the GE training objective.
The second examines the item-specific information retained
by combining SID embeddings with dense item representations
before layer normalization.

\subsection{Expressing Dense Recommendation through Autoregressive SID Generation}
\label{app:dense_expression}

For an interaction history $\mathcal{H}=(i_1,\ldots,i_T)$,
the \emph{GE-stage} retains the dense item representations
and pretrained history encoder, producing
$\mathbf{H}=(\mathbf{h}_1,\ldots,\mathbf{h}_T)
=\mathrm{Encoder}
(\mathbf{v}_{i_1},\ldots,\mathbf{v}_{i_T})$.
The item representations and encoder remain frozen
throughout this stage.
Let $Y$ denote the target-item random variable and
$C_Y=f(Y)=(c_{Y,1},\ldots,c_{Y,L})$ its complete SID.
Following Eq.~\ref{eq:dense_gen_connection}, $f$ is
a deterministic one-to-one mapping after collision resolution,
and each complete SID contains $L$ tokens.
All information-theoretic quantities are evaluated under
the joint distribution of target items, pretrained history
representations, and corresponding SIDs.
We use $H(\cdot)$, $H(\cdot\mid\cdot)$, $I(\cdot;\cdot)$,
and $I(\cdot;\cdot\mid\cdot)$ to denote entropy,
conditional entropy, mutual information, and conditional
mutual information, respectively, with natural logarithms
throughout.

DR uses the final history hidden state
$\mathbf{h}_{\mathrm{DR}}=\mathbf{h}_T=\mathbf{H}[T]$
for dense matching, whereas the GR decoder receives
the complete sequence $\mathbf{H}$ through cross-attention.
Since $\mathbf{h}_{\mathrm{DR}}$ is a component of $\mathbf{H}$,
$H(Y\mid\mathbf{H})\leq H(Y\mid\mathbf{h}_{\mathrm{DR}})$.
Thus, conditioning on the complete history representations
preserves access to the target information available
in the vector used for dense matching.
The one-to-one item-to-SID mapping further yields
\begin{equation}
    H(Y\mid\mathbf{H})
    = H(C_Y\mid\mathbf{H})
    = \sum_{\ell=1}^{L}
    H(c_{Y,\ell}\mid c_{Y,<\ell},\mathbf{H}).
    \label{eq:app_dense_sid_entropy}
\end{equation}
The first equality follows because the target item and
its complete SID uniquely determine each other;
the second follows from the conditional entropy chain rule.
Together with $H(Y)=H(C_Y)$, this gives
$I(Y;\mathbf{H})=I(C_Y;\mathbf{H})$.
Consequently, representing the target item by its complete
SID preserves its mutual information with the pretrained
history representations.
Autoregressive factorization then decomposes the remaining
target uncertainty into conditional token uncertainties.

To connect this correspondence to the GE objective, let
$p_C^{*}(C\mid\mathbf{H})$ denote the conditional target SID
distribution induced by the data, pretrained history
representations, and item-to-SID mapping.
Consistent with Eq.~\ref{eq:ge_loss}, we use
$p(C\mid\mathbf{H})$ to denote the decoder distribution.
For a sequence $C=(c_1,\ldots,c_L)$, it factorizes as
$p(C\mid\mathbf{H})
=\prod_{\ell=1}^{L}
p(c_{\ell}\mid c_{<\ell},\mathbf{H})$.
Both distributions are defined over the same length-$L$
token-sequence space, with $p_C^{*}$ assigning zero probability
to sequences that do not correspond to catalog items.
The expected autoregressive negative log-likelihood
corresponding to Eq.~\ref{eq:ge_loss},
$\mathcal{R}_{\mathrm{GE}}
=\mathbb{E}[-\log p(C_Y\mid\mathbf{H})]$,
satisfies
\begin{equation}
    \mathcal{R}_{\mathrm{GE}}
    = H(Y\mid\mathbf{H})
    + \mathbb{E}_{\mathbf{H}}
    \left[
        D_{\mathrm{KL}}\!\left(
            p_C^{*}(\cdot\mid\mathbf{H})
            \,\Vert\, p(\cdot\mid\mathbf{H})
        \right)
    \right].
    \label{eq:app_ge_risk_decomposition}
\end{equation}
This follows from the cross-entropy decomposition and
Eq.~\ref{eq:app_dense_sid_entropy}.
Because the joint distribution of target items and pretrained
history representations remains unchanged during decoder
optimization, $H(Y\mid\mathbf{H})$ is constant.
Minimizing the expected GE loss therefore minimizes
the expected conditional KL divergence between the target
and decoder SID distributions.
Over unrestricted conditional distributions, the minimum
is $H(Y\mid\mathbf{H})$, attained when the two distributions
agree for almost every history representation.

These results characterize the role of \emph{Express}:
the \emph{GE-stage} trains the decoder to predict the
target SID from history representations learned through
dense matching, while the one-to-one SID mapping preserves
the target information available in those representations.
This correspondence does not imply identical predictions
from the DE-stage and the generative decoder.
The extent to which the decoder realizes the available
recommendation capability depends on its capacity,
optimization, and generalization, as examined in
our transfer experiments.

\subsection{Internalizing Dense Recommendation through SID-based History Encoding}
\label{app:dense_internalization}

The input construction in Section~\ref{sec:t_stage} combines
each SID token embedding with the corresponding frozen
semantic--collaborative item representation.
To analyze this construction, define the representation
before layer normalization as
$\mathbf{a}_{i,\ell}
=\mathbf{e}_{c_{i,\ell}}+\mathbf{v}_i$,
so that
$\mathbf{x}_{i,\ell}
=\operatorname{LayerNorm}(\mathbf{a}_{i,\ell})$.
We characterize the structure and item-specific information
preserved by this additive composition.
The analysis fixes the model at an arbitrary point during
the \emph{T-stage} and uses the SID embeddings at that point.

For any two SID token occurrences $(i,\ell)$ and $(j,r)$,
we have
\begin{equation}
    \mathbf{a}_{i,\ell}-\mathbf{a}_{j,r}
    =
    \underbrace{
        (\mathbf{v}_i-\mathbf{v}_j)
    }_{\text{dense item difference}}
    +
    \underbrace{
        (\mathbf{e}_{c_{i,\ell}}-\mathbf{e}_{c_{j,r}})
    }_{\text{SID embedding difference}}.
    \label{eq:app_t_decomposition}
\end{equation}
This decomposition gives two complementary properties.
For two SID positions of the same item,
$\mathbf{a}_{i,\ell}-\mathbf{a}_{i,r}
=\mathbf{e}_{c_{i,\ell}}-\mathbf{e}_{c_{i,r}}$,
so adding the common item representation leaves
the differences between their SID embeddings unchanged
before normalization.
Conversely, whenever $c_{i,\ell}=c_{j,r}$, the shared token
embedding cancels and
$\mathbf{a}_{i,\ell}-\mathbf{a}_{j,r}
=\mathbf{v}_i-\mathbf{v}_j$.
Thus, the additive composition retains differences between
SID embeddings within an item and preserves dense item
differences between occurrences of the same SID token.

The latter property also admits an information-theoretic
interpretation.
Let $J$ denote a historical item random variable and
fix a SID position $\ell$.
Its SID token is $c_{J,\ell}$, and its frozen dense item
representation learned in the \emph{DE-stage} is
$\mathbf{v}_J$.
Since the shared embedding is determined by the token
under the fixed model, it contains no additional information
about $J$ once the token is given:
$I(J;\mathbf{e}_{c_{J,\ell}}\mid c_{J,\ell})=0$.
For the additive representation
$\mathbf{a}_{J,\ell}
=\mathbf{e}_{c_{J,\ell}}+\mathbf{v}_J$,
conditioning on $c_{J,\ell}$ determines the token embedding
and gives the inverse relation
$\mathbf{v}_J
=\mathbf{a}_{J,\ell}-\mathbf{e}_{c_{J,\ell}}$.
Hence, conditioned on the SID token, the additive
representation and the frozen dense item representation
determine each other.
It follows that
\begin{equation}
    H(J\mid\mathbf{a}_{J,\ell},c_{J,\ell})
    = H(J\mid\mathbf{v}_J,c_{J,\ell}),
    \qquad
    I(J;\mathbf{a}_{J,\ell}\mid c_{J,\ell})
    = I(J;\mathbf{v}_J\mid c_{J,\ell}).
    \label{eq:app_t_information_preservation}
\end{equation}
Thus, given the SID token, the additive composition
preserves exactly the additional item-specific information
carried by the frozen dense representation.
This preservation does not require the dense representation
to uniquely identify the item.

These properties characterize the input construction
used in \emph{Internalize}: before normalization,
the additive composition retains differences between
SID embeddings while preserving dense item information
for SID-based history encoding.
The information-preservation result is established
conditional on the SID token.
Since layer normalization is generally not invertible,
these results do not establish exact information preservation
in $\mathbf{x}_{i,\ell}$ or subsequent encoder hidden states.
The effectiveness of this input construction and
joint encoder--decoder adaptation is evaluated empirically.

\section{Experiment Setup}
\label{app:exp_setup}

\subsection{Datasets \& Evaluation}
\label{app:datasets_evaluation}

\begin{table}[t]
\centering
\caption{
Statistics of the evaluation datasets.
Avg.\ Len. denotes the average length of user interaction sequences.
}
\label{tab:dataset_statistics}

\footnotesize
\setlength{\tabcolsep}{6pt}
\renewcommand{\arraystretch}{1.10}

\begin{tabular}{lrrrrr}
\toprule

\textbf{Dataset}
& \textbf{\#Users}
& \textbf{\#Items}
& \textbf{\#Interactions}
& \textbf{Sparsity}
& \textbf{Avg.\ Len.} \\

\midrule

\multicolumn{6}{c}{
\textbf{\textit{Amazon Reviews 2014}}
} \\

Beauty
& 22,363
& 12,101
& 198,502
& 99.927\%
& 8.88 \\

Sports
& 35,598
& 18,357
& 296,337
& 99.955\%
& 8.32 \\

Toys
& 19,412
& 11,924
& 167,597
& 99.928\%
& 8.63 \\

\midrule

\multicolumn{6}{c}{
\textbf{\textit{Amazon Reviews 2023}}
} \\

Instrument
& 57,439
& 24,587
& 511,836
& 99.964\%
& 8.91 \\

Scientific
& 50,985
& 25,848
& 412,947
& 99.969\%
& 8.10 \\

Game
& 94,762
& 25,612
& 814,586
& 99.966\%
& 8.60 \\

\bottomrule
\end{tabular}

\end{table}

\paragraph{Datasets.}
We conduct experiments on six real-world benchmarks from Amazon Reviews 2014~\citep{he2016Amazon2014} and 2023~\citep{hou2026Amazon2023}.
Following prior work~\citep{rajput2023TIGER,zhong2025Pctx}, we use Beauty, Sports and Outdoors (Sports), and Toys and Games (Toys) from the 2014 version, and Musical Instruments (Instrument), Industrial and Scientific (Scientific), and Video Games (Game) from the 2023 version.
We follow the released data preprocessing pipelines of ActionPiece~\citep{Hou2025Actionpiece}\footnote{%
\label{fn:actionpiece_code}%
\url{https://github.com/google-deepmind/action_piece}} and Pctx~\citep{zhong2025Pctx}\footnote{%
\label{fn:pctx_code}%
\url{https://github.com/YoungZ365/Pctx}}
for the two versions, respectively. Following standard practice~\citep{zhou2020S3Rec,rajput2023TIGER},
we apply 5-core filtering to retain users and items with at least five interactions.
For each user, interactions are ordered chronologically, and input sequences are truncated to the 20 most recent interactions for all methods.
Table~\ref{tab:dataset_statistics} summarizes the processed dataset statistics.

\paragraph{Evaluation.}
Following the standard leave-last-out protocol~\citep{kang2018SASRec,rajput2023TIGER}, for each user interaction sequence, the most recent item is reserved for testing, the penultimate item is used for validation, and all preceding interactions are used for training.
We evaluate all methods without sampled negatives.
Dense recommenders rank items over the full candidate catalog, whereas generative recommenders decode valid item SIDs using beam search and rank the generated candidates according to their generation scores.
Following TIGER~\citep{rajput2023TIGER}, we set the beam size to 20 on the Amazon Reviews 2014 benchmarks.
Following Pctx~\citep{zhong2025Pctx}\textsuperscript{\ref{fn:pctx_code}}, we set the beam size to 50 on the Amazon Reviews 2023 benchmarks.
We report Recall@\(K\) and NDCG@\(K\). Recall measures whether the target appears in the top-\(K\) predictions, while NDCG also accounts for its rank.
The main results use $K\in\{5,10\}$.
For the 2014 benchmarks, we additionally report results at $K=20$ in Appendix~\ref{app:full_results}, thereby evaluating recommendation quality over the complete generated beam.

\subsection{The Details of Baselines}
\label{app:baselines}

\noindent \textbf{Dense Recommendation Methods}
\begin{itemize}[leftmargin=*]
\item \textbf{SASRec}~\citep{kang2018SASRec}:
Encodes item-ID sequences with unidirectional self-attention
to capture sequential dependencies for next-item prediction.


\item \textbf{FDSA}~\citep{zhang2019FDSA}:
Applies separate self-attention blocks to item-level and
feature-level sequences to capture their respective transition
patterns, and combines the resulting representations for
next-item prediction.


\item \textbf{BERT4Rec}~\citep{sun2019Bert4rec}:
Encodes item-ID sequences with a bidirectional Transformer
and learns sequential representations through a Cloze-style
masked item prediction objective.


\item \textbf{S$^3$-Rec}~\citep{zhou2020S3Rec}:
Uses self-supervised pre-training based on mutual information
maximization to learn correlations among attributes, items,
subsequences, and sequences, followed by fine-tuning for
next-item prediction.

\item \textbf{LIGER (Dense)}~\citep{yang2024LIGER}\footnote{%
\label{fn:liger_code}%
\url{https://github.com/facebookresearch/liger}}:
LIGER integrates sequential dense retrieval into generative
retrieval for recommendation.
We report its dense retrieval results.

\end{itemize}

\noindent \textbf{Generative Recommendation}
\begin{itemize}[leftmargin=*]

\item \textbf{TIGER}~\citep{rajput2023TIGER}:
Quantizes semantic item representations into hierarchical SIDs using RQ-VAE and trains a Transformer encoder-decoder to autoregressively predict the next item's SID.


\item \textbf{LETTER}~\citep{wang2024LETTER}:
Enhances RQ-VAE-based item tokenization with collaborative regularization and diversity regularization to incorporate collaborative signals and reduce code assignment bias.


\item \textbf{EAGER}~\citep{wang2024EAGER}\footnote{%
\label{fn:eager_code}%
\url{https://github.com/yewzz/EAGER}}:
Uses a shared encoder and separate decoders to generate
behavior and semantic codes, with a global contrastive task
and a semantic-guided transfer task to support
behavior-semantic collaboration.


\item \textbf{UNGER}~\citep{xiao2025UNGER}:
Integrates semantic and collaborative representations through cross-modality knowledge alignment and next-item prediction, and quantizes the resulting representations into unified item codes. It further applies intra-modality knowledge distillation to mitigate information loss from quantization.

\item \textbf{ReSID}~\citep{liang2026ReSID}\footnote{%
\label{fn:resid_code}%
\url{https://github.com/FuCongResearchSquad/ReSID}}:
Learns item representations from structured features through
Field-Aware Masked Auto-Encoding and constructs SIDs using
Globally Aligned Orthogonal Quantization (GAOQ) to reduce
semantic ambiguity and prefix-conditional uncertainty.


\item \textbf{ETEGRec}~\citep{liu2025ETEGRec}:
Couples item tokenization and generative recommendation through sequence--item and preference--semantic alignment, and trains the two components with alternating optimization.


\item \textbf{DIGER}~\citep{fu2026DIGER}:
Makes SID learning differentiable so that recommendation gradients can update item identifiers, and uses Gumbel noise with uncertainty decay to mitigate codebook collapse during joint optimization.

\item \textbf{LIGER (GR)}~\citep{yang2024LIGER}\textsuperscript{\ref{fn:liger_code}}:
LIGER integrates sequential dense retrieval into generative
retrieval for recommendation.
We report its generative retrieval results.

\item \textbf{UniGRec}~\citep{li2026UniGRec}\footnote{%
\label{fn:unigrec_code}%
\url{https://github.com/Jialei-03/UniGRec}}:
Jointly trains the item tokenizer and generative recommender using
differentiable soft identifiers. It anneals the quantization temperature
to reduce the mismatch between soft training and hard inference,
regularizes codeword usage, and distills collaborative knowledge from
pretrained SASRec item embeddings into both components.

\item \textbf{ActionPiece}~\citep{Hou2025Actionpiece}\textsuperscript{\ref{fn:actionpiece_code}}:
Tokenizes action sequences by merging frequently co-occurring feature patterns within and across adjacent actions, with set permutation regularization for multiple segmentations.

\end{itemize}

\noindent \textbf{Hybrid Recommendation}

\begin{itemize}[leftmargin=*]

\item \textbf{LIGER}~\citep{yang2024LIGER}\textsuperscript{\ref{fn:liger_code}}:
Combines generative retrieval with dense retrieval over item text representations, using generative retrieval to generate candidates and dense retrieval scores to rerank them.

\item \textbf{MemGen-GR}~\citep{ding2026MemGen-GR}\footnote{
\label{fn:memgengr_code}
\url{https://github.com/Jamesding000/MemGen-GR}
}:
Exploits the complementary memorization and generalization capabilities of SASRec and TIGER through an adaptive ensemble, with instance-specific weights determined by SASRec's prediction confidence.
We reproduce MemGen-GR using our reproduced SASRec and TIGER models as the two component recommenders.

\end{itemize}







\noindent \textbf{Additional Generative Recommendation Baselines}

For the following baselines, we report results from their original papers on the Amazon Reviews 2023 benchmarks.

\begin{itemize}[leftmargin=*]

\item \textbf{Pctx}~\citep{zhong2025Pctx}:
Conditions item tokenization on user interaction histories, allowing the same item to have different SIDs under different user contexts.
It uses alternative SIDs of the same item for training augmentation and aggregates their generation probabilities during inference.

\item \textbf{DECOR}~\citep{liu2026DECOR}:
Fuses frozen RQ-VAE codebook embeddings with learned collaborative
embeddings. During decoding, it uses an attention-pooled history
representation to weight fused embeddings within the same quantization
level and interpolates their weighted sum with the current token's
fused embedding.

\item \textbf{Latte}~\citep{hou2026Latte}:
Prepends a latent token to each SID to form multiple decoding trees conditioned on latent tokens, alleviating tree-induced probability coupling among items.
It aggregates generation scores across latent paths corresponding to the same item during inference.

\end{itemize}

\noindent \textbf{LLM-based Generative Recommendation}

For the following baselines, we report results on the Amazon Reviews 2014 benchmarks.
The results are taken from IIRG~\citep{kim2026IIRG} and PauseRec~\citep{he2026PAUSEREC}. 

\begin{itemize}[leftmargin=*]

\item \textbf{EAGER-LLM}~\citep{hong2025EAGER-LLM}:
Integrates external semantic and behavioral representations into LLM-based recommendation through dual-source item indices and multiscale alignment-reconstruction tasks.

\item \textbf{PLUM}~\citep{he2026PLUM}:
Constructs SIDs using RQ-VAE with multimodal item representations and co-occurrence contrastive regularization, and adapts pretrained LLMs through vocabulary expansion, continued pretraining, and recommendation fine-tuning.

\item \textbf{OneRec-Think}~\citep{liu2025OneRec-Think}:
Enables explicit reasoning for generative recommendation through item--text alignment, reasoning scaffolding, and reinforcement learning with recommendation-specific rewards.

\item \textbf{PauseRec}~\citep{he2026PAUSEREC}:
Uses pause-token pretraining and implicit-reasoning fine-tuning to provide latent computation before SID prediction, without explicit rationale generation or reinforcement learning.

\end{itemize}

\subsection{Implementation Details}
\label{app:implementation_details}

\paragraph{Default Semantic Item Representations.}
Following MTGRec~\citep{zheng2025MTGRec}\footnote{%
\label{fn:mtgrec_code}%
\url{https://github.com/RUCAIBox/MTGRec}}
and Pctx\textsuperscript{\ref{fn:pctx_code}},
we encode item text using Sentence-T5~\citep{ni2022Sentence-T5}
and apply PCA with whitening to reduce the embeddings
from 768 to 128 dimensions.
For Amazon Reviews 2014 and 2023, item text includes
titles, prices, brands, and categories;
and titles, features, categories, and descriptions,
respectively.

\paragraph{Default RQ-VAE.}
We follow the neural RQ-VAE configuration provided by
MTGRec\textsuperscript{\ref{fn:mtgrec_code}}
and Pctx\textsuperscript{\ref{fn:pctx_code}}.
The encoder has layer dimensions $[2048,1024,512,256,128]$,
with a mirrored decoder.
We use three codebooks of size 256 and dimension 128,
initialized with K-means and updated using exponential
moving averages (EMA) with a decay of $0.99$.
The tokenizer is trained using Adagrad with a learning
rate of $10^{-3}$ and a batch size of 2048 for up to
20,000 epochs, with evaluation every 100 epochs.
Following ActionPiece\textsuperscript{\ref{fn:actionpiece_code}},
we train the tokenizer once per dataset with seed 2024
and keep the SID mapping fixed across recommender seeds.
Collision handling is detailed in
Appendix~\ref{app:collision}.

\paragraph{Default Backbone and Baseline Reproduction.}
For the GR backbone, we follow
ActionPiece\textsuperscript{\ref{fn:actionpiece_code}}
and use a T5 encoder--decoder with 4 encoder layers
and 4 decoder layers, a hidden size of 128,
a feed-forward dimension of 1024, 6 attention heads
with a key/value dimension of 64 per head,
ReLU activation, and a dropout rate of 0.1.
The default batch size is 256, and models are trained
for up to 200 epochs with checkpoints selected by
validation NDCG@10.
For Amazon Reviews 2014, we use a learning rate of
$3\times10^{-3}$, weight decay of 0.05, and a cosine
learning rate schedule with 10,000 warm-up steps.
For TIGER, validation begins after 50 epochs,
with an early stopping patience of 25 epochs;
other methods follow the validation and early stopping
settings in the corresponding implementations.
For baselines with publicly available code, we evaluate
both the original and unified configurations and report
the better results.
The default beam sizes are 20 and 50 for Amazon Reviews
2014 and 2023, respectively.
Under our unified configuration, all methods use the default
semantic item representations, while those using RQ-VAE
also follow the default configuration.
For EAGER\textsuperscript{\ref{fn:eager_code}},
ReSID\textsuperscript{\ref{fn:resid_code}},
UniGRec\textsuperscript{\ref{fn:unigrec_code}}, and
ActionPiece\textsuperscript{\ref{fn:actionpiece_code}},
we use the larger beam sizes specified in the corresponding
official implementations to accommodate their method designs.
For DR baselines, we implement the models using
RecBole~\citep{zhao2021Recbole} or the official implementations.

\paragraph{DEGET.}
We train each stage for up to 200 epochs with early stopping.
On Amazon Reviews 2014, the learning rates for
the \emph{DE-stage}, \emph{GE-stage}, and \emph{T-stage}
are $3\times10^{-3}$, $3\times10^{-3}$, and $3\times10^{-4}$,
with early stopping patience of 10, 10, and 15 epochs,
respectively.
On Amazon Reviews 2023, the corresponding learning rates
are $3\times10^{-3}$, $3\times10^{-3}$, and $10^{-4}$,
with a patience of 20 epochs for all stages.
In the \emph{DE-stage}, item biases are initialized to zero
and the temperature $\tau$ is fixed at $1.0$.


\paragraph{Reproducibility.}
All experiments are implemented in Python 3.9.25 with PyTorch 2.8.0, Transformers 4.41.2, and Sentence-Transformers 3.0.1.
Each training and evaluation run is conducted on a single NVIDIA L40 GPU with 48 GB of memory.

\section{Extended Experimental Evaluation}
\label{app:extended_evaluation}

We further examine DR knowledge as a pretraining foundation for GR across datasets and generation paradigms.
Specifically, we report standard deviations and additional results at $K=20$, evaluate DEGET on Amazon Reviews 2023, and compare with LLM-based GR methods.

\subsection{Additional Results on Amazon Reviews 2014}
\label{app:full_results}

\begin{table}[t]
\centering
\caption{
Standard deviations over three random seeds for the results
in Table~\ref{tab:main_results} on Amazon Reviews 2014.
All values are multiplied by 100.
}
\label{tab:main_results_std}

\resizebox{\linewidth}{!}{%
\begin{tabular}{l*{12}{c}}
\toprule

\multicolumn{1}{c}{\multirow{2}{*}{\textbf{Methods}}}
& \multicolumn{4}{c}{\textbf{Beauty}}
& \multicolumn{4}{c}{\textbf{Sports}}
& \multicolumn{4}{c}{\textbf{Toys}} \\

\cmidrule(lr){2-5}
\cmidrule(lr){6-9}
\cmidrule(lr){10-13}

&
\textbf{R@5} & \textbf{R@10} & \textbf{N@5} & \textbf{N@10}
& \textbf{R@5} & \textbf{R@10} & \textbf{N@5} & \textbf{N@10}
& \textbf{R@5} & \textbf{R@10} & \textbf{N@5} & \textbf{N@10} \\

\midrule
\multicolumn{13}{c}{\textbf{\textit{Dense Recommendation}}} \\

SASRec
& 0.24 & 0.27 & 0.16 & 0.17
& 0.09 & 0.08 & 0.07 & 0.08
& 0.11 & 0.21 & 0.11 & 0.13 \\

FDSA
& 0.17 & 0.26 & 0.08 & 0.11
& 0.18 & 0.27 & 0.13 & 0.15
& 0.05 & 0.18 & 0.09 & 0.13 \\

BERT4Rec
& 0.06 & 0.03 & 0.06 & 0.05
& 0.01 & 0.07 & 0.01 & 0.03
& 0.13 & 0.19 & 0.09 & 0.11 \\

S$^3$-Rec
& 0.09 & 0.19 & 0.08 & 0.11
& 0.12 & 0.21 & 0.12 & 0.15
& 0.26 & 0.34 & 0.18 & 0.19 \\

LIGER (Dense)
& 0.12 & 0.09 & 0.04 & 0.03
& 0.02 & 0.10 & 0.02 & 0.04
& 0.07 & 0.10 & 0.04 & 0.07 \\

\midrule
\multicolumn{13}{c}{\textbf{\textit{Generative Recommendation}}} \\

TIGER
& 0.09 & 0.16 & 0.09 & 0.11
& 0.17 & 0.26 & 0.12 & 0.15
& 0.45 & 0.57 & 0.32 & 0.35 \\

LETTER
& 0.13 & 0.11 & 0.11 & 0.08
& 0.09 & 0.15 & 0.08 & 0.10
& 0.26 & 0.24 & 0.16 & 0.16 \\

EAGER
& 0.13 & 0.06 & 0.12 & 0.10
& 0.02 & 0.02 & 0.02 & 0.02
& 0.14 & 0.34 & 0.02 & 0.08 \\

UNGER
& 0.11 & 0.01 & 0.06 & 0.03
& 0.04 & 0.11 & 0.04 & 0.06
& 0.09 & 0.10 & 0.06 & 0.04 \\

ReSID
& 0.08 & 0.08 & 0.02 & 0.03
& 0.06 & 0.03 & 0.07 & 0.06
& 0.14 & 0.26 & 0.12 & 0.16 \\

ETEGRec
& 0.14 & 0.23 & 0.07 & 0.10
& 0.07 & 0.05 & 0.03 & 0.02
& 0.10 & 0.13 & 0.09 & 0.08 \\

DIGER
& 0.13 & 0.10 & 0.11 & 0.10
& 0.15 & 0.11 & 0.10 & 0.09
& 0.18 & 0.13 & 0.12 & 0.10 \\

LIGER (GR)
& 0.04 & 0.03 & 0.05 & 0.04
& 0.10 & 0.08 & 0.05 & 0.05
& 0.16 & 0.18 & 0.11 & 0.12 \\

UniGRec
& 0.16 & 0.21 & 0.15 & 0.16
& 0.06 & 0.09 & 0.03 & 0.04
& 0.16 & 0.20 & 0.11 & 0.12 \\

ActionPiece
& 0.07 & 0.03 & 0.04 & 0.02
& 0.02 & 0.05 & 0.01 & 0.02
& 0.12 & 0.11 & 0.06 & 0.06 \\

\midrule
\multicolumn{13}{c}{\textbf{\textit{Hybrid Recommendation}}} \\

LIGER
& 0.06 & 0.10 & 0.02 & 0.03
& 0.04 & 0.04 & 0.02 & 0.02
& 0.08 & 0.15 & 0.07 & 0.11 \\

MemGen-GR
& 0.20 & 0.20 & 0.11 & 0.11
& 0.17 & 0.24 & 0.12 & 0.14
& 0.34 & 0.33 & 0.25 & 0.25 \\

\midrule
\multicolumn{13}{c}{\textbf{\textit{Ours (GR)}}} \\

\rowcolor{degetARmain}
\textbf{DEGET}
& 0.06 & 0.13 & 0.04 & 0.01
& 0.07 & 0.11 & 0.03 & 0.03
& 0.08 & 0.02 & 0.04 & 0.01 \\

\rowcolor{degetARlight}
TIGER + \textbf{DEGET}
& 0.21 & 0.42 & 0.19 & 0.25
& 0.07 & 0.07 & 0.04 & 0.04
& 0.01 & 0.16 & 0.03 & 0.02 \\

\rowcolor{degetARlight}
ActionPiece + \textbf{DEGET}
& 0.06 & 0.12 & 0.02 & 0.02
& 0.04 & 0.03 & 0.02 & 0.02
& 0.04 & 0.13 & 0.05 & 0.06 \\

\bottomrule
\end{tabular}%
}
\end{table}

\paragraph{Stability Analysis.}
Table~\ref{tab:main_results_std} reports standard deviations
over three random seeds to assess the stability of DEGET.
DEGET exhibits consistently lower variability than TIGER
across datasets and metrics, reinforcing the reliability
of the gains from progressive dense-to-generative transfer.

\begin{table}[t]
\centering
\small
\caption{
Performance comparison at $K=20$ on Amazon Reviews 2014,
averaged over three random seeds.
Subscripts report sample standard deviations multiplied by 100.
Percentage rows report relative improvements over the corresponding baseline.
}
\label{tab:k20_results}

\begin{adjustbox}{max width=\linewidth}
\begin{tabular}{@{}l*{6}{c}@{}}
\toprule
\multirow{2}{*}{\textbf{Methods}}
& \multicolumn{2}{c}{\textbf{Beauty}}
& \multicolumn{2}{c}{\textbf{Sports}}
& \multicolumn{2}{c}{\textbf{Toys}} \\

\cmidrule(lr){2-3}
\cmidrule(lr){4-5}
\cmidrule(lr){6-7}

& \textbf{R@20} & \textbf{N@20}
& \textbf{R@20} & \textbf{N@20}
& \textbf{R@20} & \textbf{N@20} \\

\midrule
\multicolumn{7}{c}{
\textbf{\textit{Dense Recommendation}}
} \\

SASRec
& $0.0944_{\pm0.40}$ & $0.0409_{\pm0.20}$
& $0.0544_{\pm0.17}$ & $0.0235_{\pm0.10}$
& $0.1008_{\pm0.27}$ & $0.0478_{\pm0.15}$ \\

FDSA
& $0.0634_{\pm0.43}$ & $0.0262_{\pm0.15}$
& $0.0409_{\pm0.25}$ & $0.0172_{\pm0.14}$
& $0.0726_{\pm0.22}$ & $0.0329_{\pm0.14}$ \\

BERT4Rec
& $0.0659_{\pm0.06}$ & $0.0284_{\pm0.05}$
& $0.0337_{\pm0.15}$ & $0.0134_{\pm0.05}$
& $0.0540_{\pm0.27}$ & $0.0236_{\pm0.12}$ \\

S$^3$-Rec
& $0.1000_{\pm0.24}$ & $0.0410_{\pm0.12}$
& $0.0588_{\pm0.25}$ & $0.0253_{\pm0.15}$
& $0.0907_{\pm0.37}$ & $0.0381_{\pm0.21}$ \\

LIGER (Dense)
& $\underline{0.1294}_{\pm0.12}$
& $\underline{0.0564}_{\pm0.03}$
& $\underline{0.0751}_{\pm0.08}$
& $\underline{0.0321}_{\pm0.02}$
& $\underline{0.1326}_{\pm0.02}$
& $\underline{0.0547}_{\pm0.07}$ \\

\midrule
\multicolumn{7}{c}{
\textbf{\textit{Generative Recommendation}}
} \\

TIGER
& $0.0989_{\pm0.26}$ & $0.0447_{\pm0.14}$
& $0.0643_{\pm0.26}$ & $0.0284_{\pm0.15}$
& $0.0973_{\pm0.61}$ & $0.0434_{\pm0.34}$ \\

LETTER
& $0.1042_{\pm0.14}$ & $0.0489_{\pm0.08}$
& $0.0611_{\pm0.23}$ & $0.0267_{\pm0.12}$
& $0.0942_{\pm0.24}$ & $0.0424_{\pm0.14}$ \\

EAGER
& $0.0892_{\pm0.23}$ & $0.0431_{\pm0.08}$
& $0.0538_{\pm0.14}$ & $0.0239_{\pm0.05}$
& $0.0837_{\pm0.58}$ & $0.0432_{\pm0.14}$ \\

UNGER
& $0.1042_{\pm0.07}$ & $0.0454_{\pm0.03}$
& $0.0623_{\pm0.12}$ & $0.0268_{\pm0.06}$
& $0.0989_{\pm0.13}$ & $0.0429_{\pm0.07}$ \\

ReSID
& $0.1064_{\pm0.25}$ & $0.0487_{\pm0.04}$
& $0.0659_{\pm0.09}$ & $0.0286_{\pm0.08}$
& $0.0917_{\pm0.34}$ & $0.0411_{\pm0.17}$ \\

ETEGRec
& $0.1110_{\pm0.08}$ & $0.0507_{\pm0.06}$
& $0.0671_{\pm0.08}$ & $0.0292_{\pm0.03}$
& $0.1012_{\pm0.25}$ & $0.0445_{\pm0.11}$ \\

DIGER
& $0.1018_{\pm0.15}$ & $0.0458_{\pm0.10}$
& $0.0615_{\pm0.23}$ & $0.0268_{\pm0.12}$
& $0.0975_{\pm0.22}$ & $0.0428_{\pm0.13}$ \\

LIGER (GR)
& $0.1167_{\pm0.10}$ & $0.0511_{\pm0.05}$
& $0.0696_{\pm0.07}$ & $0.0298_{\pm0.04}$
& $0.1135_{\pm0.09}$ & $0.0484_{\pm0.07}$ \\

UniGRec
& $0.1030_{\pm0.24}$ & $0.0486_{\pm0.17}$
& $0.0657_{\pm0.05}$ & $0.0299_{\pm0.03}$
& $0.0997_{\pm0.23}$ & $0.0455_{\pm0.12}$ \\

ActionPiece
& $0.1123_{\pm0.17}$ & $0.0513_{\pm0.05}$
& $0.0705_{\pm0.02}$ & $0.0313_{\pm0.01}$
& $0.1080_{\pm0.12}$ & $0.0477_{\pm0.03}$ \\

\midrule
\multicolumn{7}{c}{
\textbf{\textit{Hybrid Recommendation}}
} \\

LIGER
& $0.1174_{\pm0.08}$ & $0.0531_{\pm0.02}$
& $0.0698_{\pm0.06}$ & $0.0308_{\pm0.03}$
& $0.1159_{\pm0.05}$ & $0.0501_{\pm0.08}$ \\

MemGen-GR
& $0.1078_{\pm0.28}$ & $0.0504_{\pm0.13}$
& $0.0677_{\pm0.34}$ & $0.0307_{\pm0.16}$
& $0.1126_{\pm0.34}$ & $0.0546_{\pm0.23}$ \\

\midrule
\multicolumn{7}{c}{
\textbf{\textit{Ours (GR)}}
} \\

\rowcolor{degetARmain}
\textbf{DEGET}
& $\mathbf{0.1308}_{\pm0.20}$
& $\mathbf{0.0584}_{\pm0.03}$
& $\mathbf{0.0782}_{\pm0.13}$
& $\mathbf{0.0345}_{\pm0.04}$
& $\mathbf{0.1334}_{\pm0.08}$
& $\mathbf{0.0587}_{\pm0.02}$ \\

\textit{vs.} LIGER
& $\uparrow$ 11.41\% & $\uparrow$ 9.98\%
& $\uparrow$ 12.03\% & $\uparrow$ 12.01\%
& $\uparrow$ 15.10\% & $\uparrow$ 17.17\% \\

\rowcolor{degetARlight}
TIGER + \textbf{DEGET}
& $0.1213_{\pm0.45}$ & $0.0535_{\pm0.26}$
& $0.0743_{\pm0.17}$ & $0.0325_{\pm0.07}$
& $0.1245_{\pm0.08}$ & $0.0555_{\pm0.04}$ \\

\textit{vs.} TIGER
& $\uparrow$ 22.65\% & $\uparrow$ 19.69\%
& $\uparrow$ 15.55\% & $\uparrow$ 14.44\%
& $\uparrow$ 27.95\% & $\uparrow$ 27.88\% \\

\rowcolor{degetARlight}
ActionPiece + \textbf{DEGET}
& $0.1294_{\pm0.11}$ & $0.0574_{\pm0.02}$
& $0.0795_{\pm0.05}$ & $0.0353_{\pm0.02}$
& $0.1264_{\pm0.02}$ & $0.0551_{\pm0.04}$ \\

\textit{vs.} ActionPiece
& $\uparrow$ 15.23\% & $\uparrow$ 11.89\%
& $\uparrow$ 12.77\% & $\uparrow$ 12.78\%
& $\uparrow$ 17.04\% & $\uparrow$ 15.51\% \\

\bottomrule
\end{tabular}
\end{adjustbox}
\end{table}

\paragraph{Top-20 Recommendation.}
To examine whether the gains persist for longer recommendation
lists, we evaluate Recall@20 and NDCG@20 with the decoding
configurations unchanged.
Table~\ref{tab:k20_results} shows that DEGET maintains its
performance advantage, outperforming the strongest baseline,
LIGER (Dense), by 4.02\% on average across datasets and metrics.
TIGER and ActionPiece also consistently benefit from DEGET
while retaining their original tokenizers and SIDs.
We attribute these gains to the item-level discriminative
knowledge acquired through full-catalog DR pretraining,
which learns user--item relevance by contrasting each target
item against all other items in the catalog.
These findings suggest that progressively transferring
this knowledge into history encoding and SID generation
strengthens GR's ranking ability by complementing token-level
generation supervision with item-level discrimination
learned over the entire catalog.

\subsection{Results on Amazon Reviews 2023}
\label{app:amazon2023_results}

\begin{table}[t]
\centering
\caption{
Performance comparison on Amazon Reviews 2023.
$^{*}$ indicates statistical significance at the $p<0.01$ level,
as determined by a paired t-test against TIGER.
R@$K$ and N@$K$ denote Recall@$K$ and NDCG@$K$, respectively.
}
\label{tab:amazon2023_results}

\begin{adjustbox}{max width=\linewidth}
\begin{tabular}{l*{12}{c}}
\toprule

\multicolumn{1}{c}{\multirow{2}{*}{\textbf{Methods}}}
& \multicolumn{4}{c}{\textbf{Instrument}}
& \multicolumn{4}{c}{\textbf{Scientific}}
& \multicolumn{4}{c}{\textbf{Game}} \\

\cmidrule(lr){2-5}
\cmidrule(lr){6-9}
\cmidrule(lr){10-13}

&
\textbf{R@5} & \textbf{R@10} & \textbf{N@5} & \textbf{N@10}
& \textbf{R@5} & \textbf{R@10} & \textbf{N@5} & \textbf{N@10}
& \textbf{R@5} & \textbf{R@10} & \textbf{N@5} & \textbf{N@10} \\

\midrule
\multicolumn{13}{c}{
\textbf{\textit{Dense Recommendation}}
} \\

SASRec
& 0.0333 & 0.0523 & 0.0213 & 0.0274
& 0.0259 & 0.0412 & 0.0150 & 0.0199
& 0.0535 & 0.0847 & 0.0331 & 0.0438 \\

FDSA
& 0.0347 & 0.0545 & 0.0230 & 0.0293
& 0.0262 & 0.0421 & 0.0169 & 0.0213
& 0.0544 & 0.0852 & 0.0361 & 0.0448 \\

BERT4Rec
& 0.0307 & 0.0485 & 0.0195 & 0.0252
& 0.0186 & 0.0296 & 0.0119 & 0.0155
& 0.0460 & 0.0735 & 0.0298 & 0.0386 \\

S$^3$-Rec
& 0.0317 & 0.0496 & 0.0199 & 0.0257
& 0.0263 & 0.0418 & 0.0171 & 0.0219
& 0.0485 & 0.0769 & 0.0315 & 0.0406 \\

\midrule
\multicolumn{13}{c}{
\textbf{\textit{Generative Recommendation}}
} \\

TIGER
& 0.0376 & 0.0570 & 0.0248 & 0.0310
& 0.0279 & 0.0428 & 0.0184 & 0.0232
& 0.0582 & 0.0901 & 0.0380 & 0.0482 \\

LETTER
& 0.0372 & 0.0580 & 0.0246 & 0.0313
& 0.0279 & 0.0435 & 0.0182 & 0.0232
& 0.0563 & 0.0877 & 0.0372 & 0.0473 \\

ETEGRec
& 0.0395 & 0.0625 & 0.0257 & 0.0328
& 0.0288 & 0.0448 & 0.0189 & 0.0238
& 0.0589 & 0.0912 & 0.0385 & 0.0498 \\

ActionPiece
& 0.0383 & 0.0615 & 0.0243 & 0.0318
& 0.0284 & 0.0452 & 0.0182 & 0.0236
& 0.0591 & 0.0927 & 0.0382 & 0.0490 \\

Pctx
& \underline{0.0419}
& \underline{0.0655}
& \textbf{0.0275}
& \underline{0.0350}
& 0.0323
& 0.0504
& \underline{0.0205}
& 0.0263
& \underline{0.0638}
& \underline{0.0981}
& \underline{0.0416}
& \underline{0.0527} \\

DECOR
& 0.0409 & 0.0617 & 0.0272 & 0.0339
& 0.0309 & 0.0469 & 0.0206 & 0.0257
& 0.0610 & 0.0944 & 0.0400 & 0.0507 \\

Latte
& 0.0401 & 0.0618 & 0.0261 & 0.0331
& 0.0304 & 0.0470 & 0.0196 & 0.0249
& 0.0618 & 0.0958 & 0.0406 & 0.0515 \\

\midrule
\multicolumn{13}{c}{
\textbf{\textit{Hybrid Recommendation}}
} \\

LIGER
& 0.0408
& 0.0630
& \underline{0.0264}
& 0.0334
& \underline{0.0327}
& \textbf{0.0528}
& 0.0203
& \underline{0.0265}
& 0.0619
& 0.0969
& 0.0391
& 0.0503 \\

\textit{vs.} TIGER
& $\uparrow$ 8.51\%
& $\uparrow$ 10.53\%
& $\uparrow$ 6.45\%
& $\uparrow$ 7.74\%
& $\uparrow$ 17.20\%
& $\uparrow$ 23.36\%
& $\uparrow$ 10.33\%
& $\uparrow$ 14.22\%
& $\uparrow$ 6.36\%
& $\uparrow$ 7.55\%
& $\uparrow$ 2.89\%
& $\uparrow$ 4.36\% \\

\midrule
\multicolumn{13}{c}{
\textbf{\textit{Ours (GR)}}
} \\

\rowcolor{degetARmain}
\textbf{DEGET}
& \textbf{0.0431}$^{*}$
& \textbf{0.0672}$^{*}$
& \textbf{0.0275}$^{*}$
& \textbf{0.0352}$^{*}$
& \textbf{0.0334}$^{*}$
& \underline{0.0526}$^{*}$
& \textbf{0.0218}$^{*}$
& \textbf{0.0280}$^{*}$
& \textbf{0.0648}$^{*}$
& \textbf{0.1021}$^{*}$
& \textbf{0.0419}$^{*}$
& \textbf{0.0539}$^{*}$ \\

\textit{vs.} TIGER
& $\uparrow$ 14.63\%
& $\uparrow$ 17.89\%
& $\uparrow$ 10.89\%
& $\uparrow$ 13.55\%
& $\uparrow$ 19.71\%
& $\uparrow$ 22.94\%
& $\uparrow$ 18.37\%
& $\uparrow$ 20.52\%
& $\uparrow$ 11.34\%
& $\uparrow$ 13.32\%
& $\uparrow$ 10.26\%
& $\uparrow$ 11.87\% \\

\bottomrule
\end{tabular}
\end{adjustbox}
\end{table}

We extend the evaluation to three larger datasets from
Amazon Reviews 2023 to assess the effectiveness of
progressive transfer beyond the 2014 benchmarks.
Table~\ref{tab:amazon2023_results} shows that DEGET achieves
better overall performance than dense, hybrid, and
generative baselines.
It consistently outperforms TIGER across all datasets
and metrics, with an average relative improvement of
15.46\%, and improves over LIGER by 5.09\% on average
while retaining purely generative inference.
These results demonstrate that the benefits of
DR pretraining extend to larger recommendation datasets.

Notably, Pctx incorporates personalized context into SID
construction, while Latte introduces latent tokens to enable
multiple generation paths; both aggregate predictions across
paths for the same item.
DEGET achieves better overall performance using a single
fixed SID per item and standard autoregressive SID generation.
These comparisons highlight the value of DR pretraining in strengthening user preference modeling within GR.
As user intents continually evolve in real-world settings, DEGET offers practical value by modeling personalized preferences internally without requiring corresponding changes to item identifiers or their decoding paths.

\subsection{Comparison with LLM-based GR}
\label{app:llm_based_gr}

\begin{table}[t]
\centering
\caption{
Performance comparison with LLM-based GR on Amazon Reviews 2014.
DEGET results are averaged over three random seeds.
}
\label{tab:llm_based_gr}

\begin{adjustbox}{max width=\linewidth}
\begin{tabular}{l*{12}{c}}
\toprule

\multicolumn{1}{c}{\multirow{2}{*}{\textbf{Methods}}}
& \multicolumn{4}{c}{\textbf{Beauty}}
& \multicolumn{4}{c}{\textbf{Sports}}
& \multicolumn{4}{c}{\textbf{Toys}} \\

\cmidrule(lr){2-5}
\cmidrule(lr){6-9}
\cmidrule(lr){10-13}

&
\textbf{R@5} & \textbf{R@10} & \textbf{N@5} & \textbf{N@10}
& \textbf{R@5} & \textbf{R@10} & \textbf{N@5} & \textbf{N@10}
& \textbf{R@5} & \textbf{R@10} & \textbf{N@5} & \textbf{N@10} \\

\midrule
\multicolumn{13}{c}{
\textbf{\textit{LLM-based GR}}
} \\

EAGER-LLM
& 0.0548
& \underline{0.0830}
& 0.0369
& 0.0459
& \textbf{0.0373}
& \textbf{0.0569}
& \textbf{0.0251}
& \textbf{0.0315}
& 0.0546
& 0.0788
& 0.0359
& 0.0437 \\

PLUM
& 0.0522 & 0.0745 & 0.0360 & 0.0433
& 0.0297 & 0.0436 & 0.0199 & 0.0245
& 0.0549 & 0.0737 & 0.0389 & 0.0449 \\

OneRec-Think
& 0.0563
& 0.0791
& \underline{0.0398}
& \underline{0.0471}
& 0.0288
& 0.0412
& 0.0199
& 0.0239
& 0.0579
& 0.0797
& \underline{0.0412}
& 0.0482 \\

PauseRec
& \underline{0.0568}
& 0.0746
& \textbf{0.0401}
& 0.0467
& 0.0294
& 0.0422
& 0.0203
& 0.0245
& \textbf{0.0615}
& \underline{0.0838}
& \textbf{0.0434}
& \textbf{0.0509} \\

\midrule
\multicolumn{13}{c}{
\textbf{\textit{Ours (GR)}}
} \\

\rowcolor{degetARmain}
\textbf{DEGET}
& \textbf{0.0577}
& \textbf{0.0907}
& 0.0377
& \textbf{0.0483}
& \underline{0.0344}
& \underline{0.0528}
& \underline{0.0222}
& \underline{0.0281}
& \underline{0.0601}
& \textbf{0.0937}
& 0.0378
& \underline{0.0486} \\

\bottomrule
\end{tabular}
\end{adjustbox}
\end{table}

We compare DEGET with LLM-based GR to assess the effectiveness
of DR knowledge transfer.
Overall, Table~\ref{tab:llm_based_gr} shows that DEGET performs competitively against the evaluated LLM-based GR methods while using a compact encoder–decoder with substantially fewer backbone parameters.
These comparisons highlight DR pretraining as an effective
foundation for user preference modeling in GR.
By internalizing this recommendation knowledge through
progressive transfer, DEGET achieves competitive performance
through direct SID generation without additional reasoning
or pause tokens.
The comparison also highlights the importance of adapting
previously acquired knowledge to recommendation.
EAGER-LLM aligns external semantic and behavioral
representations with the LLM~\citep{hong2025EAGER-LLM},
while PLUM and PauseRec use continued pretraining to
connect SIDs with pretrained language
knowledge~\citep{he2026PLUM,he2026PAUSEREC}.
DEGET instead acquires recommendation knowledge through
dense pretraining and progressively transfers it into
generative history modeling and SID prediction.
Its competitive performance suggests that recommendation
knowledge learned through user--item matching can provide
a strong foundation for GR without requiring a pretrained
language model as the recommendation backbone.

Notably, beyond next-item recommendation, LLM-based GR
can draw on broader pretrained knowledge and reasoning
capabilities.
For example, OneReason~\citep{team2026OneReason} largely
retains its backbone's general reasoning and
instruction-following abilities after recommendation-oriented
training on the evaluated benchmarks.
It also improves online recommendation by distilling
knowledge into OneRec~\citep{deng2025OneRec}.
Together with our findings, these results motivate
future work on bidirectional knowledge transfer between
train-from-scratch and LLM-based GR to combine
preference modeling with
language understanding and reasoning.

\begingroup
\section{DE vs.\ DEGET}
\label{app:de_vs_deget}

Table~\ref{tab:stage_ablation} shows that, on the Amazon Reviews 2014
benchmarks, DEGET performs comparably to the pretrained DE-stage model
on most metrics and even trails it slightly on some. DR and GR differ in
both architecture and recommendation paradigm, including decoder use,
item representations, training objectives, and inference procedures.
Internalizing DR knowledge therefore does not imply that GR must
outperform DR. To assess whether DEGET can surpass DE and thereby
further demonstrate the value of dense-to-generative transfer, we
consider two key factors: \textbf{dataset scale and training objectives}.
We also examine whether these transfer benefits persist when the
DE-stage uses random negative sampling instead of full-catalog matching.
\par
\endgroup

\begin{table}[!t]
\begingroup
\centering
\caption{
DE vs.\ DEGET on Amazon Reviews 2023.
}
\label{tab:de_vs_deget_2023}
\begin{adjustbox}{max width=\linewidth}
\begin{tabular}{l*{12}{c}}
\toprule
\multicolumn{1}{c}{\multirow{2}{*}{\textbf{Methods}}}
& \multicolumn{4}{c}{\textbf{Instrument}}
& \multicolumn{4}{c}{\textbf{Scientific}}
& \multicolumn{4}{c}{\textbf{Game}} \\
\cmidrule(lr){2-5}
\cmidrule(lr){6-9}
\cmidrule(lr){10-13}
& \textbf{R@5} & \textbf{R@10} & \textbf{N@5} & \textbf{N@10}
& \textbf{R@5} & \textbf{R@10} & \textbf{N@5} & \textbf{N@10}
& \textbf{R@5} & \textbf{R@10} & \textbf{N@5} & \textbf{N@10} \\
\midrule
DE
& 0.0411 & 0.0662 & 0.0265 & 0.0346
& 0.0316 & 0.0513 & 0.0203 & 0.0266
& 0.0615 & 0.0990 & 0.0388 & 0.0508 \\
\rowcolor{degetARmain}
\textbf{DEGET}
& \textbf{0.0431} & \textbf{0.0672} & \textbf{0.0275} & \textbf{0.0352}
& \textbf{0.0334} & \textbf{0.0526} & \textbf{0.0218} & \textbf{0.0280}
& \textbf{0.0648} & \textbf{0.1021} & \textbf{0.0419} & \textbf{0.0539} \\
\bottomrule
\end{tabular}
\end{adjustbox}
\par
\endgroup
\medskip

\begingroup
\centering
\caption{
Effect of HCPD on DEGET on Amazon Reviews 2014.
}
\label{tab:deget_hcpd}
\begin{adjustbox}{max width=\linewidth}
\begin{tabular}{l*{12}{c}}
\toprule
\multicolumn{1}{c}{\multirow{2}{*}{\textbf{Methods}}}
& \multicolumn{4}{c}{\textbf{Beauty}}
& \multicolumn{4}{c}{\textbf{Sports}}
& \multicolumn{4}{c}{\textbf{Toys}} \\
\cmidrule(lr){2-5}
\cmidrule(lr){6-9}
\cmidrule(lr){10-13}
& \textbf{R@5} & \textbf{R@10} & \textbf{N@5} & \textbf{N@10}
& \textbf{R@5} & \textbf{R@10} & \textbf{N@5} & \textbf{N@10}
& \textbf{R@5} & \textbf{R@10} & \textbf{N@5} & \textbf{N@10} \\
\midrule
DE
& 0.0561 & 0.0905 & 0.0359 & 0.0469
& 0.0342 & 0.0537 & 0.0224 & 0.0286
& 0.0602 & 0.0950 & 0.0374 & 0.0486 \\
DEGET
& 0.0577 & 0.0907 & 0.0377 & 0.0483
& 0.0344 & 0.0528 & 0.0222 & 0.0281
& 0.0601 & 0.0937 & 0.0378 & 0.0486 \\
\rowcolor{degetARmain}
\textbf{DEGET (+HCPD)}
& \textbf{0.0602} & \textbf{0.0942} & \textbf{0.0391} & \textbf{0.0500}
& \textbf{0.0354} & \textbf{0.0554} & \textbf{0.0233} & \textbf{0.0298}
& \textbf{0.0638} & \textbf{0.0979} & \textbf{0.0408} & \textbf{0.0517} \\
\bottomrule
\end{tabular}
\end{adjustbox}
\par
\endgroup
\medskip

\begingroup
\centering
\caption{
Recommendation performance of DEGET on Amazon Reviews 2014
with full-catalog matching or random negative sampling in the DE-stage.
}
\label{tab:deget_negative_sampling}
\begin{adjustbox}{max width=\linewidth}
\begin{tabular}{l*{12}{c}}
\toprule
\multicolumn{1}{c}{\multirow{2}{*}{\textbf{DE-stage negatives}}}
& \multicolumn{4}{c}{\textbf{Beauty}}
& \multicolumn{4}{c}{\textbf{Sports}}
& \multicolumn{4}{c}{\textbf{Toys}} \\
\cmidrule(lr){2-5}
\cmidrule(lr){6-9}
\cmidrule(lr){10-13}
& \textbf{R@5} & \textbf{R@10} & \textbf{N@5} & \textbf{N@10}
& \textbf{R@5} & \textbf{R@10} & \textbf{N@5} & \textbf{N@10}
& \textbf{R@5} & \textbf{R@10} & \textbf{N@5} & \textbf{N@10} \\
\midrule
256
& 0.0543 & 0.0867 & 0.0349 & 0.0453
& 0.0329 & 0.0514 & 0.0217 & 0.0277
& 0.0535 & 0.0871 & 0.0338 & 0.0446 \\
512
& 0.0553 & 0.0865 & 0.0359 & 0.0460
& 0.0342 & 0.0532 & 0.0221 & 0.0282
& 0.0548 & 0.0882 & 0.0352 & 0.0460 \\
1,024
& 0.0525 & 0.0845 & 0.0336 & 0.0439
& \textbf{0.0353} & \textbf{0.0549} & \textbf{0.0228} & \textbf{0.0292}
& 0.0542 & 0.0879 & 0.0341 & 0.0449 \\
\midrule
\rowcolor{degetARmain}
Full catalog
& \textbf{0.0577} & \textbf{0.0907} & \textbf{0.0377} & \textbf{0.0483}
& 0.0344 & 0.0528 & 0.0222 & 0.0281
& \textbf{0.0601} & \textbf{0.0937} & \textbf{0.0378} & \textbf{0.0486} \\
\bottomrule
\end{tabular}
\end{adjustbox}
\par
\endgroup
\end{table}

\begingroup
\subsection{Data Scale}

The Amazon Reviews 2023 benchmarks contain more interactions than
the 2014 benchmarks (Table~\ref{tab:dataset_statistics}).
On these larger benchmarks, DEGET outperforms its pretrained
DE-stage counterpart across all datasets and all metrics in
Table~\ref{tab:de_vs_deget_2023}.
Together with the 2014 results in Table~\ref{tab:stage_ablation},
this comparison suggests that DEGET can outperform DE on datasets
with more user-item interactions.
This pattern is consistent with the findings of
S$^2$GR~\citep{Guo2026SGR}: traditional DR baselines remain
competitive on the smaller public benchmark, while GR methods show
a clearer advantage on the large-scale industrial dataset.
\par
\endgroup

\begingroup
\subsection{Training Objectives}

As discussed in Section~3.2, next-token likelihood training does not
explicitly compare the target item with all other items in the catalog.
Recent work has used DR models to improve training objectives for GR.
TCA4Rec~\citep{Lin2026TCA} maps item-level collaborative scores
to token-level supervision for next-token prediction.
REGER~\citep{huang2026REGER} aligns the generator's next-token
distribution with the dense recommender's preferences over valid
continuations at each ground-truth SID prefix.
GFlowGR~\citep{Wang2026GFlowGR} uses collaborative scores as one
component of its reward function.

Building on this line of work, we can adopt existing distillation
objectives for self-distillation without introducing an external
teacher. In the T-stage, we use the encoder kept frozen during the
GE-stage together with the original DE scoring head as the teacher.
Taking REGER's Hierarchical Collaborative Preference Distillation
(HCPD) as an example, we add its KL loss to the standard next-token
cross-entropy objective. Since the teacher is frozen, the conditional
distributions over valid next SID tokens derived from its dense
matching scores can be precomputed after the GE-stage and cached for
T-stage training. At inference, the model generates SIDs directly
without the teacher.

Table~\ref{tab:deget_hcpd} shows that DEGET (+HCPD) outperforms both
DE and standard DEGET across all datasets and all metrics.
In the T-stage, standard DEGET optimizes SID prediction using only
next-token cross-entropy. HCPD further incorporates the item-level
preferences learned in the DE-stage into the training objective by
supervising the relative probabilities of valid SID continuations.
These gains suggest that objective alignment complements progressive
transfer: even after DR knowledge has been transferred through
representations and parameters, the pretrained DE model can still
provide supervision that helps GR internalize more of that knowledge.
More generally, a key strength of DEGET is its extensibility: it can
readily incorporate alternative or complementary SID generation
objectives from other GR methods while maintaining or potentially
improving the effectiveness of DR knowledge transfer.
\par
\endgroup

\begingroup
\subsection{Random Negative Sampling in the DE-stage}
\label{app:de_negative_sampling}

As shown in Table~\ref{tab:deget_negative_sampling}, full-catalog
training yields the best results on Beauty and Toys, whereas
sampling 1,024 negatives yields the best results on Sports.
Even with only 256 negatives, DEGET retains its overall advantage
over the generative and hybrid baselines in Table~\ref{tab:main_results}.
These results indicate that the benefits of progressive transfer
do not require comparing each target item with the entire catalog
during pretraining.

With a fixed $K$, the DE-stage computes only $K+1$ candidate scores
per training example, regardless of catalog size. This makes sampled
pretraining a practical option for applying DEGET in systems with
larger item catalogs, while retaining direct SID generation at inference.
DEGET can also incorporate more advanced negative sampling strategies
to select more informative negatives and potentially improve recommendation
performance without increasing the number of candidates scored per
training example.
\par
\endgroup

\section{From Pretrained DR to GR}
From the perspective of DR, DEGET provides a pathway
for adapting pretrained dense recommenders into generative recommenders
by augmenting them with a decoder and applying progressive knowledge
transfer.
We also investigate the effect of the added decoder scale under both
bidirectional and causal encoder architectures.

\subsection{Adapting Pretrained SASRec}

\begin{figure}[t]
    \centering
    \includegraphics[width=\linewidth]{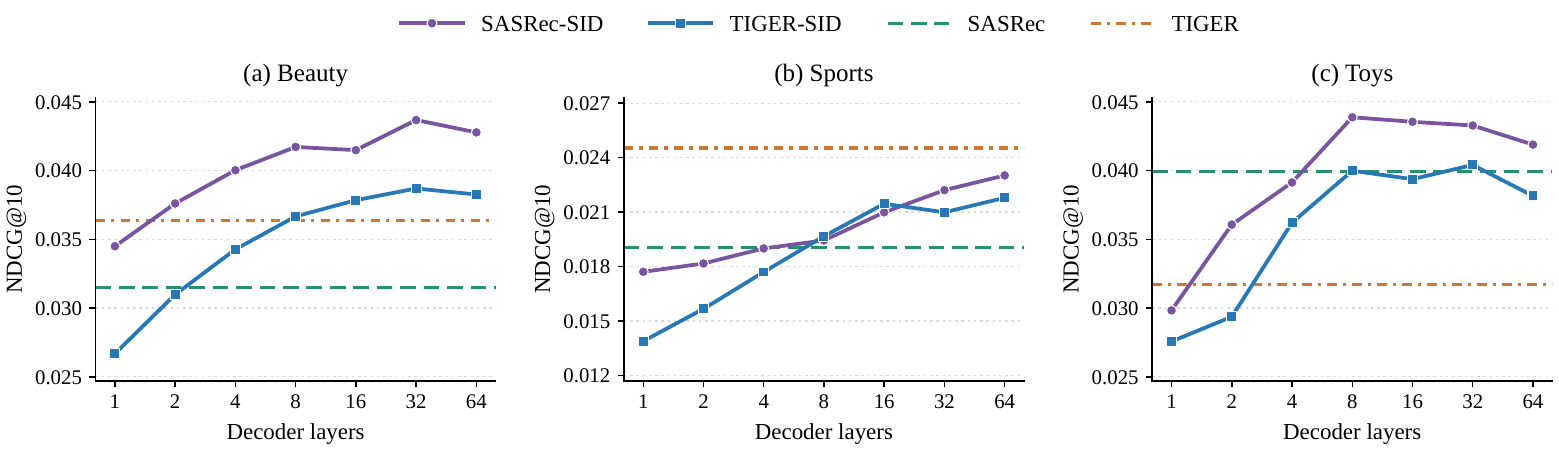}
    \caption{
        NDCG@10 of SASRec with the DEGET transfer strategy
        at different decoder depths.
        SASRec-SID and TIGER-SID are constructed by applying
        RQ-VAE to pretrained SASRec item embeddings and
        semantic item embeddings, respectively.
    }
    \label{fig:sasrec_to_gr_decoder_scale}
\end{figure}
Figure~\ref{fig:sasrec_to_gr_decoder_scale} compares SASRec-SID and TIGER-SID with decoder depths of $\{1,2,4,8,16,32,64\}$, using the original SASRec and TIGER
as reference baselines.
First, SASRec-SID generally outperforms TIGER-SID, and increasing decoder depth alone does not close the performance gap between the two SID configurations.
This highlights the importance of constructing SIDs from item representations learned through DR to exploit pretrained DR knowledge during transfer.
Second, transfer achieves a balance between generative
and dense recommendation performance, but further increasing decoder depth does not yield consistent improvements.
Effective transfer therefore requires more than enlarging the decoder.
These findings point to a future research direction: how to better adapt well-trained dense recommenders to generative retrieval.
This direction holds promise for industrial systems seeking to reuse existing recommendation models.

\subsection{Effect of Decoder Depth in DEGET}

\begin{wrapfigure}{r}{0.42\textwidth}
    \centering
    \includegraphics[width=\linewidth]{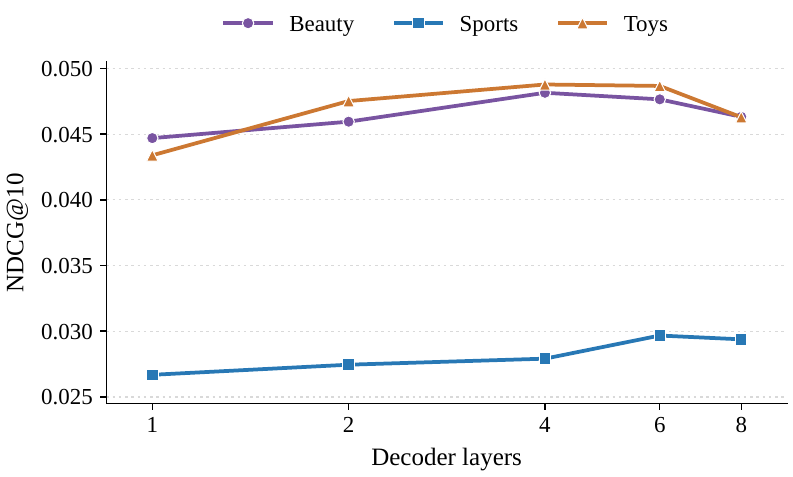}
    \caption{Effect of decoder depth on DEGET.}
    \label{fig:deget_decoder_scale}
\end{wrapfigure}
We investigate whether increasing decoder depth improves recommendation performance in DEGET, which adopts the bidirectional history encoding commonly used in encoder-decoder GR.
We evaluate decoder depths of $\{1,2,4,6,8\}$. Figure~\ref{fig:deget_decoder_scale} shows that the highest NDCG@10 is obtained with 4 layers on Beauty and Toys
and 6 layers on Sports, with no further improvement at greater depths.
We therefore adopt a four-layer decoder for DEGET, balancing recommendation performance across datasets with model complexity in dense-to-generative transfer.
These results suggest that increasing decoder depth alone does not yield consistent performance gains across datasets under our transfer strategy.
Additional layers increase the computation required at each autoregressive decoding step; we therefore adopt 4 decoder layers in DEGET to balance recommendation performance and computational cost.
Future work could explore additional training and alignment strategies to better transfer DR knowledge into GR.

\section{Efficiency Analysis}
\label{app:efficiency_analysis}

\begingroup
\subsection{Training Efficiency}
\label{app:training_efficiency}

We compare DEGET with TIGER and ActionPiece from
Table~\ref{tab:main_results} on Beauty using the same backbone
architecture. All experiments run on a single NVIDIA L40 GPU, with
training and validation batch sizes of 256 and 128, respectively.
Hyperparameters, validation schedules, and early stopping criteria
follow Appendix~\ref{app:implementation_details}.
All models are trained to convergence. We report offline tokenization
time (Table~\ref{tab:offline_tokenization_efficiency}), peak GPU memory,
mean training time per epoch, and mean inference time on the validation
set per epoch in which validation is performed
(Table~\ref{tab:epoch_training_efficiency}).
Total training time includes offline tokenization and all validation
runs (Table~\ref{tab:total_training_efficiency}).

The time saved relative to TIGER comes from shorter offline
tokenization: DEGET reuses the frozen DE-stage projector as the RQ-VAE
encoder, avoiding the need to train a separate encoder. In the T-stage,
joint fine-tuning starts from the encoder pretrained in the DE-stage
and the decoder pretrained in the GE-stage, with per-epoch training
and validation inference times close to those of TIGER. DEGET's three
training stages take 49.61 minutes in total, close to TIGER's
single-stage training time of 47.65 minutes. Both totals include time
spent on validation during training and exclude offline tokenization.

\par
\endgroup

\begin{table}[htbp]
\centering
\caption{
Peak GPU memory and training costs on 2014 Beauty. Inference time is
measured on the validation set and averaged over epochs with validation.
}
\label{tab:epoch_training_efficiency}
\begin{adjustbox}{max width=\linewidth}
\begin{tabular}{lrrr}
\toprule
\multicolumn{1}{c}{\textbf{Method /}}
& \textbf{Peak GPU}
& \textbf{Training time}
& \textbf{Inference time} \\
\multicolumn{1}{c}{\textbf{Stage}}
& \textbf{memory (MB)}
& \textbf{(s/epoch)}
& \textbf{(s/epoch)} \\
\midrule
DEGET: DE-stage & 8,738  & 8.73  & 1.04 \\
DEGET: GE-stage & 1,102  & 11.91 & 6.10 \\
DEGET: T-stage  & 4,480  & 18.49 & 16.60 \\
TIGER           & 4,410  & 18.15 & 16.08 \\
ActionPiece     & 42,368 & 73.01 & 513.04 \\
\bottomrule
\end{tabular}
\end{adjustbox}

\par\smallskip
\begingroup
\small
\setlength{\tabcolsep}{4pt}
\begin{tabular*}{\linewidth}{@{}p{0.48\linewidth}@{\extracolsep{\fill}}p{0.48\linewidth}@{}}
    \caption{Offline tokenization time on 2014 Beauty.}
    \label{tab:offline_tokenization_efficiency}
    &
    \caption{
    Total training time to convergence on 2014 Beauty, including offline
    tokenization.
    }
    \label{tab:total_training_efficiency}
    \tabularnewline
    \centering
    \footnotesize
    \begin{adjustbox}{max width=\linewidth}
        \begin{tabular}{lrr}
        \toprule
        \textbf{Method} & \textbf{Offline tokenizer} & \textbf{Time (min)} \\
        \midrule
        TIGER       & RQ-VAE    & 41.67 \\
        ActionPiece & OPQ + BPE & 25.73 \\
        \midrule
        \rowcolor{degetARmain}
        \textbf{DEGET} & RQ-VAE & \textbf{24.13} \\
        \bottomrule
        \end{tabular}
    \end{adjustbox}
    &
    \centering
    \footnotesize
    \begin{adjustbox}{max width=\linewidth}
        \begin{tabular}{lr}
        \toprule
        \textbf{Method} & \textbf{Total training time (min)} \\
        \midrule
        TIGER & 89.32 \\
        ActionPiece & 1,971.64 \\
        \midrule
        \rowcolor{degetARmain}
        \textbf{DEGET} & \textbf{73.74} \\
        \bottomrule
        \end{tabular}
    \end{adjustbox}
    \tabularnewline
\end{tabular*}
\par
\endgroup
\end{table}

\subsection{Inference Efficiency}
\label{app:inference_efficiency}

Table~\ref{tab:inference_efficiency} shows that DEGET and TIGER have similar inference efficiency, with comparable throughput and GPU memory usage.
All methods use aligned backbone configurations on an NVIDIA L40 GPU in FP32, with batch size 256, beam size 20, and KV caching disabled.
ActionPiece uses a single deterministic history tokenization without inference-time ensembling.
Compared with TIGER, DEGET requires only 0.16 seconds of additional test time and 0.02 GiB of additional peak GPU memory, including its frozen item representations.
These representations provide DR knowledge during history encoding, while recommendations are generated directly as SIDs without dense candidate scoring.
Thus, progressive transfer enables GR to exploit DR knowledge while preserving the inference efficiency of its generative backbone.

\begin{table}[htbp]
\centering
\caption{
Inference efficiency and recommendation performance on
2014 Beauty.
Time denotes total test time, throughput measures user
histories processed per second, and memory is peak
allocated GPU tensor memory.
}
\label{tab:inference_efficiency}

\begin{adjustbox}{max width=\linewidth}
\begin{tabular}{lrrr}
\toprule
\textbf{Method}
& \textbf{Time (s)}
& \shortstack{\textbf{Throughput} \textbf{(users/s)}}
& \textbf{Memory (GiB)} \\
\midrule

TIGER
& 15.80 & 1415.57 & 2.32 \\

ActionPiece
& 108.24 & 206.60 & 15.13 \\

LIGER
& 17.12 & 1306.30 & 2.33 \\

\midrule

\rowcolor{degetARmain}
\textbf{DEGET}
& 15.96 & 1401.20 & 2.34 \\

\bottomrule
\end{tabular}
\end{adjustbox}
\end{table}

\section{Applicability of DEGET to Decoder-Only GR}

\begin{figure}[!ht]
    \centering
    \includegraphics[width=\linewidth]{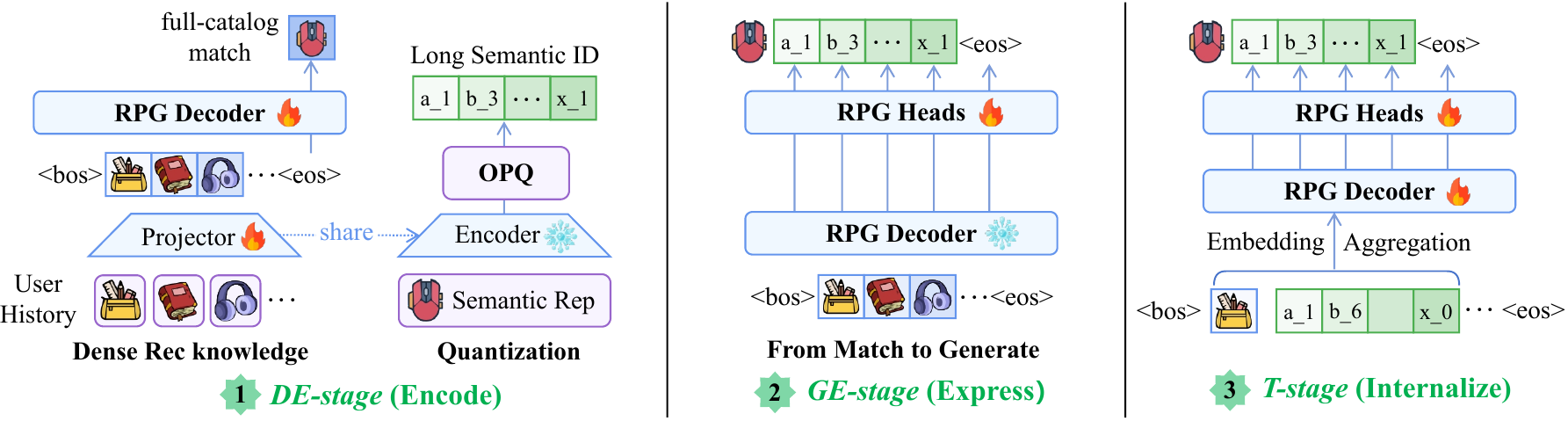}
    \caption{Overview of DEGET-RPG.}
    \label{fig:deget_rpg_overview}
\end{figure}

In this section, we investigate the applicability of our methods to
decoder-only GR. We apply DEGET to RPG~\citep{hou2025RPG}, a decoder-only
generative recommender trained from scratch that predicts long SIDs in
parallel and uses graph-constrained decoding, yielding
\textbf{DEGET-RPG}.
Figure~\ref{fig:deget_rpg_overview} illustrates the three stages of
DEGET-RPG. In the DE-stage, we perform dense matching with RPG's
Transformer decoder and quantize the learned semantic--collaborative
item representations using optimized product quantization (OPQ).
In the GE-stage, we train RPG's parallel prediction heads and shared
SID embeddings with the pretrained backbone frozen. In the T-stage,
we jointly fine-tune the model using one input per historical item:
$\mathbf{x}_i = \operatorname{LayerNorm}\bigl(
\mathbf{d}_i + \frac{1}{L}\sum_{\ell=1}^{L}\mathbf{e}_{c_{i,\ell}}\bigr)$,
where $\mathbf{d}_i$ is the frozen DE-stage item representation mapped
to the decoder's input dimension, $c_{i,\ell}$ is the $\ell$-th SID
token of item $i$, and $L$ is the SID length.
To assess the value of pretrained DR knowledge, we further compare
against MHL~\citep{wei2026MHL}, which augments RPG with entropy-guided
masked history reconstruction and curriculum learning.
For a fair comparison, the shared experimental settings and
hyperparameters follow MHL's official implementation\footnote{\url{https://github.com/CQU-MM-Intelligent-Lab/MHL}}.

Table~\ref{tab:decoder_only_performance} shows that DEGET-RPG achieves an average relative improvement of 24.43\% over RPG across all reported metrics on Beauty and Sports, with better overall performance than MHL.
This comparison suggests that transferring DR knowledge offers benefits beyond optimizing SID sequence modeling alone.
Together with the encoder-decoder results, these findings indicate that transferring item representations and user preference knowledge learned through DR enables GR models to internalize pretrained recommendation knowledge.
DR knowledge can therefore serve as a common pretraining foundation for GR with different SID structures and model architectures.

\begin{table}[htbp]
\centering
\caption{
Performance comparison on the Amazon Reviews 2014 benchmarks,
averaged over three random seeds.
}
\label{tab:decoder_only_performance}
\resizebox{\linewidth}{!}{%
\begin{tabular}{l*{12}{c}}
\toprule
\multicolumn{1}{c}{\multirow{2}{*}{\textbf{Methods}}}
& \multicolumn{6}{c}{\textbf{Beauty}}
& \multicolumn{6}{c}{\textbf{Sports}} \\
\cmidrule(lr){2-7}
\cmidrule(lr){8-13}
& \textbf{R@5} & \textbf{R@10} & \textbf{R@20}
& \textbf{N@5} & \textbf{N@10} & \textbf{N@20}
& \textbf{R@5} & \textbf{R@10} & \textbf{R@20}
& \textbf{N@5} & \textbf{N@10} & \textbf{N@20} \\
\midrule

RPG
& 0.0516 & 0.0734 & 0.1034
& 0.0370 & 0.0440 & 0.0515
& 0.0287 & 0.0422 & 0.0620
& 0.0196 & 0.0239 & 0.0289 \\

MHL
& \underline{0.0555} & \underline{0.0775} & \underline{0.1076}
& \textbf{0.0410} & \underline{0.0481} & \underline{0.0557}
& \underline{0.0346} & \underline{0.0488} & \underline{0.0665}
& \underline{0.0248} & \underline{0.0294} & \underline{0.0339} \\

\midrule
\rowcolor{degetARmain}
\textbf{DEGET-RPG}
& \textbf{0.0603} & \textbf{0.0889} & \textbf{0.1262}
& \underline{0.0408} & \textbf{0.0500} & \textbf{0.0594}
& \textbf{0.0377} & \textbf{0.0572} & \textbf{0.0830}
& \textbf{0.0253} & \textbf{0.0316} & \textbf{0.0381} \\

\textit{vs.} RPG
& $\uparrow$ 16.86\% & $\uparrow$ 21.12\% & $\uparrow$ 22.05\%
& $\uparrow$ 10.27\% & $\uparrow$ 13.64\% & $\uparrow$ 15.34\%
& $\uparrow$ 31.36\% & $\uparrow$ 35.55\% & $\uparrow$ 33.87\%
& $\uparrow$ 29.08\% & $\uparrow$ 32.22\% & $\uparrow$ 31.83\% \\

\bottomrule
\end{tabular}%
}
\end{table}

\section{Discussion on Industrial Applications}
\label{app:industrial_applications}

\subsection{Reusing Established Recommendation Techniques}
Although DEGET's training pipeline is more complex than single-stage baselines, its three progressive stages provide a path for converting existing dense recommenders into generative recommenders, enabling the reuse of established techniques from industrial practice and prior research. For the DE-stage, an existing, well-trained dense recommender can serve as the foundation, avoiding the need to retrain it from scratch. For the GE- and T-stages, the main design choices concern the training objectives for SID prediction. DEGET's flexibility allows different training objectives established in prior work to be incorporated according to practical deployment requirements.

The three stages are closely connected: DEGET first pretrains the encoder, then pretrains the decoder, and finally jointly fine-tunes the encoder--decoder. Compared with LLM-based GR pipelines such as OneRec-Think~\citep{liu2025OneRec-Think}, which involve pretraining, supervised fine-tuning, and reinforcement learning, DEGET remains lightweight in model size and straightforward to implement, while achieving comparable recommendation performance on the evaluated benchmarks (Appendix~\ref{app:llm_based_gr}, Table~\ref{tab:llm_based_gr}). Moreover, initializing joint fine-tuning with the encoder pretrained in the DE-stage and the decoder pretrained in the GE-stage accelerates T-stage convergence (Appendix~\ref{app:training_efficiency}). Together, these properties support DEGET's potential for industrial applications, where reusing established recommendation models can reduce the training effort required to build generative recommenders.

\subsection{Cold-Start Recommendation}
Handling cold-start items remains a limitation of DEGET. Nevertheless, DEGET offers two potential avenues for mitigating this issue in industrial applications:

\begin{enumerate}
    \item \textbf{Reusing dense recommenders designed for cold-start scenarios.} DEGET can use an existing industrial dense recommender with cold-start capabilities as its DE-stage foundation. Such a recommender could provide user query representations that generalize to the semantic features of unseen items, while also producing input representations for new items from their content.
    \item \textbf{Incorporating advances in generative recommendation.} DEGET's transfer strategy can be adapted to incorporate techniques developed for cold-start recommendation. We have demonstrated its applicability to TIGER with RQ-VAE tokenization and ActionPiece with OPQ-based item quantization, and further extended it to RPG with parallel SID prediction (Table~\ref{tab:decoder_only_performance}). This flexibility provides a basis for integrating cold-start techniques across different tokenization strategies and generation architectures, although their effectiveness within DEGET requires dedicated cold-start evaluation.
\end{enumerate}

%

\end{document}